\documentclass[lettersize,journal]{IEEEtran}
\usepackage{amsmath,amsfonts}
\usepackage{algorithmic}
\usepackage{algorithm}
\usepackage{array}
\usepackage[caption=false]{subfig}%,font=normalsize,labelfont=sf,textfont=sf
\usepackage{textcomp}
\usepackage{stfloats}
\usepackage{url}
\usepackage{verbatim}
\usepackage{graphicx}
\usepackage{cite}

\usepackage{xcolor}
\usepackage{tabularray}

\usepackage{pifont}
\usepackage{array,multirow,colortbl,xcolor,pifont,booktabs}

\DeclareUnicodeCharacter{03B3}{\ensuremath{\gamma}}

\begin{document}
\bstctlcite{IEEEexample:BSTcontrol}

\title{A Mobility-Centered Survey of Federated Learning in Mobile Networks: Challenges, Taxonomy, Applications, and Open Issues}

\author{Xing Chang,~\IEEEmembership{Member,~IEEE}, 
Mohammad S. Obaidat,~\IEEEmembership{Life Fellow,~IEEE}, 
Muhammad Khurram Khan,~\IEEEmembership{Senior Member,~IEEE}, 
Kapal Dev,~\IEEEmembership{Senior Member,~IEEE}, 
Kai Han,~\IEEEmembership{Member,~IEEE}, 
Abderrahim Benslimane,~\IEEEmembership{Senior Member,~IEEE}, 
Jiangtian Nie,~\IEEEmembership{Member,~IEEE}, 
Arumugam Nallanathan,~\IEEEmembership{Fellow,~IEEE}, 
Nuocheng Yang, 
Theodoros A. Tsiftsis,~\IEEEmembership{Senior Member,~IEEE}, 
and Marie Siew,~\IEEEmembership{Member,~IEEE}

        % <-this % stops a space
\vspace{-24pt}   % -18pt

\thanks{This work was supported by A*STAR under its RIE2025 IAF-ICP (Award H25-MCP3438).
\textit{(Corresponding author: Marie Siew.)}}% <-this % stops a space

% \thanks{Manuscript received April 19, 2021; revised August 16, 2021.}
\thanks{Xing Chang and Marie Siew are with the Information Systems Technology and Design Pillar, Singapore University of Technology and Design, Singapore 487372 (e-mail: xing\_chang@sutd.edu.sg; marie\_siew@sutd.edu.sg).} 

\thanks{Mohammad S. Obaidat is with the King Abdullah II School of Information Technology, The University of Jordan, Amman 11942, Jordan (e-mail: msobaidat@gmail.com).} 

\thanks{Muhammad Khurram Khan is with the Center of Excellence in Information Assurance, King Saud University, Riyadh 11653, Saudi Arabia (e-mail: mkhurram@ksu.edu.sa).} 

\thanks{Kapal Dev is with the Department of Computer Science, Munster Technological University, Bishopstown, Cork, T12 P928, Ireland (e-mail: kapal.dev@ieee.org).}

\thanks{Kai Han is with the School of Electronics and Information Engineering, Anhui University, Hefei 230601, China (e-mail: hankai20@mails.ucas.ac.cn).} 

\thanks{Abderrahim Benslimane is with the Laboratoire Informatique d’Avignon (LIA), University of Avignon, 84029 Avignon, France (e-mail: abderrahim.benslimane@univ-avignon.fr).} 

\thanks{Jiangtian Nie is with the Department of Computer Science, University of Aberdeen, Aberdeen AB24 3FX, U.K. (e-mail: jiangtian.nie@abdn.ac.uk).} 

\thanks{Arumugam Nallanathan is with the School of Electronic Engineering and Computer Science, Queen Mary University of London, E1 4NS London, U.K., and also with the Department of Electronic Engineering, Kyung Hee University, Yongin-si, Gyeonggi-do 17104, South Korea (e-mail: a.nallanathan@qmul.ac.uk).} 

\thanks{Nuocheng Yang is with the Beijing Laboratory of Advanced Information Network, Beijing University of Posts and Telecommunications, Beijing 100876, China (e-mail: yangnuocheng@bupt.edu.cn).} 

\thanks{Theodoros~A.~Tsiftsis is with the Department of Informatics \& Telecommunications, University of Thessaly, Lamia 35100, Greece (e-mail: tsiftsis@uth.gr).}
}

% The paper headers
\markboth{Journal of \LaTeX\ Class Files,~Vol.~14, No.~8, August~2021}%
{Shell \MakeLowercase{\textit{et al.}}: A Sample Article Using IEEEtran.cls for IEEE Journals}

% \IEEEpubid{0000--0000/00\$00.00~\copyright~2021 IEEE}
% Remember, if you use this you must call \IEEEpubidadjcol in the second
% column for its text to clear the IEEEpubid mark.

\maketitle

\begin{abstract}
Federated learning (FL) enables mobile clients to train a shared model while keeping raw data local. Static clients with stable connectivity can return their updates on time. As clients move, changes in network topology and wireless connectivity can interrupt update delivery, and new environments can change what clients observe. Existing surveys cover communication efficiency, data heterogeneity, and privacy preservation, but few use client mobility as the organizing principle. This survey analyzes how mobility affects client participation, local data distributions, and privacy-preserving mechanisms, and shows that these effects are interrelated. Repeated upload failures under short contact times can leave the affected clients' data underrepresented in training. This bias stems from participation, not from changes in local data. The same failures can leave too few recovery shares for secure aggregation and worsen the privacy--utility trade-off of differential privacy. These findings lead to a mobility-centered taxonomy of methods for participation management, adaptation to data heterogeneity and distribution shifts, and privacy preservation. For each category, the survey assesses whether the methods' assumptions hold as clients move, and for participation management, it compares the mobility models and datasets used in evaluation. Applications in vehicular networks, unmanned aerial vehicle systems, low Earth orbit satellite networks, and mobile robotics illustrate how distinct mobility patterns shape communication opportunities and local observations. Finally, open issues are discussed, from spatial intelligence, evolving multimodal foundation models, and embodied agents to cross-domain trust and public benchmarks.
\end{abstract}


\section{Introduction}

\IEEEPARstart{M}{obile} networks increasingly combine wireless connectivity with edge computing, sensing, and artificial intelligence (AI). The 3rd Generation Partnership Project (3GPP) has begun to apply AI and machine learning to the 5G radio access network (RAN) for energy saving, load balancing, and mobility optimization~\cite{ref014}, and to the 5G air interface for channel state information feedback, beam management, and positioning~\cite{ref0141}. The IMT-2030 framework for sixth-generation (6G) systems goes further and envisions distributed model training as a network capability in its \emph{Artificial Intelligence and Communication} usage scenario~\cite{ref010}. Such training can draw on mobile clients such as smartphones, connected vehicles, unmanned aerial vehicles (UAVs), and wearable devices, which collect and process data locally~\cite{ref101,ref204}. Their observations of user behavior, service demand, environments, and network states support mobile edge intelligence~\cite{ref206,ref207}.
\vspace{-6pt}

\subsection{Federated Learning for Distributed Intelligence in Mobile Networks}
Applications such as traffic prediction~\cite{ref517}, environmental monitoring~\cite{ref527}, remote sensing image analysis~\cite{ref540}, and autonomous navigation~\cite{ref548} need models that perform reliably across diverse environments. The data of a single client, however, cover only a limited range of conditions. For example, vehicles on different routes meet different traffic and weather, and UAVs on separate missions survey distinct areas. Learning from multiple clients broadens the conditions represented in training~\cite{ref101,ref206,ref207}.

The conventional approach transfers the raw data of dispersed clients to a cloud or edge server for centralized training~\cite{ref101}. In mobile networks, this approach has three limitations. First, uploading large volumes of raw data, such as images and videos, consumes wireless bandwidth and delays training. Second, central collection raises privacy and data-sharing concerns~\cite{ref1011}, because local records may reveal locations, trajectories, and behavioral patterns~\cite{ref102}. Third, storing and processing raw data from many clients strains server resources and limits scalability.

Federated learning (FL) avoids these limitations by keeping raw data local and using the computing resources of mobile clients. In each round, a cloud or edge server sends the global model to selected clients, which train it on their own data, and the server aggregates the returned updates~\cite{ref458}.

Mobile network standards already support FL. In the 5G core, 3GPP specifies horizontal FL among network data analytics function (NWDAF) instances in Release~18 and vertical FL between NWDAFs and application functions in Release~19~\cite{ref011}. The O-RAN Alliance describes a deployment in which near-real-time RAN intelligent controllers train models locally and a non-real-time controller aggregates their updates~\cite{ref013}.

Existing studies have examined how to train under limited communication and computation resources, learn from heterogeneous local data, and limit privacy leakage through exchanged updates~\cite{ref103,ref202,ref102}. In mobile networks, the answer to each also depends on how clients move. For example, 3GPP Release~18 already lets an FL application ask the 5G core to recommend devices based on their current and past locations and direction of movement~\cite{ref012}. Movement can both benefit and impair FL. As clients pass through coverage, more of them take part in training, which increases the amount and diversity of data that FL can use~\cite{ref1010}. Moving clients can also carry models between otherwise disconnected roadside units~\cite{ref433} or parts of a decentralized network~\cite{ref02401}. Yet the same movement can disrupt update delivery, shift local data distributions, and undermine privacy-preserving mechanisms.
\vspace{-6pt}

\subsection{Client Mobility: Implications for Federated Learning}
Mobile clients may enter or leave wireless coverage, switch between access points or edge servers, or lose connectivity before uploading their updates~\cite{ref413,ref428,ref417}. As they move between environments, the observations they add to their local datasets also change. These changes affect which clients contribute to aggregation, what data their updates represent, and whether participation meets the requirements of privacy-preserving mechanisms~\cite{ref104,ref107,ref108}. Mobility therefore shapes FL through three interrelated aspects.

\begin{itemize}
\item \textit{Client participation.}
Mobility limits the time available for local training and update delivery. In static settings, the server can wait for all selected clients. A mobile client, however, may lose its connection before it finishes uploading~\cite{ref413,ref417}, so training and upload must finish within its remaining contact time. In cellular networks, conditional handover and dual active protocol stack handover reduce handover failures and interruption time~\cite{ref015}, but even with a successful handover, an update can miss the aggregation deadline. The clients whose updates are aggregated may thus differ from those selected and vary across rounds. If clients with short or rare contacts repeatedly miss aggregation, their data become underrepresented, even when they hold abundant task-relevant data~\cite{ref102,ref104}.

\item \textit{Data heterogeneity and distribution shifts.}
Clients at different locations observe different environments, so local data distributions differ across space. As clients add new observations, their distributions also change over time, for example when a vehicle moves from urban roads to highways. The extent of this change depends on the task and on how observations are retained or replaced~\cite{ref2012}. Even when local data distributions stay the same, movement across edge service areas changes which clients contribute to each aggregator and thus the data mix it aggregates~\cite{ref104,ref428}. Movement that spreads contributions more evenly across aggregators can also reduce the heterogeneity across them~\cite{ref024}.

\item \textit{Privacy preservation.}
Model updates can still reveal sensitive information through gradient inversion~\cite{ref105} and membership inference~\cite{ref106}. Differential privacy (DP)~\cite{ref1012} and secure aggregation~\cite{ref1013} mitigate this leakage, but both place requirements on participation. In masking-based secure aggregation, the server removes masks with recovery shares from clients, and mobility-induced dropouts can leave too few shares for aggregation to succeed~\cite{ref107}. When clients contribute DP noise with their updates, failed uploads can leave too little noise to meet the target guarantee. Adding more noise per client to tolerate dropouts lowers utility when fewer clients drop out than expected~\cite{ref1014}. Privacy mechanisms therefore need to account for time-varying availability in protocol execution, noise calibration, and privacy accounting.
\end{itemize}
\vspace{-6pt}

\subsection{Motivation and Contributions}

Existing surveys review FL in mobile edge networks~\cite{ref016} and the Internet of Things (IoT)~\cite{ref017,ref201}, or examine specific topics, including communication efficiency and network topology~\cite{ref202,ref203}, heterogeneity and continual learning~\cite{ref2010,ref2012}, and privacy preservation~\cite{ref2013,ref2014}. Others focus on application domains such as mobile network management~\cite{ref204}, mobility applications~\cite{ref205}, connected and automated vehicles~\cite{ref206}, satellite constellations~\cite{ref018}, and autonomous swarms~\cite{ref207}.

Most of these surveys discuss client mobility briefly, if at all, and mainly as a cause of intermittent connectivity to be handled by client selection and scheduling. Reviews that examine mobility more closely either focus on system-specific design, such as scheduling training around predictable satellite contacts~\cite{ref018} or jointly optimizing swarm trajectories and learning~\cite{ref207}, or treat mobility as the target of learning, such as traffic-flow and next-location prediction~\cite{ref205}. Technical studies of mobility-aware FL likewise exploit, control, or compensate for mobility in one setting. For example, the effect of user speed on FL is quantified under a single-cell random-walk model~\cite{ref1010}. The effects of client mobility on FL have not been analyzed systematically. In particular, it remains unclear how mobility changes the conditions on which FL methods rely and whether their assumptions still hold when clients move.

To address this gap, this survey adopts physical client mobility as its organizing principle. The three effects outlined in Section~\uppercase\expandafter{\romannumeral1}-B are interrelated. Repeated dropouts during upload can leave the affected clients' data underrepresented even when local data distributions stay the same. The same dropouts can leave secure aggregation with too few recovery shares or distributed DP with too little client-contributed noise. Treating mobility only as a connectivity constraint reduces such dropouts to a scheduling problem and overlooks these consequences. The reviewed methods are therefore organized into participation management, adaptation to data heterogeneity and distribution shifts, and privacy preservation, and their assumptions are examined under mobility. Table~\ref{tab:related_surveys} compares this survey with existing reviews and distinguishes coverage of a topic from analysis of how mobility affects it. The main contributions are as follows.

\begin{itemize}
\item
This survey analyzes how mobility affects FL through connection opportunities and local observations. It distinguishes the clients selected for training from those whose updates are aggregated. It examines how local data differ across clients and shift over time, and how changes in the contributing clients shift the effective training distribution. It also assesses how dropouts affect secure aggregation recovery and DP noise calibration.

\item
A mobility-centered taxonomy covers participation management, adaptation to data heterogeneity and distribution shifts, and privacy preservation. The reviewed methods are compared by how they use contact time, how they handle evolving local data, and what they assume about participation and dropouts. For participation management, the mobility models and datasets used in evaluation are also compared. These comparisons identify when each method applies in mobile networks.

\item
Representative FL applications in vehicular networks, UAV systems, low Earth orbit (LEO) satellite networks, and mobile robotics are reviewed for perception, mapping, and decision-making. The review compares how road-bound vehicle travel, adjustable UAV flight, predictable satellite orbits, and task-driven robot movement determine what clients observe and when they communicate, and thus how training is organized.

\item
Open questions are identified on how FL can adapt as clients move between environments and connect to different peers or servers. Three concern what mobile clients learn, namely shared environment models for spatial intelligence, evolving multimodal foundation models, and the policies of embodied agents. The other three concern coordinating sensing, computation, and communication for learning; maintaining privacy, trust, and incentives across service domains; and evaluating mobile FL on public benchmarks and testbeds.
\end{itemize}
\vspace{-6pt}

\begin{figure*}[!t]
\centering
\includegraphics[width=6.5in]{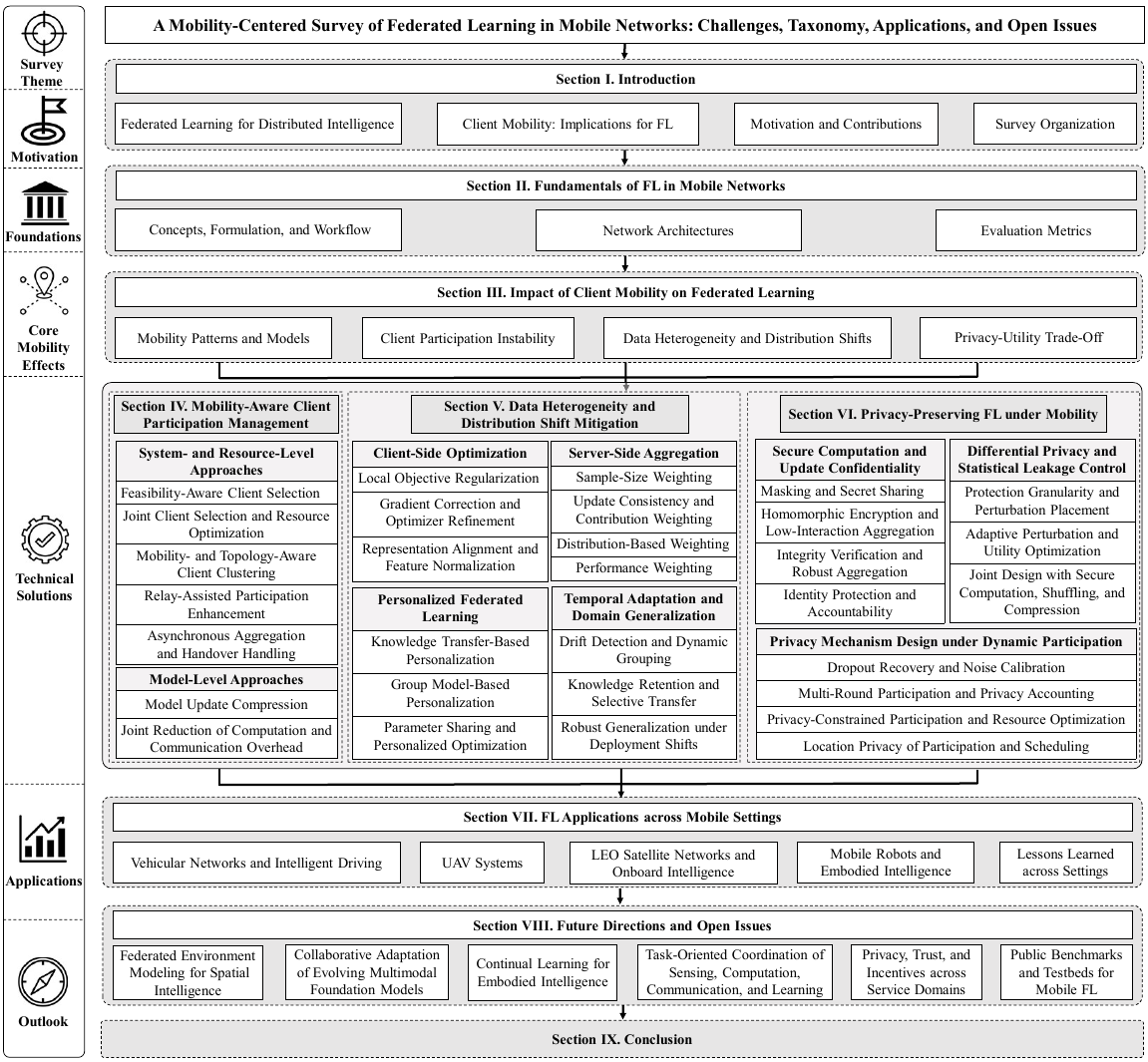}
\caption{Survey structure, main topics in each section, and relationships among sections.}
\label{fig:structure}
\end{figure*}

\subsection{Organization of This Survey}

Fig.~\ref{fig:structure} outlines the survey. Section~\uppercase\expandafter{\romannumeral2} introduces the fundamentals of FL, and Section~\uppercase\expandafter{\romannumeral3} analyzes how mobility affects participation, data, and privacy. Sections~\uppercase\expandafter{\romannumeral4}--\uppercase\expandafter{\romannumeral6} review participation management, adaptation to data heterogeneity and distribution shifts, and privacy preservation. Section~\uppercase\expandafter{\romannumeral7} presents applications, Section~\uppercase\expandafter{\romannumeral8} discusses open issues, and Section~\uppercase\expandafter{\romannumeral9} concludes the survey.
\vspace{-6pt}

\providecommand{\CSurveyYes}{}
\renewcommand{\CSurveyYes}{\mbox{\fontsize{9}{9}\selectfont\ding{51}}}
\providecommand{\CSurveyPartial}{}
\renewcommand{\CSurveyPartial}{\mbox{\fontsize{8.6}{8.6}\selectfont$\bigcirc$}}
\providecommand{\CSurveyNone}{}
\renewcommand{\CSurveyNone}{\textendash}
\providecommand{\CSurveyLink}{}
\renewcommand{\CSurveyLink}{\textsuperscript{\fontsize{6.2}{6.2}\selectfont M}}

\ifdefined\CSurveyCellWidth\else\newlength{\CSurveyCellWidth}\fi

\begin{table*}[tp]
\centering
\caption{Comparison of Related Surveys by Scope, Technical Coverage, and Client Mobility Analysis}
\label{tab:related_surveys}
\begingroup
\scriptsize
\setlength{\tabcolsep}{1.5pt}
\arrayrulecolor{black}
\setlength{\arrayrulewidth}{0.15pt}
\setlength{\extrarowheight}{0.3pt}
\renewcommand{\arraystretch}{1.00}
\setlength{\CSurveyCellWidth}{\dimexpr\textwidth-18\tabcolsep\relax}

\begin{tabular}{
 >{\raggedright\arraybackslash}m{0.139\CSurveyCellWidth}
 >{\raggedright\arraybackslash}m{0.296\CSurveyCellWidth}
 >{\centering\arraybackslash}m{0.062\CSurveyCellWidth}
 >{\centering\arraybackslash}m{0.063\CSurveyCellWidth}
 >{\centering\arraybackslash}m{0.094\CSurveyCellWidth}
 >{\centering\arraybackslash}m{0.097\CSurveyCellWidth}
 >{\centering\arraybackslash}m{0.079\CSurveyCellWidth}
 >{\centering\arraybackslash}m{0.088\CSurveyCellWidth}
 >{\centering\arraybackslash}m{0.082\CSurveyCellWidth}}
\toprule[0.8pt]
& & & &
\multicolumn{5}{c}{\bfseries Technical Coverage} \\
\cmidrule(lr){5-9}
& & & & &
\multicolumn{2}{c}{\bfseries Data} &
\multicolumn{2}{c}{\bfseries Privacy} \\
\cmidrule(lr){6-7}\cmidrule(lr){8-9}
\multirow{-3}{=}{\centering\bfseries Related Survey} &
\multirow{-3}{=}{\centering\bfseries Focus and Key Contribution} &
\multirow{-3}{=}{\centering\bfseries Mobile Domains} &
\multirow{-3}{=}{\centering\bfseries Mobility\newline Impact} &
\multirow{-2}{=}{\centering\bfseries Participation\newline Management} &
{\bfseries Cross-Client\newline Heterogeneity} &
{\bfseries Temporal\newline Adaptation} &
{\bfseries Secure\newline Computation} &
{\bfseries Differential\newline Privacy} \\
\midrule[0.5pt]

{Lim et al.\newline 2020~\cite{ref016}} & {\textbf{FL in mobile edge networks}\newline Communication, resources, and privacy} & V & \CSurveyPartial & \CSurveyYes & \CSurveyYes & \CSurveyNone & \CSurveyYes & \CSurveyYes \\
\specialrule{0.15pt}{0pt}{0pt}
{Nguyen et al.\newline 2021~\cite{ref017}} & {\textbf{FL for IoT}\newline FL-enabled IoT services and applications} & V, U, R & \CSurveyNone & \CSurveyPartial & \CSurveyPartial & \CSurveyNone & \CSurveyYes & \CSurveyYes \\
\specialrule{0.15pt}{0pt}{0pt}
{Khan et al.\newline 2021~\cite{ref201}} & {\textbf{FL for IoT}\newline Device--edge--cloud design taxonomy} & V & \CSurveyPartial & \CSurveyYes\CSurveyLink & \CSurveyYes & \CSurveyNone & \CSurveyYes & \CSurveyYes \\
\specialrule{0.15pt}{0pt}{0pt}
{Jia et al.\newline 2025~\cite{ref202}} & {\textbf{Communication-efficient FL}\newline Compression, scheduling, over-the-air FL} & V, U & \CSurveyPartial & \CSurveyYes\CSurveyLink & \CSurveyYes & \CSurveyNone & \CSurveyNone & \CSurveyNone \\
\specialrule{0.15pt}{0pt}{0pt}
{Wu et al.\newline 2024~\cite{ref203}} & {\textbf{Network topology}\newline FL topology taxonomy and trade-offs} & V & \CSurveyPartial & \CSurveyYes\CSurveyLink & \CSurveyYes & \CSurveyNone & \CSurveyYes & \CSurveyNone \\
\specialrule{0.15pt}{0pt}{0pt}
{Lee et al.\newline 2024~\cite{ref204}} & {\textbf{Mobile network management}\newline FL from access to core networks} & U & \CSurveyNone & \CSurveyYes & \CSurveyYes & \CSurveyNone & \CSurveyPartial & \CSurveyPartial \\
\specialrule{0.15pt}{0pt}{0pt}
{Gecer and Garbinato\newline 2024~\cite{ref205}} & {\textbf{Mobility applications}\newline Participant roles and FL architectures} & V, U & \CSurveyNone & \CSurveyYes & \CSurveyYes & \CSurveyNone & \CSurveyPartial & \CSurveyPartial \\
\specialrule{0.15pt}{0pt}{0pt}
{Chellapandi et al.\newline 2024~\cite{ref206}} & {\textbf{Vehicular FL}\newline Architectures, modalities, applications} & V & \CSurveyPartial & \CSurveyYes & \CSurveyYes\CSurveyLink & \CSurveyPartial & \CSurveyPartial & \CSurveyPartial \\
\specialrule{0.15pt}{0pt}{0pt}
{Matthiesen et al.\newline 2024~\cite{ref018}} & {\textbf{Satellite FL}\newline Connectivity-based taxonomy, scheduling} & S & \CSurveyYes & \CSurveyYes\CSurveyLink & \CSurveyPartial & \CSurveyNone & \CSurveyNone & \CSurveyNone \\
\specialrule{0.15pt}{0pt}{0pt}
{Hou et al.\newline 2026~\cite{ref207}} & {\textbf{Autonomous swarm learning}\newline Swarm dynamics and FL methods} & V, U, R & \CSurveyPartial & \CSurveyYes\CSurveyLink & \CSurveyYes & \CSurveyNone & \CSurveyNone & \CSurveyNone \\
\specialrule{0.15pt}{0pt}{0pt}
{Quan et al.\newline 2026~\cite{ref208}} & {\textbf{Cyber-physical systems}\newline Architectures, learning, and privacy} & V, U & \CSurveyNone & \CSurveyYes & \CSurveyYes & \CSurveyPartial & \CSurveyPartial & \CSurveyPartial \\
\specialrule{0.15pt}{0pt}{0pt}
{Kapoor and Kumar\newline 2025~\cite{ref209}} & {\textbf{Urban sensing}\newline Attacks, defenses, and incentives} & V, U & \CSurveyNone & \CSurveyYes & \CSurveyPartial & \CSurveyNone & \CSurveyYes & \CSurveyYes \\
\specialrule{0.15pt}{0pt}{0pt}
{Ye et al.\newline 2023~\cite{ref2010}} & {\textbf{FL heterogeneity}\newline Heterogeneity taxonomy and remedies} & -- & \CSurveyNone & \CSurveyYes & \CSurveyYes & \CSurveyPartial & \CSurveyPartial & \CSurveyYes \\
\specialrule{0.15pt}{0pt}{0pt}
{Huang et al.\newline 2024~\cite{ref2011}} & {\textbf{Generalization, robustness, fairness}\newline Taxonomy and algorithm benchmarks} & -- & \CSurveyNone & \CSurveyYes & \CSurveyYes & \CSurveyNone & \CSurveyNone & \CSurveyNone \\
\specialrule{0.15pt}{0pt}{0pt}
{Li et al.\newline 2026~\cite{ref2012}} & {\textbf{Non-centralized continual learning}\newline Taxonomy and benchmarks} & V, U & \CSurveyPartial & \CSurveyYes\CSurveyLink & \CSurveyYes & \CSurveyYes & \CSurveyNone & \CSurveyYes \\
\specialrule{0.15pt}{0pt}{0pt}
{Zhao et al.\newline 2025~\cite{ref2013}} & {\textbf{FL privacy}\newline Attacks, defenses, and policy analysis} & -- & \CSurveyNone & \CSurveyPartial & \CSurveyPartial & \CSurveyNone & \CSurveyYes & \CSurveyYes \\
\specialrule{0.15pt}{0pt}{0pt}
{Fu et al.\newline 2026~\cite{ref2014}} & {\textbf{Differential privacy}\newline DP models, protected units, accounting} & V & \CSurveyNone & \CSurveyPartial & \CSurveyPartial & \CSurveyNone & \CSurveyYes & \CSurveyYes \\
\specialrule{0.15pt}{0pt}{0pt}
{de Alwis et al.\newline 2026~\cite{ref2015}} & {\textbf{6G security}\newline Threat taxonomy and layered defenses} & V, U & \CSurveyNone & \CSurveyPartial & \CSurveyYes & \CSurveyPartial & \CSurveyPartial & \CSurveyPartial \\
\specialrule{0.15pt}{0pt}{0pt}
{Thakur et al.\newline 2025~\cite{ref2016}} & {\textbf{Energy and sustainability}\newline Energy/carbon costs and efficient FL} & V, U & \CSurveyNone & \CSurveyYes & \CSurveyYes & \CSurveyNone & \CSurveyNone & \CSurveyNone \\
\specialrule{0.15pt}{0pt}{0pt}
{Guo et al.\newline 2026~\cite{ref2017}} & {\textbf{Gradient inversion}\newline Inversion taxonomy and staged defenses} & -- & \CSurveyNone & \CSurveyNone & \CSurveyNone & \CSurveyNone & \CSurveyPartial & \CSurveyPartial \\
\specialrule{0.15pt}{0pt}{0pt}
{Qiao et al.\newline 2026~\cite{ref2018}} & {\textbf{Personalized federated intelligence}\newline Efficiency, trust, and adaptivity} & -- & \CSurveyNone & \CSurveyPartial & \CSurveyYes & \CSurveyYes & \CSurveyPartial & \CSurveyPartial \\
\specialrule{0.15pt}{0pt}{0pt}
{Ren et al.\newline 2026~\cite{ref2019}} & {\textbf{Federated foundation models}\newline Efficiency, trust, and incentives} & -- & \CSurveyNone & \CSurveyYes & \CSurveyYes & \CSurveyNone & \CSurveyNone & \CSurveyPartial \\
\specialrule{0.15pt}{0pt}{0pt}
{Wang et al.\newline 2026~\cite{ref2020}} & {\textbf{Federated analytics}\newline FA taxonomy and support for FL} & V, U & \CSurveyNone & \CSurveyYes & \CSurveyYes & \CSurveyNone & \CSurveyYes & \CSurveyYes \\
\specialrule{0.15pt}{0pt}{0pt}
\textbf{This survey} & {\textbf{Physical client mobility}\newline Taxonomy and comparison under mobility} & {V, U\newline S, R} & \CSurveyYes & \CSurveyYes\CSurveyLink & \CSurveyYes\CSurveyLink & \CSurveyYes\CSurveyLink & \CSurveyYes\CSurveyLink & \CSurveyYes\CSurveyLink \\
\bottomrule[0.8pt]
\end{tabular}
\par\vspace{2pt}
\begin{minipage}{\textwidth}
\fontsize{7.1}{8.3}\selectfont
\CSurveyYes: a dedicated section or subsection analyzes the topic or compares methods;
\CSurveyPartial: discussed only within other sections;
\CSurveyNone{}: at most passing mentions.
Superscript~\textsuperscript{M}: the analysis examines how physical client movement affects the topic and discusses methods in light of it.
For this survey, these analyses appear in Sections~\uppercase\expandafter{\romannumeral3}--\uppercase\expandafter{\romannumeral6}.
Domains of the reviewed applications:
V = vehicular and transportation systems; U = UAV systems; S = satellite networks; R = mobile robots.
\end{minipage}
\endgroup
\end{table*}

\section{Fundamentals of FL in Mobile Networks}

This section introduces the formulation and workflow of FL, its network architectures, and evaluation metrics.
\vspace{-6pt}

\subsection{Federated Learning: Concepts, Formulation, and Workflow}

\begin{figure*}[t]
\centering
\includegraphics[width=4.7in]{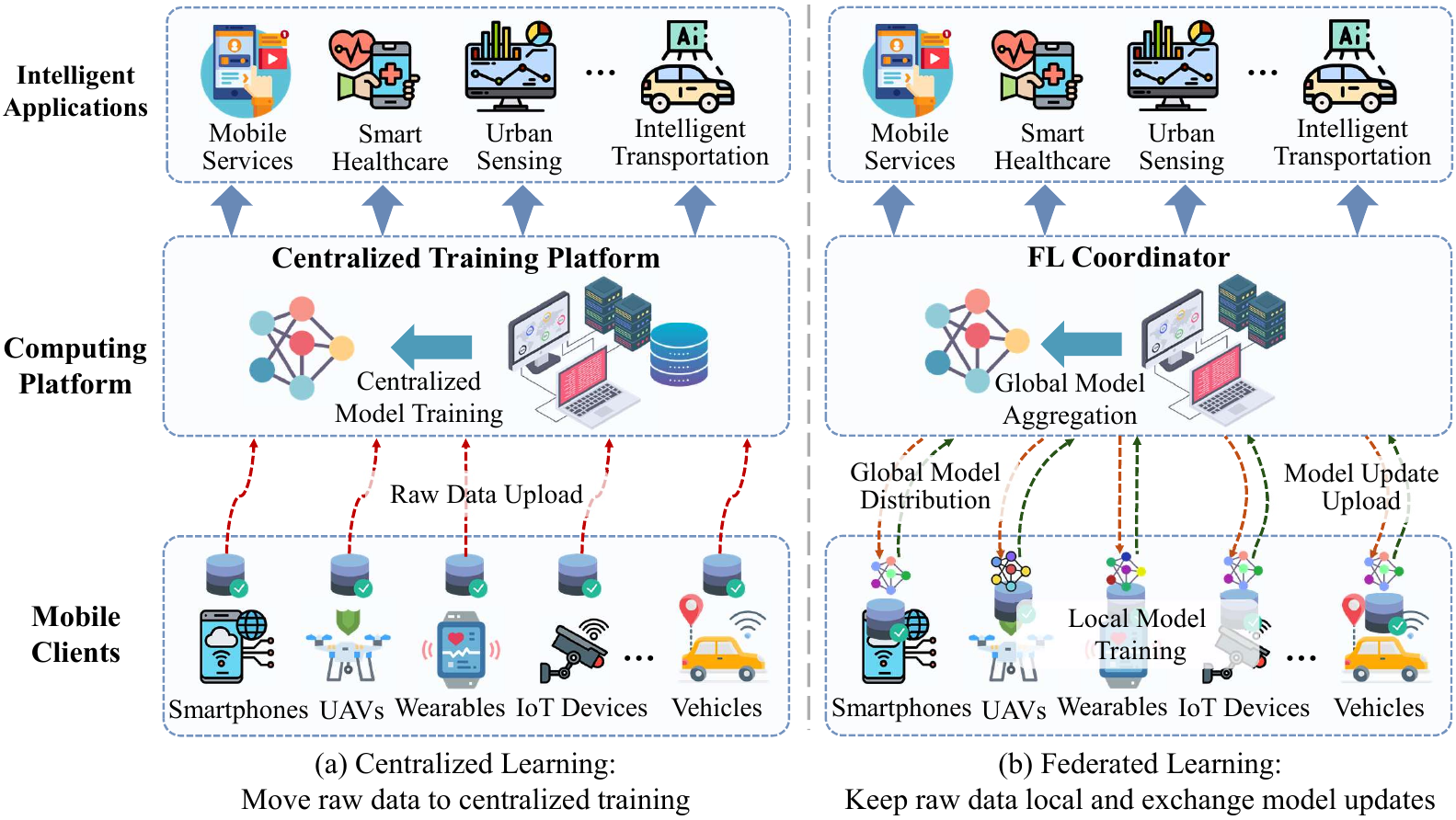}
\caption{Centralized learning and FL in mobile networks, which train models for the same applications through different workflows.}
\label{fig:FL}
\end{figure*}

Fig.~\ref{fig:FL} contrasts centralized learning, which pools raw client data in the cloud, with FL, in which clients keep their data, train locally, and send model updates to an aggregator. Federated Averaging (FedAvg) is a representative FL algorithm~\cite{ref458}.

Consider a server-coordinated FL system with $K$ clients, indexed by $\mathcal{K}=\{1,\ldots,K\}$. Client $k\in\mathcal{K}$ holds a local dataset $\mathcal{D}_k$ with $D_k=|\mathcal{D}_k|$ samples. Because of differences in user behavior, sensing environments, and mobility, these data are not independent and identically distributed (non-IID) across clients. The clients train a shared model $\mathbf{w}\in\mathbb{R}^{Z}$ with $Z$ parameters by solving
\setlength\abovedisplayskip{0.1cm}
\setlength\belowdisplayskip{0.1cm}
\begin{equation}
\mathop {\min }\limits_{\mathbf{w}} F\left( {\mathbf{w}} \right) = \sum\nolimits_{k \in \mathcal{K}} {{p _k}{F_k}\left( {{\mathbf{w}},{\mathcal{D}_k}} \right)} ,
\end{equation}
where $p_k=D_k/\sum_{j\in\mathcal{K}}D_j$ is the fraction of samples held by client $k$. The local empirical risk of client $k$ is defined as
\begin{equation}
{F_k}\left( {{\mathbf{w}},{\mathcal{D}_k}} \right) = \frac{1}{{{D_k}}}\sum\nolimits_{\xi  \in {\mathcal{D}_k}} {\ell \left( {{\mathbf{w}};\xi } \right)} ,
\end{equation}
where $\ell(\mathbf{w};\xi)$ is the loss on sample $\xi$.

Training starts from an initial global model $\mathbf{w}_0$ and proceeds in rounds. In round $t$, the server selects clients $\mathcal{S}_t\subseteq\mathcal{K}$ at random or by a scheduling policy and sends them the global model $\mathbf{w}_t$. Each selected client $k$ sets $\mathbf{w}_{k,t}^{0}=\mathbf{w}_t$ and performs $I$ local gradient steps according to
\begin{equation}
\mathbf{w}_{k,t}^{i+1}
=\mathbf{w}_{k,t}^{i}
-\eta\nabla F_k(\mathbf{w}_{k,t}^{i},\mathcal{B}_{k,t}^{i}), \quad i=0,\ldots,I-1,
\end{equation}
where $\eta$ is the learning rate and $\mathcal{B}_{k,t}^{i}\subseteq\mathcal{D}_k$ is a mini-batch. The clients then upload their models or updates. Disconnections, limited time, or insufficient resources may prevent some selected clients from finishing training or delivering their updates. The \emph{effective aggregation set} $\mathcal{S}'_t\subseteq\mathcal{S}_t$ contains the clients whose updates the server receives and aggregates. For a nonempty $\mathcal{S}'_t$, the server performs data-size-weighted FedAvg aggregation~\cite{ref458}, which yields
\begin{equation}
\mathbf{w}_{t+1}
=\sum_{k\in\mathcal{S}'_t}
\frac{D_k}{\sum_{j\in\mathcal{S}'_t}D_j}
\mathbf{w}_{k,t}^{I};
\end{equation}
otherwise, $\mathbf{w}_{t+1}=\mathbf{w}_t$. Training stops at a target validation performance, at convergence, or after a maximum number of rounds. In mobile networks, $\mathcal{S}'_t$ can differ from $\mathcal{S}_t$ and vary across rounds, which Section~\uppercase\expandafter{\romannumeral3} analyzes.

\subsection{Network Architectures for FL in Mobile Networks}

FL architectures differ in where aggregation is performed and how updates flow among clients, edge nodes, and cloud servers. Fig.~\ref{fig:NA} illustrates three representative architectures.

\subsubsection{Single-Tier FL Architecture}
A single edge or cloud server distributes the global model and aggregates the returned updates. Fig.~\ref{fig:NA}(a) shows an edge deployment in which clients reach the server through a base station~\cite{ref460}. This architecture simplifies coordination, but server capacity limits its scalability, and each update depends on the client's link to that server. A client that leaves the coverage of its serving node before finishing its upload misses the round.

\subsubsection{Hierarchical FL Architecture}
Edge servers aggregate the updates of their associated clients, and a cloud server combines the resulting edge models, as shown in Fig.~\ref{fig:NA}(b). Edge and global aggregation can occur at different intervals~\cite{ref428}. Because each edge model represents many clients, backhaul traffic falls. As clients move between service regions, however, they switch edge servers, which changes the clients behind each edge model. Coordination must track these association changes together with the aggregation intervals and the resources at each level.

\subsubsection{Decentralized FL Architecture}
\begin{figure*}[t]
\centering
\subfloat[Single-Tier FL Architecture]{%
    \includegraphics[height=1.8in,keepaspectratio]{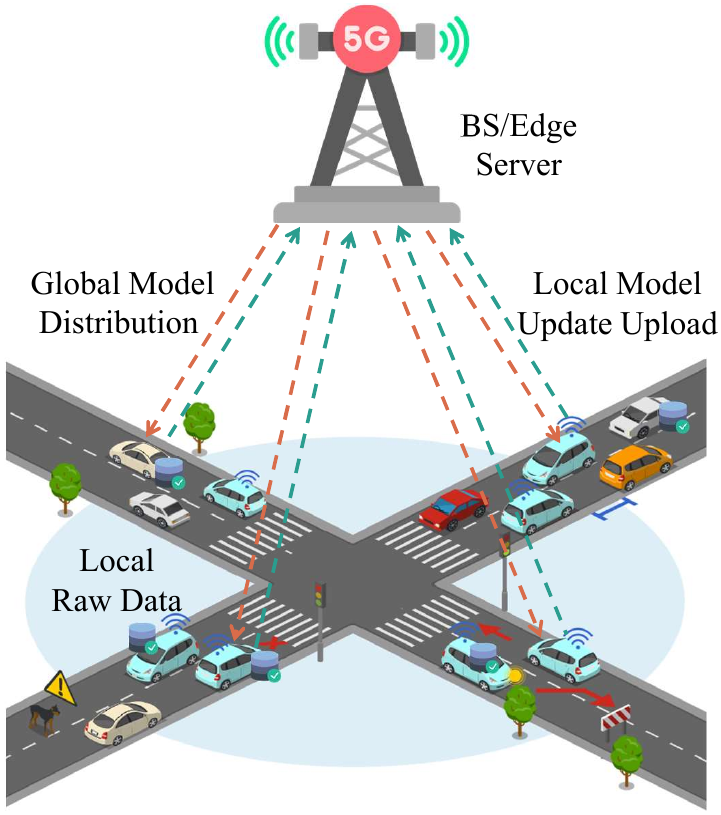}%
    \label{fig:single_tier_FL}
}
% \hfill
\hspace{0.015\textwidth}
\subfloat[Hierarchical FL Architecture]{%
    \includegraphics[height=1.8in,keepaspectratio]{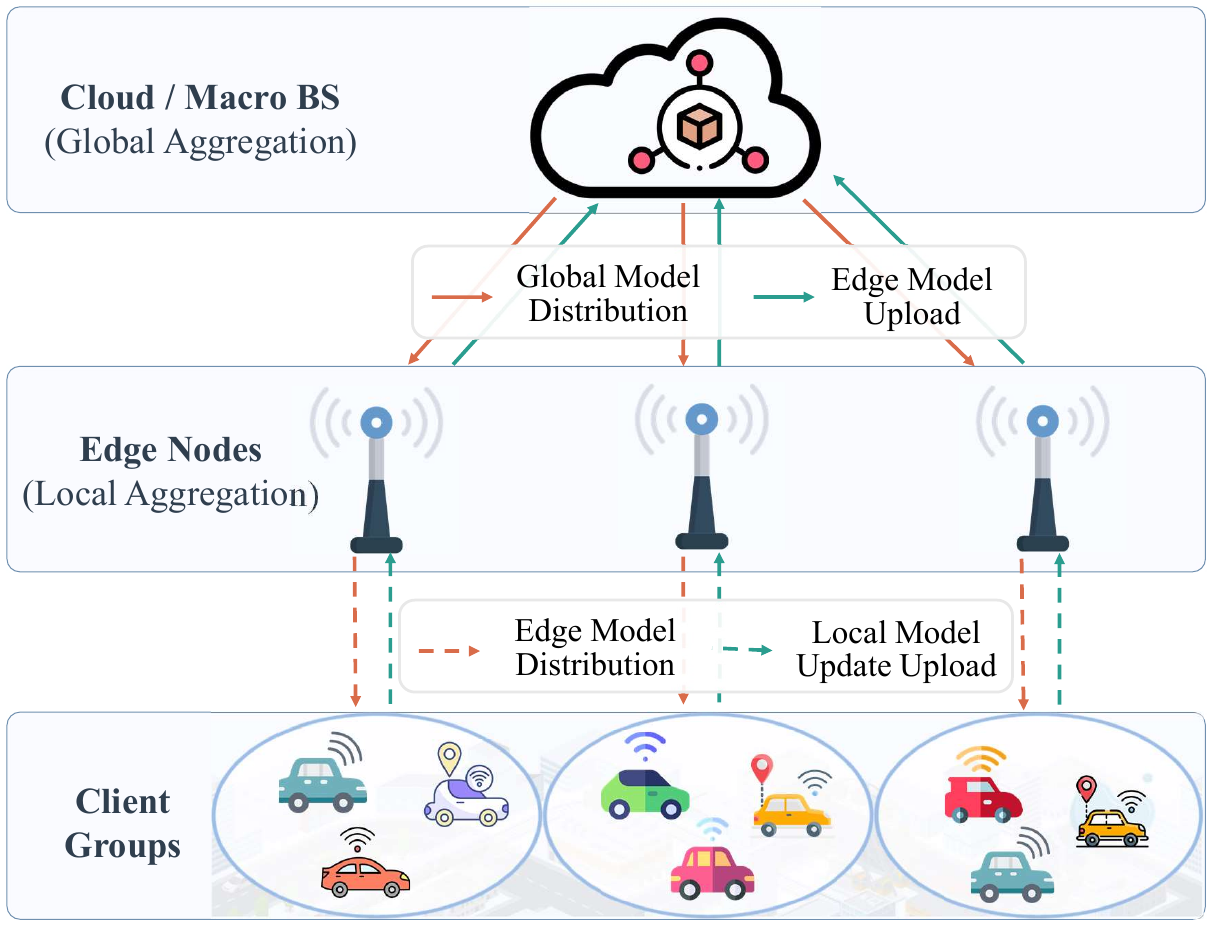}%
    \label{fig:hierarchical_FL}
}
% \hfill
\hspace{0.015\textwidth}
\subfloat[Decentralized FL Architecture]{%
    \includegraphics[height=1.8in,keepaspectratio]{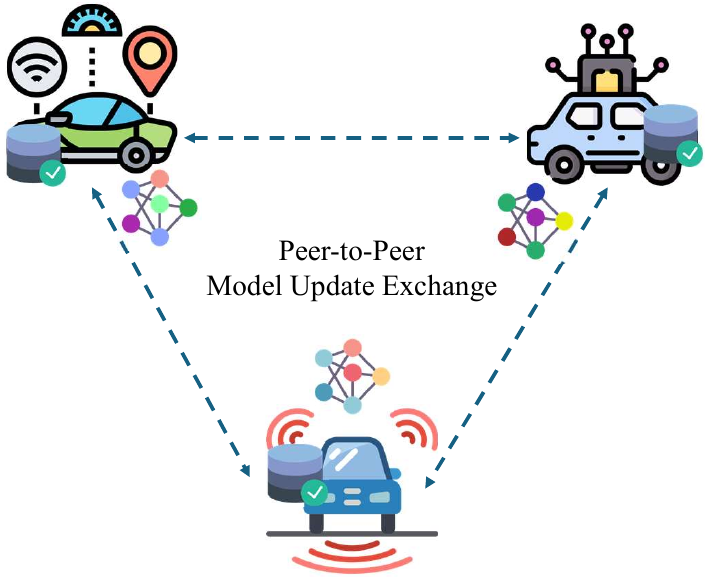}%
    \label{fig:decentralized_FL}
}
\caption{Representative FL architectures in mobile networks.
(a) A single server aggregates client updates.
(b) Edge servers aggregate client updates, and a cloud server combines
the resulting edge models.
(c) Clients exchange model updates with their neighbors and aggregate
the received updates locally.}
\label{fig:NA}
\end{figure*}

Clients exchange updates with neighbors over device-to-device, vehicle-to-vehicle (V2V), or mesh links and aggregate them locally (Fig.~\ref{fig:NA}(c)), for example by neighbor averaging~\cite{ref552} or gossip. This architecture needs no fixed infrastructure or central coordinator, but model information takes time to spread. As clients move, they meet new peers and lose existing links, so they must choose whom to exchange updates with and when, based on link availability and expected contact duration~\cite{ref02402}.

The choice of architecture therefore depends on the available infrastructure and on how mobility affects connectivity. Single-tier FL suits loads that one reliably reachable server can handle. Hierarchical FL suits multiple regions with capable edge servers and backhaul. Decentralized FL suits limited infrastructure if peer contacts spread model information fast enough.\looseness=-1
\vspace{-6pt}

\subsection{Evaluation Metrics for FL in Mobile Networks}

Standard metrics of learning performance and training cost still apply in mobile networks, but mobility changes how they are measured and interpreted. Accuracy must be measured on test data from all target environments, because their data differ. Convergence depends on participation, so the two are best reported together. Latency, communication volume, and energy must account for retransmissions and failed uploads. Two further metrics capture what these miss. The \emph{effective participation ratio} is the fraction of selected clients whose updates are aggregated, $|\mathcal{S}'_t|/|\mathcal{S}_t|$, or, per client, the fraction of its selections that yield an aggregated update. It shows whether a performance difference stems from update delivery or from the learning algorithm and whether the participation requirements of privacy mechanisms are met. Fairness concerns whether training opportunities and model performance are equitable across clients~\cite{ref2011}. Because clients with intermittent connectivity contribute fewer updates, fairness is assessed by the variance of client-level accuracy or loss together with each client's availability, selection rate, and effective participation ratio. Table~\ref{tab:evaluation_metrics} summarizes these metrics and the mobility-related implication of each.

\section{Impact of Client Mobility on Federated Learning over Mobile Networks}

This section first characterizes mobility patterns and the models used to study them. It then analyzes how mobility makes participation unstable, changes the data represented in training, and worsens the privacy--utility trade-off.
\vspace{-6pt}

\subsection{Mobility Patterns and Models}

Vehicles, UAVs, LEO satellites, and mobile robots all move, but in different ways. Vehicles are confined to roads, UAVs fly along controllable three-dimensional paths, LEO satellites follow predictable orbits, and robots move as their tasks require. The effect of mobility on FL therefore depends on the type of movement and on the model used to represent it.

\subsubsection{Mobility Patterns}
A client's movement is characterized by where it can go, how its velocity changes, and whether it moves alone or with others~\cite{ref022,ref019}. Movement may follow predefined paths, such as streets or factory aisles, or be free within an area or a volume of airspace. Velocity may vary randomly, change gradually, or follow a deterministic law, as in orbital motion, so future positions range from unpredictable to known in advance. Members of a group, such as a vehicle platoon or a UAV swarm, follow a common trajectory and therefore have correlated positions and connectivity. These patterns govern when clients can be reached and what they observe.\looseness=-1

\subsubsection{Mobility Models and Their Effects on FL}
Mobility models generate client movement for analysis and simulation~\cite{ref019}. Orbital and planned trajectories are known in advance and need no stochastic model. For other movement, the simplest models are purely random, and more realistic ones add memory, group structure, or path restrictions.

\textit{Random walk and random waypoint (RWP).} These models are purely random. A random-walk client changes direction and speed at fixed intervals, whereas an RWP client moves straight to a random destination, pauses, and repeats. Both are widely used in network analysis~\cite{ref019,ref020}, and the random walk also in FL analysis~\cite{ref1010}. Yet both change direction and speed abruptly, and RWP concentrates clients near the center of the area~\cite{ref020}.

\textit{Gauss--Markov.} This model adds memory. Speed and direction are updated from their previous values, long-term means, and Gaussian noise, and a memory parameter interpolates between memoryless motion and constant velocity~\cite{ref019}. Intermediate settings give smooth trajectories whose near-future positions can be extrapolated, as used for ground users in UAV-enabled FL~\cite{ref021}. Like the random models, it ignores roads and obstacles.\looseness=-1

\textit{Reference point group mobility (RPGM).} This model adds group structure. Each member moves randomly around a reference point that follows the common trajectory of the group~\cite{ref019}. Group membership, however, is fixed.

\textit{Road-network models.} These models add path restrictions. The simplest gives each vehicle a constant speed on a straight road through a coverage area, so its contact time follows from its position and speed~\cite{ref418,ref44501}. The Manhattan model moves clients along a street grid with random turns at intersections, and the Freeway model keeps them in lanes with speeds limited by the vehicles ahead~\cite{ref022}.

\textit{Traffic simulators and recorded traces.} Traffic simulators such as SUMO~\cite{ref023} generate trajectories on real or synthetic road maps and are widely used in vehicular FL~\cite{ref413,ref415,ref024}. Trace-driven evaluations replay trajectories recorded in real cities~\cite{ref417,ref429}. They are the most realistic, but their results depend on the city and the traffic demand.

\textit{Markov chain over cells.} For convergence analysis, FL studies often reduce movement to a Markov chain over cells or edge servers, which captures handovers but not positions within a cell~\cite{ref428,ref024}.

Whether mobility helps or hinders FL depends on the model and its assumptions. Under random-walk mobility, slow movement brings more diverse data, whereas fast movement causes more disconnections, so the FL loss first decreases and then increases with speed~\cite{ref1010}. Under Markov-chain mobility in hierarchical FL, roaming that prevents clients from uploading to their original server degrades performance~\cite{ref428}, whereas movement that carries models and data between edge servers accelerates convergence~\cite{ref024}. Under random movement on a grid, a few mobile clients connect a sparse decentralized network over time and speed up convergence, and steering them toward neighborhoods with dissimilar data raises accuracy further~\cite{ref02401}. In simulated urban traffic, vehicles differ in their probability of completing a round, and favoring those with high probabilities biases the global model unless aggregation corrects for it~\cite{ref415}. Each conclusion holds only under the model that produced it, so Section~\uppercase\expandafter{\romannumeral4} reports each representative result together with its mobility model.
\vspace{-6pt}

\begin{table*}[t]
\centering
\caption{Key Evaluation Metrics for Federated Learning in Mobile Networks}
\label{tab:evaluation_metrics}
\renewcommand{\arraystretch}{1.1}
\setlength{\tabcolsep}{3pt}
\scriptsize
\begin{tabular}{|>{\centering\arraybackslash}m{0.13\textwidth}|
                >{\raggedright\arraybackslash}m{0.35\textwidth}|
                >{\raggedright\arraybackslash}m{0.47\textwidth}|}
\hline
\textbf{Metric} & \multicolumn{1}{c|}{\textbf{Typical Measures}} & \multicolumn{1}{c|}{\textbf{Mobility-Related Implication}} \\
\hline
Test accuracy &
Accuracy or a task-specific counterpart on held-out test data &
Mobility changes which clients contribute and what they observe, so accuracy depends on which environments the training data cover \\
\hline
Convergence rate &
Rounds to a target loss or accuracy; loss or gradient norm versus rounds &
Mobility changes which updates are aggregated, so progress per round varies \\
\hline
Training latency &
Time per round; total time to a target accuracy or loss &
Link variation, disconnections, and short contacts lengthen rounds, so fewer rounds need not mean shorter training \\
\hline
Communication volume &
Bits per client per round; total volume to a target accuracy or loss &
Larger updates are more likely to be cut off within a contact; retransmissions and failed uploads add volume \\
\hline
Energy consumption &
Energy per round or per client; total energy to a target accuracy or loss &
Retransmissions and training for updates excluded from aggregation add energy \\
\hline
Effective participation ratio &
Fraction of selected clients whose updates are aggregated, per round or per client &
Short contacts, disconnections, and handover delays lower the ratio, which slows training and can violate the participation requirements of privacy mechanisms \\
\hline
Fairness &
Variance of client-level accuracy or loss; per-client availability, selection rate, and effective participation ratio &
Clients with intermittent connectivity contribute fewer updates, and their poorer performance can be hidden by a high average accuracy \\
\hline
\end{tabular}
\end{table*}
\vspace{-6pt}

\subsection{Mobility-Induced Client Participation Instability}

Mobility affects client participation at two stages of an FL round.
It determines which clients lie within the coverage of a serving node and are thus eligible for selection, and whether a selected client stays in coverage long enough to deliver its update.
Without handover, a selected client $k$ contributes to the aggregation in round $t$ only if
\begin{equation}
\Delta_{k,t}^{\mathrm{cmp}}+\Delta_{k,t}^{\mathrm{up}}\le \Delta_{k,t}^{\mathrm{con}},
\label{eq:contact_condition}
\end{equation}
where $\Delta_{k,t}^{\mathrm{cmp}}$, $\Delta_{k,t}^{\mathrm{up}}$, and $\Delta_{k,t}^{\mathrm{con}}$ denote its local training time, upload time, and remaining contact time with the serving node when training starts, respectively.
This requirement is called the contact-time condition.
The training and upload times depend on the workload, computing resources, update size, and uplink rate, whereas the contact time depends on the client's position, speed, and direction relative to the serving node.
A client can thus finish local training and still lose contact before its upload completes, so the effective aggregation set $\mathcal{S}'_t$ can be a strict subset of the selected set $\mathcal{S}_t$.
The variation of $\mathcal{S}'_t$ across rounds is called participation instability.
The effective participation ratio $\rho_t=|\mathcal{S}'_t|/|\mathcal{S}_t|$ reflects only the dropouts after selection.

Participation instability affects FL in three ways.
First, each aggregation includes a changing subset of the selected clients, so training converges more slowly and fluctuates more.
Second, an update that misses aggregation wastes the resources already spent on it.
Third, clients with short contact times or long training or upload times contribute less often than others.
If they hold data that other clients rarely observe, the global model becomes biased toward frequent contributors.
Client selection and resource scheduling therefore need to consider how likely each client is to deliver its update and how often it has contributed.

A simulation illustrates how participation instability affects FL performance.
Eligibility and dropouts follow from vehicle movement rather than from preset dropout probabilities.
Consider $50$ vehicles in a $2$~km~$\times$~$2$~km area.
A roadside unit (RSU) at the center hosts the FL server and has a coverage radius of $300$~m.
Three settings are compared.
In the static setting, all vehicles are parked within coverage.
In the urban and highway settings, vehicles move according to the random waypoint model of Section~\uppercase\expandafter{\romannumeral3}-A with zero pause time.
Their speeds are drawn uniformly from $5$ to $15$~m/s and from $20$ to $30$~m/s, respectively.
At the start of each round, the RSU selects up to five vehicles uniformly at random from those within coverage.
The training and upload times of each vehicle are simulated rather than preset.
The remaining contact time of a selected vehicle is the time from selection until it leaves the coverage area.
The vehicle's update is aggregated if~\eqref{eq:contact_condition} holds and dropped otherwise.

The learning task is traffic sign recognition on the BelgiumTS dataset~\cite{ref415}.
The dataset contains $7{,}095$ images of $62$ classes, divided into $4{,}575$ training and $2{,}520$ test images.
Images are resized to $28\times28$ pixels.
Local data are non-IID.
Each vehicle holds images of five classes, and each class is split evenly among the vehicles that hold it.
The model is a convolutional neural network with two $5\times5$ convolutional layers and three fully connected layers.
It has $19{,}138$ parameters.
Local training uses $I=20$ steps of stochastic gradient descent (SGD) with a learning rate of $0.01$, a batch size of $8$, and a momentum of $0.5$.
The server aggregates the received updates by FedAvg.
Each round lasts $30$~s, which exceeds any training and upload time.
An update is thus lost only when the vehicle leaves the coverage area.
Each setting is run $10$ times for $1{,}000$ rounds.

\begin{figure}[!t]
\centering
\includegraphics[width=2.6in]{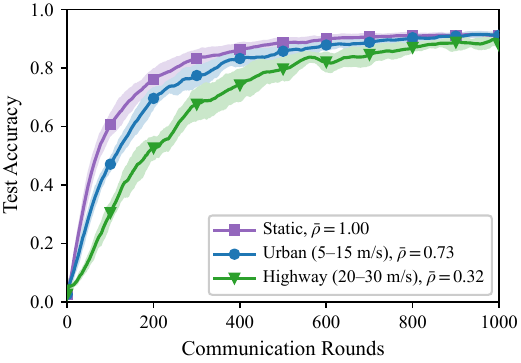}
\caption{Test accuracy over communication rounds in the static, urban, and highway settings.}
\label{fig:client-acc-loss}
\end{figure}

Fig.~\ref{fig:client-acc-loss} shows the test accuracy over communication rounds.
Participation instability slows convergence and wastes local training.
Averaged over rounds and runs, the effective participation ratio $\bar{\rho}$ is $1.00$, $0.73$, and $0.32$ in the static, urban, and highway settings, respectively.
The results reflect the three effects described above.
First, convergence slows.
The mean accuracy reaches $0.8$ after about $250$, $350$, and $510$ rounds, respectively, so the highway setting needs about twice as many rounds as the static setting.
Accuracy in the highway setting also fluctuates more across rounds and runs.
Second, local training is wasted.
In the highway setting, $68\%$ of the selected clients fail to deliver their updates, and about one in six rounds receives no update.
Third, some clients contribute less often than others.
However, their data are no rarer than those of other clients, so no class is consistently left out of training.
The global model thus shows little bias: over the last $50$ rounds, the mean accuracy is $0.91$, $0.91$, and $0.89$, respectively.
When mobility also shapes the data a client collects, infrequent contributors may hold rare data, and the global model then becomes biased toward frequent contributors.\looseness=-1

\subsection{Mobility-Induced Data Heterogeneity and Distribution Shifts}

Client mobility also affects local data distributions, both across clients and within each client over time.
Vehicles on urban roads and on highways collect images of different traffic scenes, so their local datasets differ.
A vehicle that moves between these environments also adds new scenes to its own dataset.\looseness=-1

\begin{figure}[!t]
\centering
\includegraphics[width=3.4in]{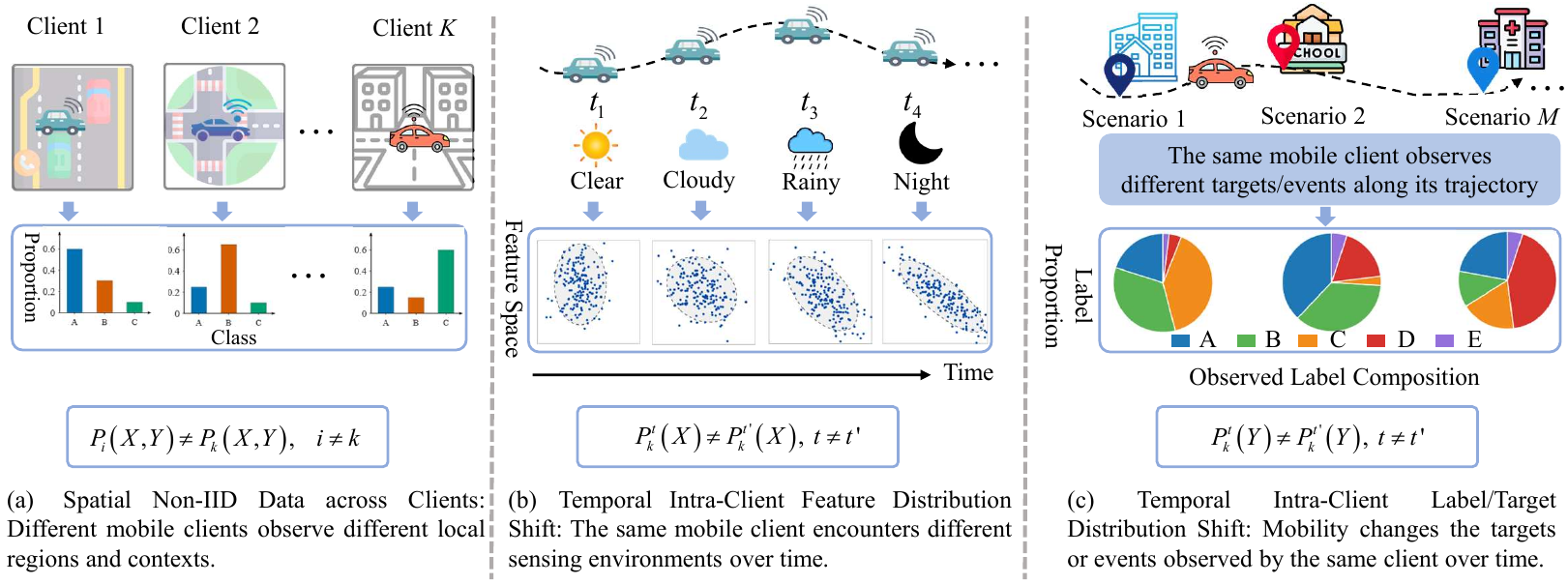}
\caption{Mobility-induced data heterogeneity and distribution
shifts in FL over mobile networks.
(a) Spatial differences in local training distributions across clients.
(b) Temporal changes in a client's input distribution.
(c) Temporal changes in a client's label or target distribution.
}
\label{fig:mobility_data_shift}
\end{figure}

Fig.~\ref{fig:mobility_data_shift} illustrates these effects.
Across clients, data collected in different regions or sensing environments may differ in class proportions or appearance (Fig.~\ref{fig:mobility_data_shift}(a)), so that
\begin{equation}
P_i^t(X,Y) \neq P_k^t(X,Y),
\quad i,k\in\mathcal{K},\; i\neq k,
\end{equation}
where $P_k^t(X,Y)$ is the joint distribution of the input $X$ and its label or prediction target $Y$ in the local training data of client $k$ at round $t$.

Within a client, changes in illumination, weather, viewpoint, or sensing quality alter how objects appear (Fig.~\ref{fig:mobility_data_shift}(b)).
For example, a stop sign captured in rain looks darker and blurrier, but it is still a stop sign.
As such observations enter the local dataset, the input distribution shifts across rounds:
\begin{equation}
P_k^t(X) \neq P_k^{t'}(X), \quad t \neq t'.
\end{equation}
If $P_k^t(Y\mid X)$ remains unchanged, this change is called covariate shift.

Mobility also changes which objects a client encounters and how often (Fig.~\ref{fig:mobility_data_shift}(c)).
For example, a vehicle sees more parking signs in a city and more curve warnings on a highway, although each sign looks the same in both places.
The label distribution then shifts:
\begin{equation}
P_k^t(Y) \neq P_k^{t'}(Y), \quad t \neq t'.
\end{equation}
If $P_k^t(X\mid Y)$ remains unchanged, this change is called label shift.
The two shifts can also occur together.

Different local distributions produce conflicting client updates, which makes a shared model harder to train.
As local datasets evolve, the client objectives also change during training, and the global model may lose accuracy on data that clients no longer observe.

A simulation illustrates how client mobility changes local data and affects FL accuracy.
Unless stated otherwise, the dataset and all parameters follow Section~\uppercase\expandafter{\romannumeral3}-B.
A $2$~km~$\times$~$2$~km city is split into a residential district and a commercial district, each with an RSU connected to the same FL server.
Clients start in the residential district and move to the commercial district at a random round between $301$ and $350$.
In both districts, they follow the random waypoint model at $5$ to $15$~m/s, so the move changes their data but not their mobility.
Each client keeps its $100$ most recent images and captures five new images per round in its current district.

The simulation compares four settings: an IID baseline and three non-IID settings with label shift, covariate shift, or both.
In the IID baseline, clients observe clear images of all $62$ sign classes in both districts, so the move causes no shift.
In the label shift setting, clients observe clear images of different signs in the two districts: $16$ classes appear only in the residential district, $19$ only in the commercial district, and $27$ in both.
For example, speed-bump signs appear only in the residential district, parking signs only in the commercial district, and speed-limit signs in both.
The move thus changes $P_k^t(Y)$ but not $P_k^t(X\mid Y)$.
In the covariate shift setting, clients observe all classes in both districts, but commercial images are darker, blurrier, and noisier, as on streets shaded by tall buildings.
The move thus changes $P_k^t(X)$ but not $P_k^t(Y\mid X)$.
In the combined setting, both shifts occur at once: clients observe different signs in the two districts, and commercial images are shaded.

\begin{figure}[!t]
\centering
\includegraphics[width=2.6in]{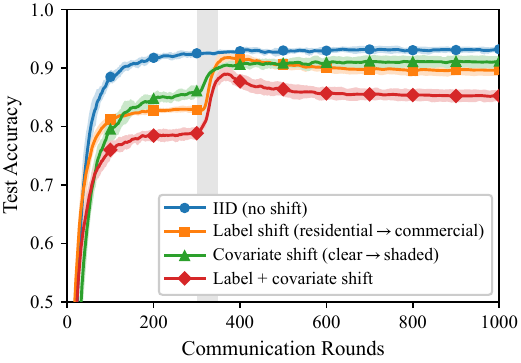}
\caption{Test accuracy over communication rounds when clients move from the residential district to the commercial district. The gray band marks the rounds in which clients move.}
\label{fig:data-heterogeneity}
\end{figure}

Fig.~\ref{fig:data-heterogeneity} shows the accuracy of the four settings on test data from both districts over communication rounds.
The results show that mobility-induced data heterogeneity lowers accuracy, but accuracy rises quickly once clients collect data in the new district.
The curves reflect three effects.
First, a model trained in one district performs poorly in the other.
Before the move, clients hold data from only one district (e.g., residential data).
The model has therefore never seen the data of the other district (e.g., commercial-only signs or shaded images).
As a result, accuracy in the three shift settings is only $0.79$ to $0.86$, compared with $0.92$ in the IID baseline.
Second, the model adapts quickly to the new district.
After the move, clients collect data in the new district (e.g., commercial data), and accuracy in the three shift settings rises to between $0.88$ and $0.91$ by round $350$.
Third, however, label shift makes the model forget the district that clients have left.
After the move, no client observes the classes that appear only in the old district (e.g., residential-only signs).
Consequently, accuracy falls back from its peak of $0.92$ to $0.90$ under label shift and from $0.89$ to $0.85$ under both shifts.
Overall, mobility makes each client's data change over time.
Mobile FL therefore needs to adapt to new environments without forgetting earlier ones.

\subsection{Privacy--Utility Trade-Off under Dynamic Mobility}

Model updates exchanged in FL can leak sensitive information about the training data of clients.
An adversary may reconstruct training samples or infer whether a record was used for training~\cite{ref105,ref106}, which in mobile crowdsensing or assisted driving can expose locations, trajectories, and sensor observations.
Secure aggregation hides individual updates from the server, and DP adds noise to limit what the released updates reveal about any single record or client.
Secure aggregation, however, adds computation and message exchanges to each round~\cite{ref107}, and DP noise lowers accuracy or slows convergence~\cite{ref108,ref109}.
Stronger privacy protection thus lowers model utility and raises training costs.

\begin{figure}[!t]
\centering
\includegraphics[width=\columnwidth]{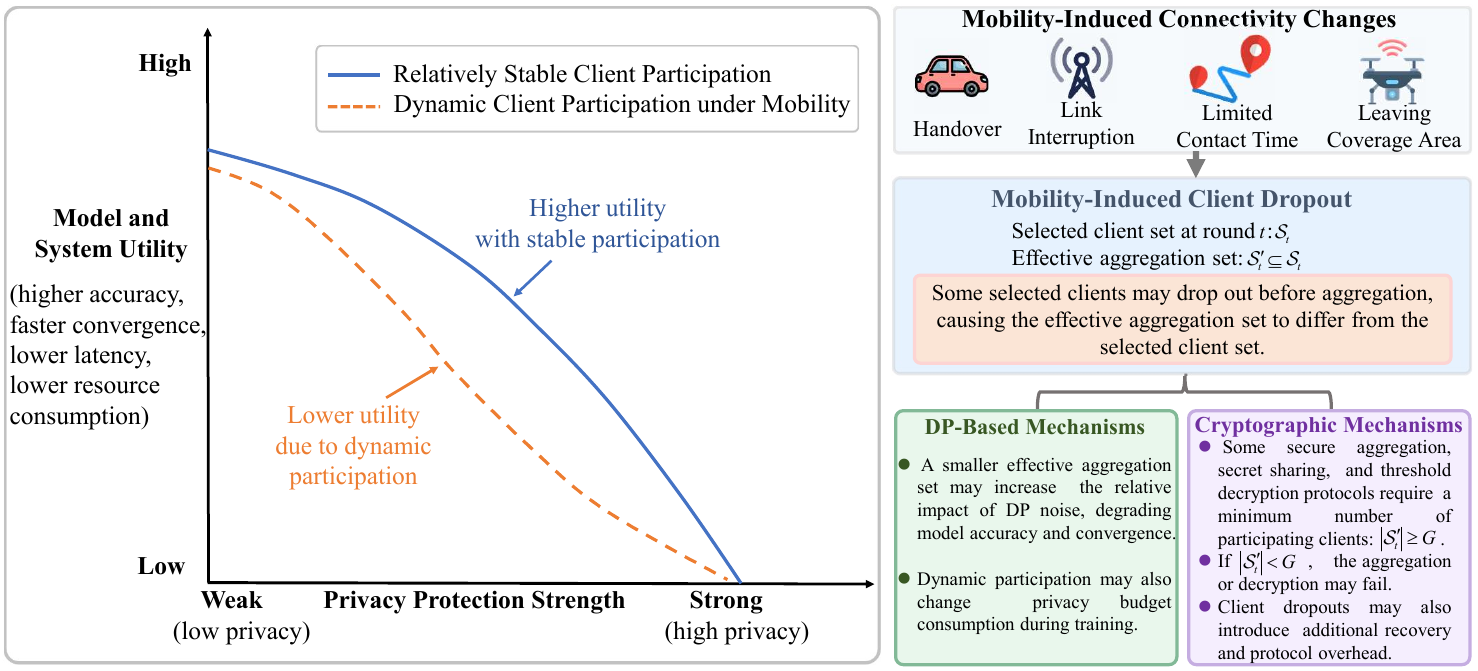}
\caption{Conceptual illustration of the privacy--utility trade-off under client mobility.}
\label{fig:privacy-utility}
\end{figure}

Mobility worsens this privacy--utility trade-off because both mechanisms rely on assumptions about client participation.
DP noise is calibrated to an assumed number of contributing clients, and DP accounting often relies on amplification by subsampling, which assumes that every client is equally likely to be sampled in each round.
Secure aggregation assumes that enough clients stay connected to complete the protocol.
Handovers, intermittent links, and short contact times can violate all three assumptions, as illustrated in Fig.~\ref{fig:privacy-utility}.

For DP, these violations lead to either a weaker guarantee than intended or more noise than necessary.
First, when each client adds a share of the noise, dropouts before upload can leave the aggregate with too little noise.
Each client can add extra noise so that the guarantee still holds if up to a preset number of clients drop out, but if fewer clients drop out, the aggregate carries excess noise that reduces model utility~\cite{ref1014}.
Second, amplification requires random selection to hide who took part in each round.
Under mobility, participation depends on coverage and contact time, and client locations reveal who could take part, so a low effective participation ratio does not amount to amplification.
Clients that stay in coverage longer also contribute more often, and because privacy loss accumulates with each contribution~\cite{ref108,ref109}, their loss can exceed what the accounting assumes.
Noise calibration and privacy accounting thus need to reflect actual rather than assumed participation.\looseness=-1

For secure aggregation, these violations force a choice between higher training costs and weaker protection against collusion.
In common protocols, clients mask their updates before upload, and the server needs further client messages to remove the masks from the aggregate~\cite{ref107}.
A client may disconnect after uploading its masked update but before sending these messages.
If enough clients remain to reach a preset threshold, the server still recovers the aggregate at additional cost.
Otherwise, the round aborts, and the local training of all participants is wasted.
The same threshold bounds the tolerable collusion, because the server and that many clients could jointly unmask an individual update.
A lower threshold therefore tolerates more dropouts but weakens protection against collusion.

A simulation examines how mobility affects the accuracy of FL when every client has the same DP guarantee.
It compares the static, urban, and highway settings of Section~\uppercase\expandafter{\romannumeral3}-B, and all other parameters follow that section unless stated otherwise.
To isolate the effect of mobility, the simulation uses IID data and gives each client the same privacy budget and noise level in every setting.
Each client trains with DP-SGD: it clips each per-sample gradient to norm $1$, sums the clipped gradients, and adds Gaussian noise.
The noise, with a standard deviation of about $0.7$, protects each training image of a client over the whole training process.
Each setting is run $10$ times with different random seeds for $2{,}000$ rounds.

\begin{figure}[!t]
\centering
\includegraphics[width=2.6in]{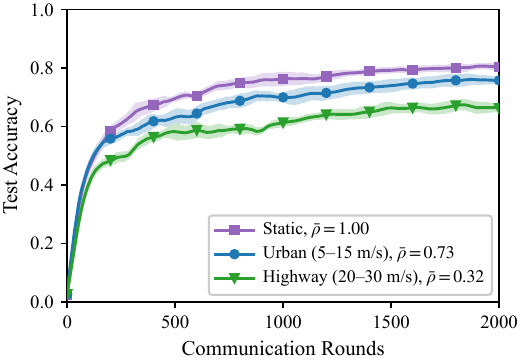}
\caption{Test accuracy with DP under three mobility settings. }
\label{fig:dp-mobility}
\end{figure}

Fig.~\ref{fig:dp-mobility} shows the test accuracy of the three settings over communication rounds.
The results show that mobility raises the accuracy cost of DP.
Under the same privacy budget and noise level, the final accuracy is $0.80$ in the static setting but only $0.66$ in the highway setting.
Without DP, the same participation levels change the final accuracy by only $0.02$, even with non-IID data (Section~\uppercase\expandafter{\romannumeral3}-B).
The gap is larger under DP because aggregating fewer noisy updates per round leaves more noise in the global model.
The results also confirm that noise calibrated for an assumed level of participation is larger than necessary under mobility.
In the highway setting, mobility prevents most of the deliveries for which the noise was calibrated.
Highway clients thus use the same noise level as static clients but spend only about one third of their privacy budget.
Under DP, stable participation therefore matters more, and the noise should be adjusted to the participation that clients actually achieve rather than fixed for an assumed level.
\vspace{-6pt}

\section{Mobility-Aware Client Participation Management}

Section~\uppercase\expandafter{\romannumeral3}-B shows that a selected client contributes to a round only if its remaining contact time covers both local training and upload. System- and resource-level approaches take the workload of a client as given. They change which clients must meet this condition, how fast they train and upload, which path an update takes, and when and where it must arrive. Model-level approaches reduce the workload itself. Both avoid missed updates at a cost that mobility distributes unevenly, because clients with short or rare contacts are selected less often, and their updates are discounted more when late and compressed more. Table~\ref{tab:mobility_participation} summarizes the main methods, and Table~\ref{tab:mobility_models} lists the mobility model, dataset, and main reported gain of representative studies.
\vspace{-6pt}

\subsection{System- and Resource-Level Approaches}

System- and resource-level approaches act on the contact-time condition in five ways. They (a) select clients likely to deliver on time, (b) jointly optimize selection and resource allocation, (c) group clients for local coordination, (d) relay updates, and (e) accept updates that arrive late or at another edge server. Approaches (a)--(d) rely on estimates of contact time and link quality made under the mobility assumptions of each study, whereas (e) tolerates estimation errors because a late or misdirected update is still used.

\subsubsection{Client Selection for Participation Feasibility}
Client selection weighs whether a client can deliver its update on time, termed feasibility, and how much the update benefits training, termed value. For a mobile client, both depend on the same trajectory, which sets the remaining contact time and shapes the collected data, so selecting for feasibility also decides whose data enter training. Approaches include resource- and data-based selection~\cite{ref401,ref403,ref404,ref405,ref406}, multi-attribute selection~\cite{ref402,ref407,ref408,ref409,ref410,ref411,ref447}, and probability-based selection~\cite{ref412,ref413,ref414,ref415}.

Resource-based selection judges clients by their resource state. CF4FL~\cite{ref401} schedules vehicles to meet deadlines set by their storage and processing limits without channel state information, which is hard to obtain at vehicular speeds. Data-based selection measures value from data quality and contribution, as for UAV clients~\cite{ref403}, or infers it from movement, namely from the significance of the current location~\cite{ref404}, the distance, speed, and heading relative to the edge server~\cite{ref405}, or the data expected along the trajectory~\cite{ref406}. Mobility thus hides the channel state of a client but reveals what data it holds.

Multi-attribute methods pair a delivery attribute with a data attribute, such as transmission latency with remaining data volume~\cite{ref409}, velocity with data heterogeneity~\cite{ref408}, or location with data importance or training loss~\cite{ref407,ref447}. Formulations that optimize selection together with bandwidth~\cite{ref410} or aggregation weights~\cite{ref411}, in contrast, do not model movement and assume that every selected vehicle delivers its update. With contact time modeled, a bandit-based scheme~\cite{ref402} shows that fewer selected vehicles upload successfully as its reward shifts weight from training latency to a loss-based data contribution. Because an update that misses aggregation contributes nothing, the expected contribution of a client is its value weighted by its delivery probability.

Probability-based methods make this delivery probability explicit. They derive it from the contact time and channel state~\cite{ref413}, from a grid-level Markov model of vehicle movement~\cite{ref415}, or from the intermittent uplink~\cite{ref412}. Their convergence bounds grow with the reciprocal of each delivery probability~\cite{ref413,ref415}, so selection maximizes the sum of delivery probabilities under latency, energy, and cost constraints~\cite{ref413} or excludes vehicles below a probability threshold~\cite{ref415}. A selection probability, in contrast, is a sampling weight set from data quality, computing capacity, and communication conditions~\cite{ref414}. Under these rules, vehicles with short contacts are selected less often, and the environments along their trajectories are underrepresented. Inverse-probability weighting corrects this bias for vehicles that are still sampled~\cite{ref413,ref415}, but excluded vehicles remain unrepresented. Delivery, however, also depends on the allocated resources~\cite{ref413,ref415}, because more bandwidth, for example, can shorten an upload enough to meet the deadline. This dependence motivates joint selection and resource allocation.

\subsubsection{Joint Client Selection and Communication--Computation Resource Optimization}
Joint optimization selects clients and allocates computing and communication resources to them. For a mobile client, the time available for training and upload is the shorter of the round deadline and its remaining contact time~\cite{ref413,ref418}. Formulations meet this limit by allocating bandwidth, processor frequency, and transmit power~\cite{ref413,ref425}, adjusting the number of local iterations~\cite{ref417,ref42501}, or offloading part of the local data to an edge server~\cite{ref418}. The round duration can also be optimized with resource block allocation, and the optimal duration is inversely proportional to the average client speed~\cite{ref1010}. For controllable movement, as with UAV base stations, the trajectory is optimized jointly with device selection~\cite{ref42503}.

Selection is fixed when a round starts, yet the channel varies during the upload, and a selected vehicle may leave coverage before its upload completes. Two-timescale formulations therefore select clients per round and allocate bandwidth per slot~\cite{ref413,ref42502}, but the round-level decision still needs the contact time and the channel in advance. Learning-based methods feed the remaining contact time or vehicle position and speed into a selection and bandwidth policy~\cite{ref416,ref421,ref42502}. Other formulations use worst-case values~\cite{ref413}, regressions over trajectory and traffic features~\cite{ref42501}, or vehicle-side predictions from a private planned route and a radio environment map~\cite{ref417}. A worst-case estimate excludes clients that could have delivered, whereas an overestimate admits clients that leave before uploading.

A shorter contact raises the bandwidth that a client needs~\cite{ref418}, which is taken from others because spectrum is shared. It also leaves less time for local iterations~\cite{ref42501}, and compensating with a higher processor frequency raises energy use. When resources are insufficient, selection favors clients with longer contacts or higher delivery probability~\cite{ref413,ref415}. Fairness terms on selection frequency counter this bias~\cite{ref417,ref422,ref42501}, and updates trained with fewer iterations can be amplified before aggregation~\cite{ref42501}.

\begin{table*}[!t]
\centering
\caption{Representative Approaches for Participation Management in Mobile FL}
\label{tab:mobility_participation}
\scriptsize

\begin{tblr}{
    width = \textwidth,
    colspec = {
        Q[c,m,wd=0.11\textwidth]
        Q[l,m,wd=0.2\textwidth]
        Q[l,m,wd=0.255\textwidth]
        X[l,m]
    },
    cells = {valign=m},
    row{1} = {font=\bfseries,halign=c},
    cell{2}{1} = {r=5}{halign=c,valign=m,font=\bfseries},
    cell{7}{1} = {r=2}{halign=c,valign=m,font=\bfseries},
    rowsep = 1pt,
    colsep = 2pt,
    hline{1,Z} = {0.8pt},
    hline{2} = {0.5pt},
    hline{3-6} = {2-4}{0.4pt},
    hline{7} = {0.5pt},
    hline{8} = {2-4}{0.4pt},
}
Design Level
& Technical Approach
& Primary Challenge
& Representative Studies
\\

{System- and\\Resource-Level\\Approaches}
& Client Selection
& Identifying clients likely to deliver useful updates on time
& 
{Resource-based scheduling~\cite{ref401}\\
data-based selection~\cite{ref403,ref404,ref405,ref406}\\
multi-attribute selection~\cite{ref402,ref407,ref408,ref409,ref410,ref411,ref447}\\
probability-based selection~\cite{ref412,ref413,ref414,ref415}}
\\

& Joint Client Selection and Resource Allocation
& Completing training and upload within the round deadline and contact time under shared resources
& 
{Prediction-based scheduling~\cite{ref417,ref42501}\\
learning-based scheduling~\cite{ref416,ref421,ref425,ref42502}\\
fairness-aware many-objective optimization~\cite{ref422}\\
partial offloading and trajectory design~\cite{ref418,ref42503}}
\\

& Mobility- and Topology-Aware Client Clustering
& Maintaining connectivity for within-cluster model exchange and aggregate forwarding
& 
{Link lifetime and relative motion~\cite{ref426,ref427,ref431}\\
orbital-plane clustering~\cite{ref43101}\\
gradient- and trajectory-based clustering~\cite{ref429,ref430}}
\\

& Relay-Assisted Participation Enhancement
& Weak, short-lived, or unavailable direct links to the aggregator
& 
{Peer relaying~\cite{ref432,ref43201}\\
model carrying between roadside units~\cite{ref433}\\
UAV-assisted forwarding~\cite{ref434}}
\\

& Asynchronous Aggregation and Handover Handling
& Updates that arrive after the round deadline or at a different edge server
& 
{Staleness-aware asynchronous FL~\cite{ref442,ref43502}\\
semi-asynchronous aggregation~\cite{ref538,ref43501}\\
handover-aware upload and participation~\cite{ref024,ref428,ref43503}}
\\

{Model-Level\\Approaches}
& Model Update Compression
& Large updates whose upload exceeds the remaining contact time
& 
{Quantization~\cite{ref43601}\\
update sparsification~\cite{ref442,ref43502}\\
low-rank factorization~\cite{ref44401}}
\\

& Joint Reduction of Computation and Communication Overhead
& Local training and upload limited by computing capacity and contact time
& 
{Model pruning and sub-model training~\cite{ref44501,ref538}\\
dynamic sparse training~\cite{ref447}\\
joint compression and resource adaptation~\cite{ref442,ref44401,ref44801}}
\\
\end{tblr}
\end{table*}

\subsubsection{Mobility- and Topology-Aware Client Clustering}
Mobility- and topology-aware clustering groups clients that are likely to stay connected long enough to exchange models locally, so that one aggregate per cluster reaches the server~\cite{ref426,ref427}. Link-based criteria estimate how long links last. Vehicular schemes compute a link lifetime from relative position and velocity~\cite{ref426,ref431}, satellite schemes use the orbital plane, whose links keep a nearly constant distance~\cite{ref43101}, and edge-based hierarchies use the current server association~\cite{ref024,ref428}. Statistical criteria instead group clients with similar data, judged by gradient similarity~\cite{ref430} or by trajectory similarity, which ties each cluster to a region~\cite{ref429}. Because such clusters do not ensure lasting links, members must satisfy a link-lifetime condition~\cite{ref430}, or model similarity is weighted against speed difference~\cite{ref427}.

A cluster head aggregates the updates of its members and forwards the result, so two contact times matter. Each member link must outlast the training and upload of the member, and the head must stay in coverage until the aggregate is delivered~\cite{ref426,ref430}. These times change as vehicles move, so vehicular schemes reselect heads or rebuild clusters every round~\cite{ref421,ref431}. In a satellite plane, they are predictable, and the head is the satellite with the longest predicted server contact~\cite{ref43101}. For static device clusters, a UAV creates the server contact by flying to each cluster~\cite{ref435}.

Clustering is limited by cluster size and by membership changes. Accuracy peaks at an intermediate V2V range~\cite{ref431}, completion time first falls and then rises with the number of clusters~\cite{ref435}, and too many regional clusters leave each with too few clients~\cite{ref429}. A client that leaves its cluster within a round loses its update~\cite{ref428,ref431}, and vehicles that move differently from their neighbors are not admitted~\cite{ref430}. These clients need another path to the aggregator.

\subsubsection{Relay-Assisted Participation Enhancement}
Relays provide an alternative path when the direct link of a mobile client to the aggregator is weak or short-lived. A relay helps only if the client can reach it and the relay reaches the aggregator sooner than the client could~\cite{ref432,ref43201}.

A peer meets this condition through its position or its timing. A vehicle leaving roadside coverage forwards its update through a neighbor that stays in coverage long enough~\cite{ref43201}, and a client can hand its update to a peer whose next meeting with the server comes earlier~\cite{ref432}. Where roadside units have no backhaul, passing vehicles carry models between them~\cite{ref433}. In both cases, more frequent contacts speed up convergence~\cite{ref432,ref433}. Other relays are placed or routed by design. Satellites forward updates along the orbital plane to the satellite in contact with the server~\cite{ref43101}, and UAVs serve as an intermediate hop between ground devices and a base station~\cite{ref434}.

Forwarding adds delay and resource use, so it is optimized together with resource allocation to raise the probability that a departing vehicle completes its upload while limiting the total delay~\cite{ref43201}. A relay that merges the received update into its own keeps the forwarded payload constant~\cite{ref432,ref43101}. The relaying time is a trade-off, because an update relayed early carries little training and one relayed late gains little time~\cite{ref432}. Each added hop can fail, which biases the global model toward clients with reliable links unless updates are weighted by inverse success probability~\cite{ref434,ref43201}. A client with no relay in range is still left out.

\subsubsection{Asynchronous Aggregation and Handover Handling}
Asynchronous aggregation updates the global model whenever an update arrives, which removes the round deadline, so a client that disconnects or reports late can still contribute. Semi-asynchronous aggregation keeps rounds but defers late updates to a subsequent round. A late update is trained from an older global model, and staleness-aware aggregation reduces its weight as this version gap, termed staleness, grows~\cite{ref43502}. For a mobile client, staleness grows with the time between contacts. Higher speed shortens this time but also shortens each contact, so convergence first improves and then degrades as speed rises~\cite{ref442}. Uploads are tied to contacts. An LEO satellite uploads whenever a connection is available~\cite{ref43502}, a UAV server aggregates one device cluster at each hovering point~\cite{ref435}, and under semi-asynchronous aggregation, vehicles whose updates arrive later upload less often~\cite{ref43501}. For LEO satellites, staleness can also be measured by weight distance, so low-staleness updates are aggregated on arrival and the others at the end of the round with a smaller weight~\cite{ref538}.

A client can also switch edge servers between receiving a model and uploading its update. Conventional hierarchical FL then loses the update because the client is no longer associated with the source server~\cite{ref428}. Mobility-aware schemes instead let the client upload to its current edge server~\cite{ref024,ref428}, which mixes data across edge servers and speeds training when these data differ~\cite{ref024}. Because a handover also delays the round, bandwidth allocation is optimized jointly with the choice of which handed-over clients stay in the current round~\cite{ref43503}.

A time-based staleness discount depends only on how late an update is, so it also penalizes a late update from an environment that the model has not seen. A stronger discount stabilizes training but lowers the final accuracy~\cite{ref43502}, and for vehicles that upload less often, a higher weight on older updates outperforms a discount~\cite{ref43501}. Uploading to the destination server slows training when data differ across vehicles but not across edge servers~\cite{ref024}. These mechanisms recover updates that synchronous rounds lose, but rarely connecting clients return the stalest updates, which a discount weights least.\looseness=-1
\vspace{-6pt}

\begin{table*}[!t]
\centering
\caption{Mobility Models, Datasets, and Reported Gains of Representative Studies on Participation Management}
\label{tab:mobility_models}
\scriptsize

\begin{tblr}{
    width = \textwidth,
    colspec = {
        X[8,c,m]
        X[4.4,c,m]
        X[28,l,m]
        X[25.6,l,m]
        X[34,l,m]
    },
    cells = {valign=m},
    row{1} = {font=\bfseries,halign=c},
    cell{2}{1}  = {r=6}{halign=c,valign=m,font=\bfseries},
    cell{8}{1}  = {r=4}{halign=c,valign=m,font=\bfseries},
    cell{12}{1} = {r=5}{halign=c,valign=m,font=\bfseries},
    cell{17}{1} = {r=4}{halign=c,valign=m,font=\bfseries},
    cell{21}{1} = {r=2}{halign=c,valign=m,font=\bfseries},
    cell{23}{1} = {r=2}{halign=c,valign=m,font=\bfseries},
    colsep = 2.5pt,
    rowsep = 1pt,
    hline{1,Z} = {0.8pt},
    hline{2,8,12,17,21,23} = {0.5pt},
    hline{3-7,9-11,13-16,18-20,22,24} = {2-5}{0.4pt},
}
Model Type
& Study
& Mobility Model or Trace
& Dataset
& Main Reported Gain
\\

{Synthetic\\Speed\\Model}
& \cite{ref42502}
& Poisson arrivals, truncated Gaussian speeds
& CIFAR-10, GTSRB
& Higher system utility than all baselines
\\

& \cite{ref431}
& Poisson arrivals, truncated Gaussian speeds
& BelgiumTS
& Convergence 20.1\%--57.5\% faster
\\

& \cite{ref430}
& Six-lane road, truncated Gaussian speeds
& MNIST, CIFAR-10, BelgiumTS
& Accuracy 6\%, 8\%, and 14\% higher than vanilla FL
\\

& \cite{ref43501}
& Poisson-distributed vehicles, constant speed
& MNIST, CIFAR-10
& Accuracy 33.23\% higher than FedCS on CIFAR-10
\\

& \cite{ref44401}
& Speeds of 12--22~m/s in a 500~m radius cell
& CIFAR-10, CIFAR-100
& Time to 50\% accuracy 39.39\% shorter than FedAvg
\\

& \cite{ref44501}
& Straight road, speeds of 12--22~m/s
& MNIST, CIFAR-10, BelgiumTS
& Accuracy at least 13.4\% higher on BelgiumTS
\\

{Stochastic\\Model}
& \cite{ref433}
& Poisson arrivals on a road, block-grid maps
& MNIST, CIFAR-10
& Training loss close to FedAvg without backhaul links
\\

& \cite{ref442}\rlap{$^{\dagger}$}
& Exponential contact and inter-contact times
& CIFAR-10, Argoverse
& Accuracy 8.76\% higher on CIFAR-10
\\

& \cite{ref428}\rlap{$^{\dagger}$}
& Markov chain over edge access points
& MNIST
& Higher accuracy than hierarchical FL at high mobility
\\

& \cite{ref1010}\rlap{$^{\dagger}$}
& Random walk in a 500~m $\times$ 500~m area
& MNIST, RML2016.10b, CIFAR-10
& Over 80\% accuracy on MNIST at average speeds above 150~km/h, where baselines may fail
\\

{Traffic\\Simulator}
& \cite{ref447}
& SUMO on a 1~km lane at 60 or 80~km/h
& CIFAR-10, Argoverse
& Convergence up to 14\% faster
\\

& \cite{ref413}
& SUMO on a downtown Raleigh road map
& MNIST, Fashion-MNIST, GTSRB, CIFAR-10
& Higher accuracy than FedProx and AFA-CD
\\

& \cite{ref415}
& SUMO on a 2~km $\times$ 2~km urban area
& BelgiumTS, LISA, CIFAR-10
& Accuracy about 2.4\% higher than FedCS on BelgiumTS
\\

& \cite{ref43201}
& SUMO on a Seoul district road map
& MNIST, Fashion-MNIST, LISA
& Average accuracy 16.3\%--35.7\% higher on MNIST
\\

& \cite{ref024}
& SUMO with the Manhattan model
& CIFAR-10
& Accuracy up to 15.1\% higher than without mobility
\\

{Real-World\\Traces or\\Testbed}
& \cite{ref401}
& Road testbed and trace-driven simulation
& MNIST
& Convergence time 39\% shorter
\\

& \cite{ref417}
& Rome taxi traces, SUMO on a Padova map
& ApolloScape, synthetic data
& Learning time 28\% shorter
\\

& \cite{ref421}
& NGSIM trajectories, SUMO traffic flow
& MNIST, Fashion-MNIST, SVHN, CIFAR-10
& Final accuracy at least 13\% higher
\\

& \cite{ref429}
& Cabspotting taxi traces of San Francisco
& BDD100K, CIFAR-10, Fashion-MNIST
& Higher accuracy and training efficiency
\\

{Orbital\\Model}
& \cite{ref43502}\rlap{$^{\ddagger}$}
& Starlink orbits from two-line element data
& MNIST, CIFAR-10
& Accuracy over 9\% higher
\\

& \cite{ref538}\rlap{$^{\ddagger}$}
& Three orbital altitudes, Starlink link traces
& GBSense, EuroSAT
& Overhead about 38\% lower at near-ideal accuracy
\\

{Controlled\\Movement}
& \cite{ref43503}\rlap{$^{\dagger}$}
& Handovers scripted at fixed rounds
& MNIST, CIFAR-10, IP traffic
& Fewer global rounds to the target accuracy
\\

& \cite{ref435}\rlap{$^{\S}$}
& Optimized UAV path over static devices
& MNIST, CIFAR-10, CINIC-10
& Accuracy up to 3.76\% higher than asynchronous FL
\\

\end{tblr}

%\vspace{2pt}
\parbox{\textwidth}{\scriptsize
All studies consider vehicles except those marked $^{\dagger}$ (mobile users), $^{\ddagger}$ (LEO satellites), and $^{\S}$ (UAV).
Each gain is reported relative to the baselines of its own study unless the cell names another reference. Gains are therefore not comparable across rows.}
\end{table*}

\begin{figure}[!t]
\centering
\includegraphics[width=\columnwidth]{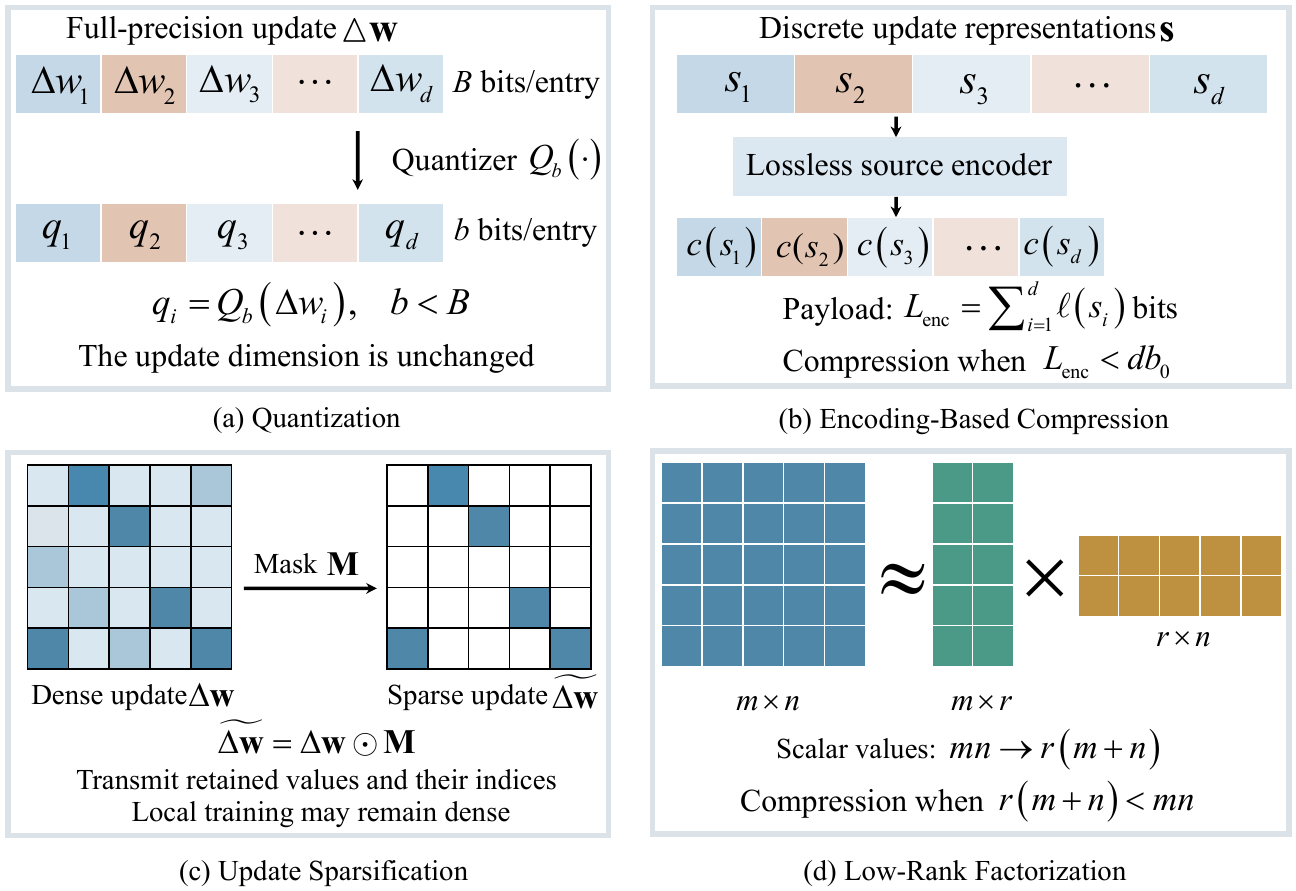}
\caption{Model update compression methods in FL.
(a) Quantization uses fewer bits per entry without changing the update dimension.
(b) Encoding-based compression losslessly encodes discrete update symbols, where $\ell(s_i)$ is the codeword length and $b_0$ the number of bits per uncompressed symbol.
(c) Update sparsification transmits only the retained entries and their indices.
(d) Low-rank factorization approximates an update matrix by two smaller factors.}
\label{fig:model_compression}
\end{figure}

\subsection{Model-Level Approaches}

The approaches above leave the model and its update size unchanged. Model-level approaches reduce what a client trains or uploads, so that local training and upload fit within its computing capacity and contact time. Update compression reduces only the transmitted data, whereas model pruning, dynamic sparse training, and joint adaptation also reduce the training workload. The required reduction depends on the contact time, which differs across clients and rounds. Most reductions are lossy, so the time saved is traded against model accuracy.\looseness=-1

\subsubsection{Model Update Compression}

Model update compression reduces the number of bits a client transmits, so that the upload fits within its contact time. Representative methods are quantization~\cite{ref43601}, encoding-based compression, update sparsification~\cite{ref442,ref43502}, and low-rank factorization~\cite{ref44401}, as illustrated in Fig.~\ref{fig:model_compression}. For mobile clients, the compression level is adapted in each round. A vehicle selects its quantization level from its channel state and distance to the base station~\cite{ref43601}. Under sparsification, the retained fraction is the largest that the contact time and the transmission rate allow~\cite{ref442,ref43502}. The rank of the low-rank factors is chosen so that the selected vehicles finish training and upload within their contact times~\cite{ref44401}. The encoding step is not adapted in these designs, and quantized values are sent with fixed-length codes~\cite{ref43601}.

Lossy compression introduces an error that grows as fewer bits are sent, so a client with a shorter contact uploads a less accurate update, and this error and staleness amplify each other~\cite{ref442}. A higher rank improves accuracy but lets fewer vehicles finish within their contact times~\cite{ref44401}. Compression applied after full-model training also leaves the training workload unchanged, although local computation can account for a substantial part of the delay~\cite{ref43201}. Clients with limited computing resources therefore also need a lighter training workload.\looseness=-1

\subsubsection{Joint Reduction of Computation and Communication Overhead} 

Joint reduction methods shrink what a client trains as well as what it uploads, through model pruning~\cite{ref44501,ref538}, dynamic sparse training~\cite{ref447}, or joint adaptation of compression with local training settings or transmission resources~\cite{ref442,ref44401,ref44801}.

\begin{figure}[!t]
\centering
\includegraphics[width=\columnwidth]{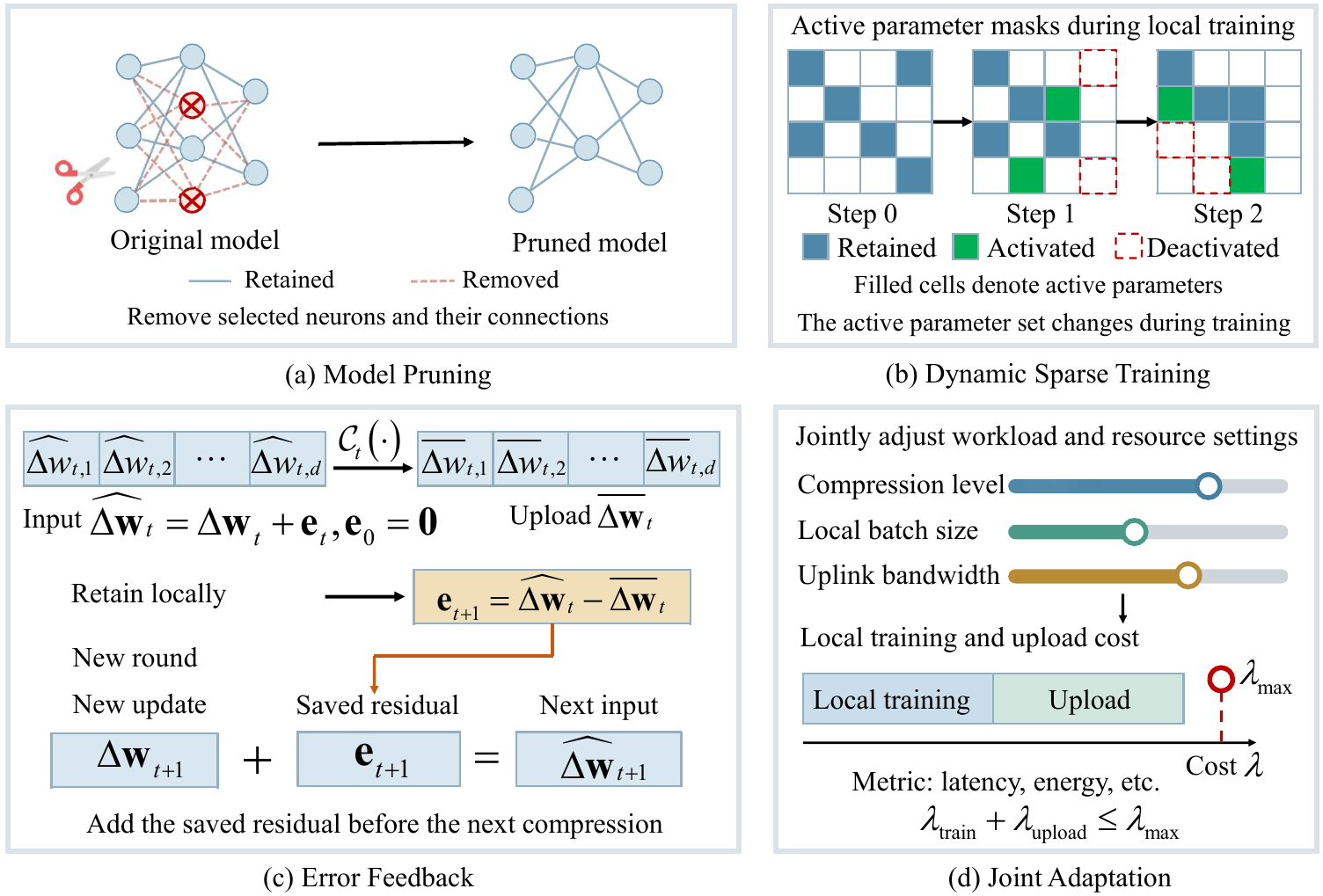}
\caption{Model-level approaches for mobile FL.
(a) Model pruning removes selected neurons and their connections.
(b) Dynamic sparse training changes which parameters are active during
local training.
(c) Error feedback adds the previous round's compression
residual to the current update before compression. 
(d) Joint adaptation adjusts the compression level, local batch size, and uplink bandwidth to keep the combined cost of local training and upload within a budget.}
\label{fig:model_adaptation}
\end{figure}

Model pruning removes less important parameters or model components (Fig.~\ref{fig:model_adaptation}(a)), which reduces both computation and the data transmitted per update. For each vehicle, the pruning ratio is the smallest that lets training and upload fit within its contact time, and it is chosen together with vehicle selection and bandwidth allocation~\cite{ref44501}. Each LEO satellite trains and uploads a sub-model whose width is limited by its computing capacity, its memory, and the product of its link rate and contact time~\cite{ref538}. If the same nested sub-models were always assigned, the parameters outside the narrowest one would be trained on data from few satellites, so the assigned parts are rotated among satellites~\cite{ref538}.

Dynamic sparse training keeps models sparse while changing their active parameters during training (Fig.~\ref{fig:model_adaptation}(b)), whereas update sparsification selects elements only for transmission. For vehicles, the server assigns each selected vehicle a retained fraction in each round from its movement and training status, and the vehicle trains and uploads only the retained weights~\cite{ref447}. That study models the computation time as unchanged, so the saving lies in the upload.

Error feedback mitigates compression errors by keeping the compression residual locally and adding it to the next update before compression (Fig.~\ref{fig:model_adaptation}(c)). For a mobile client, the next update is sent only at the next contact, so the residual is carried across the time between contacts together with the gradients accumulated in that time~\cite{ref442}.

Joint adaptation coordinates compression, local training settings, and resource allocation within resource and latency limits (Fig.~\ref{fig:model_adaptation}(d)). One vehicular design trains at roadside units to avoid unreliable vehicle links and jointly optimizes the compression ratio, batch size, and spectrum under a latency constraint~\cite{ref44801}. For mobile clients, the sparsification level and transmit power of each upload are set from the contact time and staleness under a long-term energy budget~\cite{ref442}, and the rank selection in~\cite{ref44401} is coupled with vehicle selection and bandwidth allocation. The convergence bounds of these vehicular designs share one trade-off. A lighter model lets more vehicles finish within their contact times, but each update then carries less information~\cite{ref447,ref44401,ref44501}. The reduction also falls unevenly. A client with a short contact or limited computing capacity trains a smaller model or sends a more compressed update, so the parameters that only well-resourced clients train see less data.
\vspace{-8pt}

\subsection{Lessons Learned}

Four lessons emerge from the approaches reviewed above.
\begin{itemize}
\item \textit{Contact time is the common constraint.} A client contributes only if training and upload finish within its contact time. System- and resource-level approaches select clients, shorten the time needed, or extend the time available, whereas model-level approaches reduce the work itself. Recent designs therefore choose the model size together with client selection and resource allocation.
\item \textit{Participation is traded against update quality.} Compression and pruning let more clients finish within their contact times, but each update then carries less information. Accepting late updates also raises participation, but these updates are stale. Discounting them limits the harm of staleness but also their contribution. The best reduction and discount therefore depend on how long and how often clients are in contact.
\item \textit{Clients with short or rare contacts are underrepresented.} These clients are disadvantaged at every stage: they are selected less often, and their updates are compressed more and discounted more when late. The global model therefore learns less from the environments along their trajectories. Fairness terms and inverse-probability weighting reduce this bias, but neither helps a client that cannot finish within its contact time.
\item \textit{Evaluations rarely use recorded movement.} Most studies in Table~\ref{tab:mobility_models} generate client movement from a synthetic speed model, a stochastic model, or a traffic simulator, and few use recorded traces or a road testbed. Approaches that rely on contact-time estimates are therefore rarely tested against the prediction errors of real movement.
\end{itemize}
\vspace{-6pt}

\section{Data Heterogeneity and Distribution Shift Mitigation}

Sections~\uppercase\expandafter{\romannumeral3}-B and \uppercase\expandafter{\romannumeral3}-C show that mobility changes which clients contribute to each round and makes local data differ across clients and shift over time. Most mitigation methods depend on a reference, such as a global model, shared statistics, proxy data, or a client grouping. Under mobility, this reference becomes outdated as local data change, and it reflects only the clients that are able to participate. Because most cited studies are not evaluated under mobility, the mobility limitations stated below are this survey's own analysis. This section covers client-side optimization and server-side aggregation for a shared model, personalized federated learning (PFL), and temporal adaptation and domain generalization. Table~\ref{tab:data_heterogeneity} and Fig.~\ref{fig:heterogeneity_mitigation} summarize the mechanisms.
\vspace{-6pt}

\subsection{Client-Side Optimization for Shared Models}

Client-side approaches modify local optimization or feature representations through local objective regularization~\cite{ref451,ref452,ref45201}, gradient correction and optimizer refinement~\cite{ref453,ref454}, or representation alignment and feature normalization~\cite{ref455,ref456,ref540}. They rely on a reference model, correction terms, or feature statistics that a mobile client refreshes only when it participates, so it may train with outdated information while its data keep changing. Fig.~\ref{fig:heterogeneity_mitigation}(a) illustrates the three categories, where $\mu$ is the strength of the proximal penalty, $\mathbf{g}$ is a gradient vector, and $\mathbf{h}(x)$, written $\mathbf{h}$ for short, is the feature vector of input $x$.

\subsubsection{Local Objective Regularization}
Regularization adds penalty or correction terms to the local objective to limit client drift. FedProx~\cite{ref451} adds a quadratic proximal term that penalizes deviations from the global model, and FedDyn~\cite{ref452} adds a history-dependent linear term based on past local updates. DFP~\cite{ref45201} keeps the proximal term for connected vehicles and models their mobility only through the probability of completing a round in time. The penalty depends on the size of a deviation, not on its cause, and the linear term is refreshed only when the client participates. The penalty can therefore slow adaptation to new data, and the linear term can point toward old data. Regularization for mobile clients thus needs a penalty strength and correction terms that follow changes in local data.

\subsubsection{Gradient Correction and Optimizer Refinement}
These methods modify the local update instead of the local objective. SCAFFOLD~\cite{ref453} corrects each local gradient with the difference between server and client control variates, which track global and local gradients. FedSpeed~\cite{ref454} uses proximal correction to reduce the bias of the proximal term and evaluates gradients at perturbed parameters to alleviate local overfitting. Control variates add storage and communication, and perturbation adds gradient evaluations, which a short contact may not allow. The corrections are also kept between rounds, and the server control variate averages those of all clients. When the data of a client change, its stored correction adds to its own drift and, through this average, to the drift of others. Mobile clients therefore need per-round costs that fit within a contact and corrections that are refreshed or discarded when outdated.

\subsubsection{Representation Alignment and Feature Normalization}
These methods pull local features toward a shared reference or normalize them with shared statistics. MOON~\cite{ref455} aligns them with a contrastive loss that also pushes each representation away from that of the previous local model. SAFE~\cite{ref540} applies a similar comparison to remote sensing satellites, using feature-map similarity to set how far each local backbone moves toward the global one. Hybrid Batch Normalization (HBN)~\cite{ref456} combines current batch statistics with global statistics through a learnable weight. The global model and global statistics come from the data of earlier participants and may not match a client in a new environment. A client can recompute statistics from its own unlabeled inputs without training, whereas the global model changes only through further rounds. Feature normalization can therefore adapt to new data faster than representation alignment, although clients then no longer share the same statistics.
\vspace{-6pt}

\begin{table*}[!t]
\centering
\caption{Methods for Mitigating Data Heterogeneity and Distribution Shifts in Mobile FL}
\label{tab:data_heterogeneity}
\scriptsize

\begin{tblr}{
    width = \textwidth,
    colspec = {
        X[9,c,m]
        X[18,l,m]
        X[25,l,m]
        X[17,l,m]
        X[31,l,m]
    },
    cells = {valign=m},
    row{1} = {font=\bfseries,halign=c},
    cell{2}{1}  = {r=3}{halign=c,valign=m,font=\bfseries},
    cell{5}{1}  = {r=4}{halign=c,valign=m,font=\bfseries},
    cell{9}{1}  = {r=3}{halign=c,valign=m,font=\bfseries},
    cell{12}{1} = {r=3}{halign=c,valign=m,font=\bfseries},
    colsep = 2pt,
    rowsep = 1pt,
    hline{1,Z} = {0.8pt},
    hline{2,5,9,12} = {0.5pt},
    hline{3,4,6,7,8,10,11,13,14} = {2-5}{0.4pt},
}
Technical Direction
& Method Category
& Core Mechanism
& Representative Studies
& Considerations for Mobile Deployment
\\

{Client-Side\\Optimization}
& Local Objective Regularization
& Add parameter-distance penalties or historical correction terms
& {FedProx~\cite{ref451}, FedDyn~\cite{ref452}\\ DFP$^{\dagger}$~\cite{ref45201}}
& Historical terms may become outdated; strong constraints may hinder adaptation
\\

& Gradient Correction and Optimizer Refinement
& Correct updates with control variates, proximal terms, or extra gradients
& {SCAFFOLD~\cite{ref453}\\ FedSpeed~\cite{ref454}}
& Auxiliary states may become stale; extra computation or communication may exceed short contacts
\\

& Representation Alignment and Feature Normalization
& Align features with shared references; normalize with local and global statistics
& {MOON~\cite{ref455}, SAFE$^{\ddagger}$~\cite{ref540}\\ HBN~\cite{ref456}}
& Reference representations or statistics may not match current local data
\\

{Server-Side\\Aggregation}
& Sample-Size-Based Weighting
& Weight updates by sample counts, optionally corrected for upload success
& {FedAvg~\cite{ref458}, VREM-FL$^{\dagger}$~\cite{ref417}\\ MMFL$^{\dagger}$~\cite{ref421}\\ Unbiased HFL$^{\ddagger}$~\cite{ref434}}
& Counts reflect data volume, not environment coverage; unequal connectivity biases cumulative weights
\\

& Update Consistency and Contribution-Based Weighting
& Weight or defer updates by their angle, projection, or distance to a reference
& {FedAdp~\cite{ref459}, GPAFed~\cite{ref460}\\ LCEFL~\cite{ref461}, FedSN$^{\dagger}$~\cite{ref538}}
& Unrepresentative references undervalue rare environments; staleness resembles environment change
\\

& Distribution Statistics-Based Weighting
& Weight by the discrepancy between local and reference class or pixel statistics
& {FedDisco~\cite{ref462}\\ FedGau$^{\ddagger}$~\cite{ref46201}}
& Needs current statistics and a representative reference; repeated reports may reveal visited places
\\

& Weighting Based on Performance Feedback
& Set weights from proxy-data performance, local losses, or data reliability
& {FedLAW~\cite{ref463}\\ FedMES$^{\ddagger}$~\cite{ref534}}
& Proxy data may lack new environments; losses may conflate environment change with noise
\\

{Personalized\\Federated\\Learning}
& Knowledge Transfer-Based Personalization
& Guide local models with teacher predictions, shared features, or prototypes
& {DB-EPFD$^{\ddagger}$~\cite{ref464}\\ pFedLVM$^{\ddagger}$~\cite{ref465}\\ FedProto~\cite{ref466}}
& Needs consistent class semantics and feature spaces; teachers and prototypes may fail in new places
\\

& Group Model-Based Personalization
& Group clients by data or learning similarity and train group-specific models
& {IFCA~\cite{ref467}, CVFL$^{\dagger}$~\cite{ref426}\\ FedRAV$^{\ddagger}$~\cite{ref1016}}
& Groups become outdated as clients move; small groups have little data; regrouping adds overhead
\\

& Parameter Sharing and Personalized Optimization
& Share selected parameters, regularize toward shared models or priors, or optimize for one-step local adaptation
& {UAV-aided PFL$^{\dagger}$~\cite{ref470}\\ pFedBL~\cite{ref471}, MACFL$^{\dagger}$~\cite{ref428}}
& Too much sharing or regularization may hinder adaptation; too little may limit collaboration
\\

{Temporal\\Adaptation and\\Domain\\Generalization}
& Drift Detection and Dynamic Grouping
& Detect drift to update model or group assignments, or predict movement for proactive edge collaboration
& {FIELDING~\cite{ref469}\\ HiMAC$^{\dagger}$~\cite{ref472}}
& Sampling noise may trigger false alarms; intermittent participation delays reporting and regrouping
\\

& Historical Knowledge Retention and Selective Transfer
& Retain knowledge through replay, regularization, or task-specific parameters, and transfer relevant knowledge
& Hier-FCL$^{\ddagger}$~\cite{ref473}
& Retained knowledge may constrain adaptation; mobility-induced shifts lack the task boundaries many methods assume
\\

& Robust Generalization under Deployment Distribution Shifts
& Use data augmentation, prediction consistency, and generalization-aware aggregation or selection
& {FedS2R$^{\ddagger}$~\cite{ref47401}\\ Yuan et al.$^{\ddagger}$~\cite{ref551}}
& Performance depends on source-domain coverage and on how well synthetic data match deployment conditions
\\

\end{tblr}

\vspace{2pt}
\parbox{\textwidth}{\scriptsize
$^{\dagger}$Evaluated with client mobility that changes connectivity during training, modeled through trajectories, a mobility model, or contact windows.
$^{\ddagger}$Proposed for vehicles, UAVs, satellites, or robots but evaluated without such mobility.
Unmarked studies are general FL methods.
The last column presents the analysis of this survey.}
\end{table*}

\subsection{Server-Side Aggregation for Shared Models}

The server can also adjust the weights of the updates it aggregates. The influence of a client then depends on how often its updates arrive and how much weight they receive. Weighting can rebalance the updates of a round, but it cannot represent an environment from which no update arrives, and criteria that compare updates with a reference can downweight environments that the reference does not reflect. Four groups of methods set weights by sample size, update consistency and contribution, distribution statistics, or performance feedback (Fig.~\ref{fig:heterogeneity_mitigation}(b), where longer bars indicate larger weights).

\subsubsection{Sample-Size-Based Weighting}
Sample-size-based methods weight each update by the local dataset size, as in FedAvg~\cite{ref458}. VREM-FL~\cite{ref417} and MMFL~\cite{ref421} keep these weights and account for mobility only in scheduling and in selecting the vehicle that aggregates the models. Under limited connectivity, a client in a poorly covered environment contributes less often and receives less total weight across rounds than a better-connected client with the same sample count. The UAV-assisted hierarchical scheme~\cite{ref434} cancels this bias by dividing the weight of each received update by its transmission success probability, which changes with the distance of the client to its UAV. Within a round, a client that stays long in one place can hold many similar samples and outweigh a client with fewer samples from a new environment. Sample counts show how much data a client holds, not how many environments the data cover.

\subsubsection{Update Consistency and Contribution-Based Weighting}
These methods set weights by comparing local models or updates with a reference direction. FedAdp~\cite{ref459} uses a nonlinear function of the angle between local and global gradient estimates, GPAFed~\cite{ref460} guides aggregation by gradient projection, and LCEFL~\cite{ref461} estimates client contributions by model projection. FedSN~\cite{ref538} applies a similar comparison to LEO satellites but reads a large distance from the latest global model as staleness and defers such models to the end of the round. Under mobility, updates from frequent contributors dominate the reference direction, so useful updates from underrepresented environments align poorly with it and are downweighted. A downweighted update affects the global model less, so the bias toward frequent contributors reinforces itself across rounds. Reading distance as staleness has a similar cost, because an update from a client that reconnects after a long gap can be both stale and trained in a new environment.

\subsubsection{Distribution Statistics-Based Weighting}
Here, weights come from statistics of local data. FedDisco~\cite{ref462} uses the sample count of each client and the discrepancy between its class distribution and a reference, and FedGau~\cite{ref46201} gives larger weights to vehicles whose pixel statistics are closer to those of their edge server. A client far from the reference receives a smaller weight even if its environment is underrepresented. Class statistics miss input shifts, such as lighting changes under stable class proportions, whereas pixel statistics follow such shifts but carry no class information. Statistics reported once become outdated as clients move, and repeated reports add communication cost and can reveal the environments a client visits.

\subsubsection{Weighting Based on Performance Feedback}
Weights can also come from local training losses, data reliability, or model performance on reference data. FedLAW~\cite{ref463} learns client weights and a global scaling factor by minimizing the loss of the aggregated model on server-side proxy data, which it assumes follow the target distribution. FedMES~\cite{ref534} weights each UAV in a swarm by the reliability of its recent sensing data and treats missing samples and deviations from a smooth trajectory fit as unreliable. Local losses are hard to compare across clients with different class compositions or input quality, and a high loss or low reliability score caused by a new environment is hard to distinguish from one caused by noisy data. A fixed proxy dataset also covers only some of the conditions that moving clients encounter, and keeping it current would require the server to collect the data that FL is meant to keep local. Apart from the correction for unequal connectivity~\cite{ref434}, these criteria ignore whether an update comes from an underrepresented environment. Participation management therefore complements weighted aggregation by helping clients in such environments deliver their updates.
\vspace{-6pt}

\subsection{Personalized Federated Learning}

A single shared model may still perform unevenly across clients. PFL learns models tailored to individual clients or groups, and its methods differ in what clients share and how they adapt (Fig.~\ref{fig:heterogeneity_mitigation}(c)). Most PFL methods assume that the data distribution of a client stays the same, so a tailored model remains suitable. The data of a mobile client, however, depend on where it is, so the model that suits it changes as it moves.

\subsubsection{Knowledge Transfer-Based Personalization}
Teacher predictions or shared feature representations guide local training while clients keep personalized models. In prediction distillation, DB-EPFD~\cite{ref464} groups vehicles by road type and weather, and each vehicle distills knowledge from the feature extractors of other groups on its own data. In prototype sharing, clients exchange class prototypes, each typically the mean feature vector of the local samples of a class. FedProto~\cite{ref466} aggregates prototypes by class and penalizes discrepancies between local and global prototypes, and pFedLVM~\cite{ref465} aligns the features of each vehicle model with shared features produced by a large vision model on the server. Matching requires consistent class semantics and, for prototypes, compatible feature spaces. In a new environment, a teacher can be unreliable on the new inputs, and a global prototype may not match how a class appears there, so matching either can cause negative transfer.

\subsubsection{Group Model-Based Personalization}
These methods train one model per client group. Groups are formed by local data statistics, update similarity, or the losses of candidate models on local data~\cite{ref467,ref468}, which reduces conflicts among the updates within a group. Such groups may differ from clusters formed for local communication. CVFL~\cite{ref426} groups vehicles whose links last long enough to complete training and upload and trains separate models for vehicles with similar updates. FedRAV~\cite{ref1016} partitions vehicles into regions once by location and label distribution and trains regional and vehicle-specific models, and FIELDING~\cite{ref469} uses detected data drift to decide when to recluster clients. Coarse groups leave substantial heterogeneity within them, and overly fine groups leave some with too little data. As clients move, distribution shifts change which clients benefit from sharing a model, and intermittent participation delays the information needed to reassess group assignments. Regrouping must balance timely adaptation against disruption to training and additional overhead.

\subsubsection{Parameter Sharing and Personalized Optimization}
Parameter sharing aggregates selected parameters or modules, and each client keeps the remaining parameters local. For example, the scheme in~\cite{ref470} aggregates a shared backbone through hovering UAVs, while each ground device keeps its final layer local. Personalized optimization penalizes deviations from a shared model or uses a prior over model parameters~\cite{ref471}, and MACFL~\cite{ref428} evaluates the loss of each user after one local gradient step from the model of its current access point. Extensive sharing or strong regularization limits adaptation to new environments, whereas too little sharing limits collaboration for clients with few samples. A client that has just entered a new environment faces both risks at once, because it must adapt while holding few samples from that environment. The benefit of PFL for a mobile client therefore depends on whether its model can adapt to a new environment before the client leaves it.
\vspace{-6pt}

\begin{figure}[!t]
\centering
\includegraphics[width=\columnwidth]{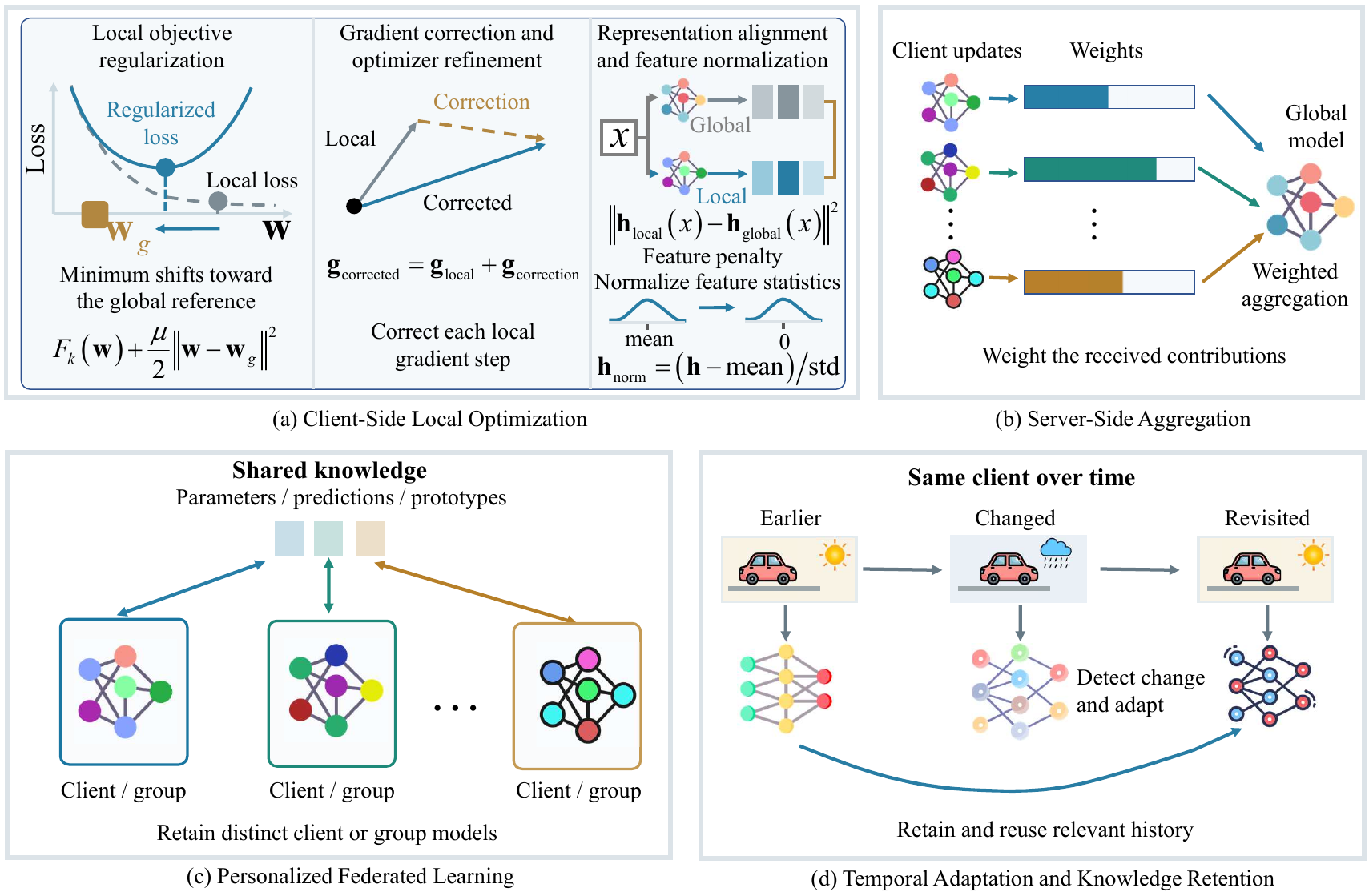}
\caption{Representative mechanisms for mitigating data heterogeneity
and distribution shifts in mobile FL.}
\label{fig:heterogeneity_mitigation}
\end{figure}

\begin{table*}[!t]
\centering
\caption{Privacy Mechanisms and Design Requirements for Mobile FL}
\label{tab:privacy_mobility}

\begin{tblr}{
    width = \textwidth,
    colspec = {
        X[10,c,m]
        X[17,l,m]
        X[25,l,m]
        X[18,l,m]
        X[30,l,m]
    },
    cells = {valign=m,font=\scriptsize},
    row{1} = {font=\scriptsize\bfseries,halign=c},
    cell{2}{1} = {r=4}{
        halign=c,valign=m,font=\scriptsize\bfseries
    },
    cell{6}{1} = {r=5}{
        halign=c,valign=m,font=\scriptsize\bfseries
    },
    cell{11}{1} = {r=4}{
        halign=c,valign=m,font=\scriptsize\bfseries
    },
    colsep = 1pt,
    rowsep = 0.5pt,
    hline{1,Z} = {0.8pt},
    hline{2,6,11} = {0.5pt},
    hline{3-5,7-10,12-14} = {2-5}{0.4pt},
}
Design Focus
& Approach or Design Task
& Core Mechanism
& Representative Studies
& Key Conditions and Mobility Limitations
\\

{Secure\\Computation\\and Supporting\\Mechanisms}
& Masking and Secret Sharing
& Mask individual updates; use secret shares for aggregate unmasking
& {DRGM~\cite{ref475}, Aion~\cite{ref476}\\ SparsiFL~\cite{ref478}}
& Share holders must stay reachable until the round completes; co-moving clients drop out together and block recovery
\\

& Homomorphic Encryption and Low-Interaction Aggregation
& Aggregate encrypted updates; reduce client interaction through decryption design or auxiliary committees
& {SAMK~\cite{ref479}, DTPA~\cite{ref480}\\ Willow~\cite{ref49907}}
& Encrypted uploads must fit within a contact window; availability and non-collusion requirements move to whoever decrypts
\\

& Integrity Verification and Robust Aggregation
& Verify aggregation correctness; separately filter or limit harmful updates
& {Janus~\cite{ref49906}, LC-VPFL~\cite{ref49905}\\ ClusterGuard~\cite{ref481}}
& Proofs must cover every received update; filters must separate poisoning from movement-induced shifts
\\

& Identity Protection and Accountability
& Authenticate clients with limited identity disclosure; restrict misbehaving ones
& {Authentication scheme~\cite{ref484}\\ WhiteCloak~\cite{ref485}}
& Bans must follow clients across credentials, servers, and operators; timing and access points can link renewed credentials
\\

{Differential\\Privacy}
& Protection Granularity and Perturbation Placement
& Specify the protected unit, where noise is added, and what the adversary observes
& {Record-level DP~\cite{ref494}\\ client-level DP~\cite{ref407,ref501}\\ local DP~\cite{ref487}}
& Central DP requires trusting every edge server on a route; local DP noise averages out poorly when a server gathers few clients
\\

& Adaptive Perturbation and Utility Optimization
& Adapt clipping and noise, schedule budgets over rounds, or modify local optimization
& {Adaptive clipping~\cite{ref502}\\ AdapLDP-FL~\cite{ref488}\\ RAFLS~\cite{ref489}\\ budget allocation~\cite{ref503}\\ DP-FedSAM~\cite{ref501}}
& Adaptation from private data needs privacy analysis; stable clients, a known participation period, and spare computation are assumed, which mobility weakens
\\

& Secure Computation with DP
& Generate noise jointly by clients or within MPC so that no single party sees the unperturbed aggregate
& {DP-BREM$^{+}$~\cite{ref494}\\ MPC noise sampling~\cite{ref499111}\\ finite-precision analysis~\cite{ref1015}}
& Noise must stay unknown to colluding parties; enough honest clients must complete each round; analysis must cover finite-precision sampling
\\

& Shuffling with DP
& Shuffle randomized messages to hide senders and amplify privacy
& Camel~\cite{ref496}
& Timestamps and access locations can reveal senders; amplification weakens with few messages
\\

& Compression with DP
& Combine sparse or quantized updates with DP to reduce communication
& {FedSDP~\cite{ref497}, Clover~\cite{ref49910}}
& Analysis must cover the order of compression and noise; released indices may reveal location
\\

{Design\\Requirements\\under Dynamic\\Participation}
& Dropout Recovery and Noise Calibration
& Retain recovery information and calibrate noise for dropouts; transfer gradient and noise shares across rounds by secret resharing
& {Base-station-assisted recovery~\cite{ref49908}\\ LightDP-FL~\cite{ref505}\\ DMM~\cite{ref493}}
& Check recovery and DP separately before release; clients that leave together can exceed the assumed bounds on dropout and collusion
\\

& Multi-Round Participation and Privacy Accounting
& Compose DP guarantees across releases; account for partial participation, sampling, and dropout
& {R\'enyi DP~\cite{ref500}\\ noise cancellation~\cite{ref492}\\ sampling amplification~\cite{ref506}}
& Carry accounting across handovers and failed rounds; apply amplification only if sampling and participation visibility match its assumptions
\\

& Participation and Resource Optimization under Privacy Constraints
& Coordinate client selection, computing and communication resources, and noise settings under DP constraints
& {DFed-ADP~\cite{ref407}\\ dynamic power control~\cite{ref504}}
& Analyze data-dependent selection; weigh completion against remaining budget and coverage; channel-noise DP relies on aging channel estimates
\\

& Location Privacy of Participation and Scheduling
& Hide senders; batch uploads at relays; report minimal mobility information
& {WhiteCloak~\cite{ref485}, Camel~\cite{ref496}}
& Timing and access points link rounds into a route; finer scheduling needs more location data
\\
\end{tblr}
\end{table*}

\subsection{Temporal Adaptation and Domain Generalization}

Drift detection identifies distribution shifts over time, temporal adaptation adjusts models to them, knowledge retention reduces forgetting during adaptation, and domain generalization prepares models for environments unseen during training. Fig.~\ref{fig:heterogeneity_mitigation}(d) shows how a client adapts to new conditions and reuses prior knowledge when conditions recur.

\subsubsection{Drift Detection and Dynamic Grouping}
Drift detection compares recent prediction losses or data statistics with historical baselines. After a detected shift, a client can be reassigned to another model or group based on distribution similarity or on the performance of candidate models on its recent data~\cite{ref469}. HiMAC~\cite{ref472} instead uses predicted client movement to trigger collaboration between edge servers before a client arrives. Sampling fluctuations can trigger false alarms and unnecessary regrouping, whereas delayed detection leaves a client with a model that fits its current data poorly. Intermittent participation can further delay drift reporting and reassignment. Evaluations with mobile clients therefore need to report the false alarm rate and whether reassignment completes before the next move of the client.

\subsubsection{Historical Knowledge Retention and Selective Transfer}
Knowledge retention preserves what clients learned under earlier conditions as they adapt to new data, by replaying stored samples, distilling from an earlier model, or retaining task-specific parameters. Selective transfer complements retention by weighting knowledge from other clients by its relevance to the current data of the receiving client, which reduces negative transfer. For example, Hier-FCL~\cite{ref473} combines sample replay and distillation from an earlier model with aggregation among clients grouped by data similarity. Retained knowledge helps when similar conditions recur, but strong retention constraints limit adaptation. Mobility also shifts feature distributions or class proportions within a fixed task and label set. Such shifts lack the task boundaries at which many retention methods decide what to store.

\subsubsection{Robust Generalization under Deployment Distribution Shifts}
Domain generalization improves performance in unseen environments using only source-domain data during training, through semantics-preserving augmentation, prediction consistency regularization, or aggregation based on estimated generalization performance~\cite{ref474}. FedS2R~\cite{ref47401} distills a global segmentation model from clients trained on different synthetic driving datasets and tests it on real scenes. For robot motion planning, the framework in~\cite{ref551} selects among locally trained policies using guarantees on their arrival time and safety in new environments. Generalization depends on the diversity of training environments. Synthetic data can add conditions that no client has visited, but only if they capture the sensing conditions of deployment, and shifts that neither source covers still require adaptation after deployment.

\textit{Lessons learned.} In mobile FL, movement changes both the data that clients collect and their opportunities to participate. An environment that is new to one client may already be represented in the data of others. If clients from particular environments contribute less often, however, those environments are underrepresented in the received updates, and intermittent participation slows adaptation. Mitigating data heterogeneity and distribution shifts therefore also depends on which clients participate and how often.
\vspace{-6pt}

\section{Privacy-Preserving FL under Mobility}

Section~\uppercase\expandafter{\romannumeral3}-D shows how mobility shifts the trade-off among privacy protection, model utility, and training overhead. This section traces these effects to the assumptions of the two main approaches, secure computation and DP. Secure aggregation assumes that enough parties remain available to complete each round, and DP analyses assume a fixed set of trusted parties and client participation that matches their sampling model. Mobile clients, however, drop out during protocol exchanges, upload through edge servers that may belong to different operators, and are selected by location or contact time rather than at random. Even when these assumptions hold, the times and places of participation can still reveal client movements. The two approaches are reviewed first, followed by the requirements that dynamic participation places on both. Table~\ref{tab:privacy_mobility} and Fig.~\ref{fig:privacy_mobility} summarize them.
\vspace{-6pt}

\subsection{Secure Computation and Update Confidentiality}

Secure aggregation lets the server obtain the aggregate of client updates without learning more about any individual update than the aggregate reveals (Fig.~\ref{fig:privacy_mobility}(a)). Protocols build on masking, often combined with secret sharing~\cite{ref475,ref476,ref478}, or on homomorphic encryption~\cite{ref479,ref480,ref49907}, and their confidentiality holds only against a stated adversary model and collusion bound. Under mobility, whether a round completes depends on how many exchanges follow each upload and who must stay connected for them. Hiding individual updates also makes misbehavior harder to detect, so secure aggregation needs mechanisms that verify the aggregate, limit poisoned contributions, and keep anonymous clients accountable. Rounds complete more reliably when they rely on infrastructure rather than on mobile clients, yet integrity and accountability then rest on edge servers that each see only part of the behavior of a client and may belong to different operators.\looseness=-1

\subsubsection{Masking and Secret Sharing}
Masking protocols tolerate dropouts by having other parties supply the information needed to remove the masks of clients that fail to upload. In the standard design~\cite{ref107}, these parties are the other clients, which must stay online after uploading. The key question for mobile clients is therefore which parties the masks of a client depend on and whether they remain reachable until the round completes. DRGM~\cite{ref475} keeps masking within small vehicle groups that prepare masking material for several rounds in advance, and SparsiFL~\cite{ref478} limits masking and share exchange to a few neighbors in a sparse graph, so each client depends on fewer others. Aion~\cite{ref476} instead moves the dependence to the aggregators. Clients share their masking secrets with the aggregators once at initialization, and the aggregators then remove the masks in every round without help from clients.

Mobility changes which design holds up. Clients grouped by location, such as vehicles on the same road, often leave coverage together. Shares kept within such a group can then block recovery even when most other clients are still online. In a sparse graph, neighbors that drop out before uploading also remove masks that protect a client, so a small coalition of the remaining neighbors and the server can expose its update. Aggregator-held secrets avoid both problems because clients can disconnect right after uploading, but enough aggregators must stay available, and under partial synchrony fewer than one third of them may be malicious. Masks are therefore safer when they depend on infrastructure or on clients whose movements are unlikely to coincide.

\subsubsection{Homomorphic Encryption and Low-Interaction Aggregation}
Homomorphic encryption shifts the effect of dropouts from mask removal to decryption. Because the server adds encrypted updates directly, a client that fails to upload is simply missing from the sum. Encrypted updates, however, are larger and costlier to produce than masked ones, so a client with a short contact may not finish its upload, and some parties must still decrypt the aggregate. In SAMK~\cite{ref479}, each client decrypts the aggregate with its own key, so a client that disconnects after uploading can decrypt the result when it reconnects. DTPA~\cite{ref480} splits decryption among participants selected to reduce waiting and completes aggregation even when some of them drop out. Willow~\cite{ref49907} hands setup and decryption to a small committee, so each client sends a single message, and clients whose contact windows never overlap can join the same aggregate. The availability requirement thus moves to whoever decrypts. Decryption by several mobile clients fails like mask recovery when those clients leave coverage together, and a decryption committee carries the non-collusion assumption. Low-interaction designs therefore help mobile clients most when each encrypted upload fits within a contact window and decryption rests on parties less mobile than the clients.

\begin{figure}[!t]
\centering
\includegraphics[width=\columnwidth]{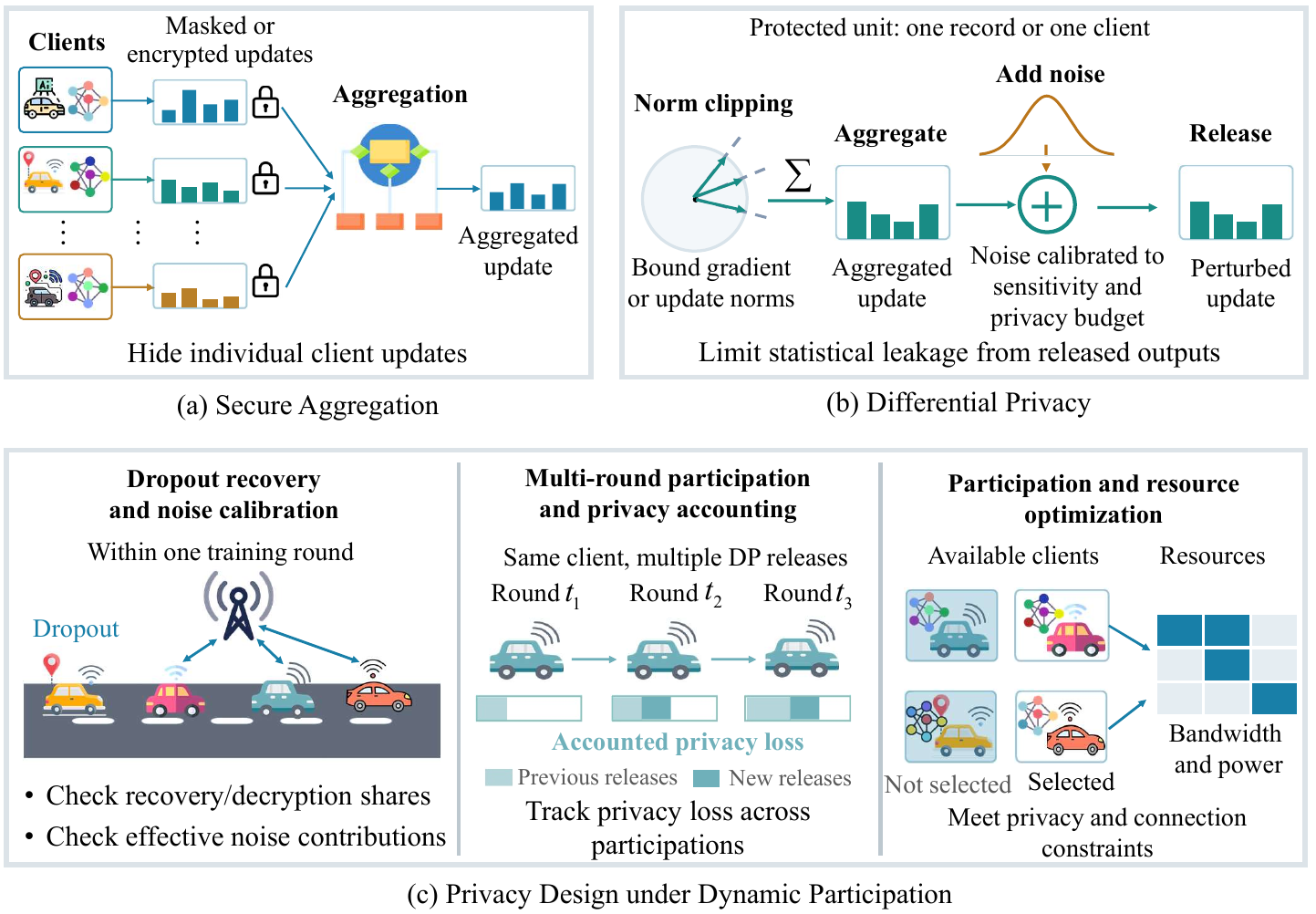}
\caption{Conceptual overview of privacy protection in mobile FL:
(a) secure aggregation;
(b) a DP implementation with clipping and noise addition
to the aggregate; and
(c) privacy mechanism design under dynamic participation.}
\label{fig:privacy_mobility}
\end{figure}

\subsubsection{Integrity Verification and Robust Aggregation}
Confidentiality alone does not ensure integrity. Verification establishes that the server combined the accepted updates correctly, and robust aggregation limits poisoned updates that a correct sum would still include. Both rely on references that mobility unsettles, namely the set of updates that count in a round and the expected form of an honest update. Janus~\cite{ref49906} verifies aggregation across multiple rounds with separable homomorphic commitments, assuming two non-colluding servers, and LC-VPFL~\cite{ref49905} combines homomorphic-hash verification with dropout-tolerant secure aggregation. ClusterGuard~\cite{ref481} judges updates that the server cannot inspect by securely aggregating them within clusters and excluding clusters whose aggregates deviate in cosine similarity or norm from a reference computed on a small trusted dataset.

Under mobility, verification confirms the sum but not who was left out. Because dropouts change the accepted set in every round, an omitted update is indistinguishable from a dropout unless inclusion is also proven. Clients that enter new areas produce honest updates that deviate from a reference lacking these conditions, so similarity and norm tests can reject the updates that carry the newest information, and cluster-level exclusion discards other honest updates as well. Mobility also extends the reach of an attacker. A malicious client can poison several regional aggregates as it moves between edge servers, each of which observes only part of its behavior, and a client that misreports its route can be selected more often by mobility-aware scheduling. Integrity checks for mobile FL therefore need to prove inclusion as well as correct summation, separate poisoning from movement-induced shifts, and follow the behavior of a client across edge servers.

\subsubsection{Identity Protection and Accountability}
Anonymity and accountability pull in opposite directions, and mobility strengthens both demands. Mobile clients should renew their credentials often, because uploads made under one credential at successive access points can be linked into a route, yet the same renewal lets a banned client return under a fresh credential. Mobile clients also authenticate anew at each access point, so authentication must be cheap enough to repeat within a short contact. The work in~\cite{ref484} combines elliptic-curve cryptography with the Chinese remainder theorem to keep authentication lightweight in UAV-assisted vehicular networks. WhiteCloak~\cite{ref485} combines anonymous credentials with zero-knowledge blacklist checks, so a banned client cannot rejoin under a new credential and no client has to reveal its real identity.\looseness=-1

A ban must hold wherever the client reconnects. It stops a client at the next edge server only if the updated blacklist reaches that server first and the check finishes within the brief contact. Servers of different operators must also agree on who may add to the blacklist, or one operator could exclude honest clients on its own. Anonymity has limits of its own. Credentials hide who a client is but not when and where it participates, so when few clients share a cell or road segment, upload times and adjacent access points can link its old and new credentials. Shorter credential lifetimes add renewal cost and hinder the detection of misbehavior across rounds, yet still fail to keep the route private. Mobile FL thus requires bans that follow a client across credentials, edge servers, and operators without linking the rounds of honest clients.
\vspace{-6pt}

\subsection{Differential Privacy and Statistical Leakage Control}

DP limits how much the distribution of released outputs can change between neighboring datasets, which differ by adding, removing, or replacing one protected unit, such as a single record or all data of one client. A randomized mechanism $\mathcal{M}$ satisfies $(\epsilon,\delta)$-DP if, for any neighboring datasets $\mathcal{D}$ and $\mathcal{D}'$ and any measurable output event $O$, it holds that
\begin{equation}
\Pr[\mathcal{M}(\mathcal{D})\in O]
\leq e^{\epsilon}\Pr[\mathcal{M}(\mathcal{D}')\in O]+\delta,
\end{equation}
where $\epsilon$ bounds the privacy loss and $\delta$ is an additive slack parameter. Record-level and client-level DP protect different units, so the same $\epsilon$ and $\delta$ give different protection.

In FL, such a guarantee is established in three steps, each resting on an assumption fixed in advance. Mechanisms clip gradients or model updates to bound sensitivity, the maximum change in the statistic between neighboring datasets, add noise calibrated to this bound and the target privacy parameters~\cite{ref486}, and accumulate privacy loss over all releases to which a protected unit contributes~\cite{ref500}. The placement of noise depends on the trust model; Fig.~\ref{fig:privacy_mobility}(b) illustrates Gaussian noise added after the clipped contributions are aggregated. Mobility unsettles each step. Fewer arriving updates raise the sensitivity of an average over the received updates and reduce the noise that clients add jointly, and the route of a client, rather than a sampling rule, determines how often it contributes. The guarantee that holds in deployment can therefore differ from the designed one.

\subsubsection{Protection Granularity and Perturbation Placement}
Under mobility, each choice of protection granularity and perturbation placement costs trust, accuracy, or participation. Record-level DP~\cite{ref494} protects an individual training record, whereas client-level DP~\cite{ref407,ref501} protects the entire local dataset of a client. Consecutive frames or position samples collected along one route together describe that route, so record-level protection of the route weakens as more records describe it, while client-level DP covers the route as a whole. Client-level noise, however, is scaled to the contribution of a whole client, so the aggregate becomes noisier when few clients contribute to a round.

Perturbation placement determines which parties see unperturbed updates and must therefore be trusted. In central DP, a trusted server applies the DP mechanism to the aggregate of unperturbed updates~\cite{ref494}, which under mobility requires trusting every edge server on the route of a client, possibly of different operators. In local DP, each client randomizes its update before transmission, so the guarantee holds at any semi-honest server~\cite{ref487}, but the higher noise averages out poorly when an edge server gathers few clients. Noise generated jointly by clients under secure aggregation avoids both drawbacks but falls short of the guarantee if too few clients deliver their noise shares. The suitable combination therefore depends on how many clients an edge server gathers per round and whether the servers along a route are trusted.
\vspace{-2pt}

\subsubsection{Adaptive Perturbation and Utility Optimization}
Methods that recover utility under DP rest on conditions that mobility weakens, namely a stable set of clients, a known participation period, and spare local computation. Clipping bounds sensitivity at the cost of bias, and added noise reduces accuracy and slows convergence. Because update norms vary across clients and rounds, a fixed threshold clips some updates much more heavily than others. Adaptive clipping adjusts the threshold using a differentially private estimate of a chosen quantile, such as the median, of pre-clipping update norms~\cite{ref502}. AdapLDP-FL~\cite{ref488} uses client-specific noise scales and adjusts update directions, and RAFLS~\cite{ref489} calibrates noise to the sensitivity of each layer, incorporates shuffling, and uses R\'enyi DP for accounting. The time-adaptive scheme in~\cite{ref503} allocates more budget to later rounds within the total budget of each client, and DP-FedSAM~\cite{ref501} uses sharpness-aware minimization to find flatter solutions that are less sensitive to DP noise. If any setting is adapted from statistics of private training data, the adaptation must also be covered by the privacy analysis.

Each condition can fail under mobility. Adaptive clipping assumes that the clients of one round resemble those of the next, yet a client that has just entered an unfamiliar area often produces a larger update. A threshold that tracks typical norms clips this update most heavily, although it carries the newest information about the area. Budget schedules assume that a client stays for the rounds for which its budget is saved, so a client that leaves earlier has made its updates noisier than necessary. Sharpness-aware training adds gradient computations to each local step, which a brief contact may not allow. Adaptation in mobile FL therefore needs to follow the area, expected stay, and available computation of each client. Because this information is itself sensitive, such tuning must keep the sensitivity bound valid and must not reveal the route of a client.

\subsubsection{Joint Design with Secure Computation, Shuffling, and Compression}
Combining DP with secure computation~\cite{ref494,ref499111}, shuffling~\cite{ref496}, or compression~\cite{ref497,ref49910} reduces reliance on a trusted server, amplifies privacy, or reduces communication, respectively. Each combination adds assumptions about what the adversary observes and how many clients take part, and mobility weakens both.

Secure computation hides the unperturbed aggregate, but the DP guarantee then rests on noise generated inside the protocol. DP-BREM$^{+}$~\cite{ref494} has clients generate this noise jointly under secure aggregation, and the scheme in~\cite{ref499111} lowers the cost of sampling it within secure multiparty computation (MPC) through table lookups under a semi-honest adversary model. The guarantee depends on whether the sampler produces the intended distribution and how much of the noise colluding parties can infer. A fixed-point implementation of the \mbox{DP-BREM$^{+}$} sampler, for example, can leak information~\cite{ref1015}. Under mobility, the guarantee also depends on how many honest clients remain to contribute their noise shares.

Shuffling hides which client sent each locally randomized update. Camel~\cite{ref496} shuffles messages by secret sharing and verifies the shuffle with integrity checks. Amplification bounds assume anonymous senders and weaken as fewer messages are mixed. In mobile deployments, timestamps, access locations, or message identifiers may link shuffled messages to their senders, and an edge server may gather too few messages in a round for significant amplification unless it delays aggregation.

Compression suits brief contacts but changes what is released. FedSDP~\cite{ref497} combines top-$k$ sparsification of vehicle uploads with shuffling, yet the retained coordinates can disclose information about local data. Clover~\cite{ref49910} instead aggregates sparse gradients over three non-colluding servers that hide the retained values and indices of each client and adds jointly generated noise for client-level DP. The analysis must account for the order of sparsification and noise addition and cover any disclosed indices, which may also indicate where a client has been. More generally, the adversary sees the time and access point of every message. A DP guarantee for a joint design must therefore be established for the protocol as deployed, covering this view, disclosed indices, and finite-precision noise generation, for the number of honest clients that complete each round.
\vspace{-6pt}

\subsection{Privacy Mechanism Design under Dynamic Participation}

In mobile FL, movement rather than the designer largely determines which clients participate. This subsection turns from the assumptions that mobility weakens to designs for the participation that actually occurs (Fig.~\ref{fig:privacy_mobility}(c)). It covers dropout recovery and noise calibration within a round, privacy accounting across rounds, participation and resource optimization under privacy constraints, and the location privacy of participation itself.

\subsubsection{Dropout Recovery and Noise Calibration}
Dropouts affect the two mechanisms differently. Secure aggregation fails visibly when too few shares remain, whereas DP gives no such signal. With fewer uploads than planned, its noise can be larger than needed, which costs accuracy, or smaller than required, which weakens the guarantee. In secure aggregation, a client that disconnects after uploading can still be included if the remaining participants supply enough shares. Because a late upload is hard to tell from a dropout under variable wireless delay, the set of surviving clients must be fixed before unmasking, or a late update could be exposed~\cite{ref107}. The scheme in~\cite{ref49908} keeps recovery shares on base stations by threshold secret sharing, so aggregation survives client and base-station dropouts if enough base stations respond. The non-collusion assumption then moves from clients to base stations.\looseness=-1

For DP, the effect of dropouts on sensitivity depends on the aggregation rule. When the server averages received updates with equal weights, fewer updates give each remaining update more weight and can raise the sensitivity. Noise set by each client from the planned participation, as in DFed-ADP~\cite{ref407}, becomes larger than needed, whereas noise added jointly loses the shares of dropped clients. LightDP-FL~\cite{ref505} therefore calibrates individual and pairwise Gaussian noise under specified limits on the numbers of non-uploading and colluding clients. When committee membership changes, DMM~\cite{ref493} passes gradient and noise shares from one client committee to the next by secret resharing, which fails if too many outgoing members leave before resharing completes.

Each of these designs holds only within a bound on the number of clients or auxiliary nodes that drop out or collude. Under mobility, dropouts cluster in some rounds because clients that travel together leave coverage together. A bound set for typical rounds is then exceeded in some rounds, and a bound set for the worst round adds noise and overhead in all others. Because a shortfall in jointly generated noise does not stop a round, each round must pass two checks before release. It needs enough shares to recover the aggregate and enough surviving clients to keep it private under the assumed collusion bound. Otherwise, the aggregate must be withheld.

\subsubsection{Multi-Round Participation and Privacy Accounting}
Under mobility, cumulative privacy loss depends on the route of each client, which determines how many rounds it joins, which edge servers observe it, and whether its participation counts as random sampling. Privacy accounting bounds this loss across releases. It must use the same protected unit and neighboring relation throughout and cover all released information that the adversary can observe. R\'enyi DP obtains the bound by combining per-round guarantees~\cite{ref500}. Because clients participate in different numbers of rounds, the work in~\cite{ref492} combines noise cancellation with noise calibration based on the number of rounds each client has joined. Under mobility, this number follows the route and differs widely across clients. A single bound must then cover the most frequent participant, overstating the loss of all others.

When clients switch edge servers, the analysis must specify what each server observes and which servers may collude. It must account jointly for all disclosures across handovers, pseudonym changes, and training restarts, including perturbed messages or auxiliary statistics disclosed in rounds that produce no aggregate. Resending an already accounted-for output, or a result computed only from it, incurs no additional cost. Joint accounting is difficult in practice because each edge server sees only the rounds it served. A record shared among servers gives the total but links the rounds that pseudonym changes are meant to separate, whereas a record kept by the client avoids this linkage if the client knows the privacy parameters of every round it joined.

Random client sampling can tighten per-round bounds through privacy amplification~\cite{ref506}. In mobile FL, however, selection may depend on location, contact time, or the value of local data, and dropouts change which selected clients contribute. Even with random selection among the clients in coverage, a client present in most rounds is selected more often than one that rarely visits, so the fraction selected per round is not the sampling probability of each client. An amplified bound applies only if its assumptions hold for the actual selection and dropout processes and for what the adversary observes about participation. Otherwise, the unamplified bound applies, which requires more noise or fewer rounds for the same budget. Privacy accounting in mobile FL therefore has to follow each client along its route rather than rest on the view of a single server or a nominal sampling rate.

\subsubsection{Participation and Resource Optimization under Privacy Constraints}
In mobile FL, client selection and resource allocation are also privacy decisions. Selection determines how fast each client spends its privacy budget, and resource allocation can change the noise that protects each update. Within a specified budget, selection can favor clients whose data are expected to improve the model and who are likely to finish on time. DFed-ADP~\cite{ref407}, for example, analyzes how mobility-induced changes in vehicle participation affect the noise scale under client-level DP and selects vehicles by data importance and mobility conditions. Selection that depends on private data must be covered by the privacy analysis, including any disclosed selection decisions. Favoring timely completion also has a privacy cost, because clients with long or frequent contacts are selected most often and accumulate privacy loss fastest. Selection must therefore weigh the chance that a client completes the round against the budget it has left.

Wireless resource allocation can also affect the guarantee. In over-the-air aggregation, the work in~\cite{ref504} adjusts transmit power so that channel noise provides DP, and an auxiliary node adds noise when channel noise alone is insufficient. The guarantee then depends on the assumed channel model and on what the receiver observes. As devices move, channel estimates age, and power settings based on them can make the received signal of a client stronger, relative to the noise, than the guarantee assumes. Covering this error requires lower transmit power or more noise, which costs accuracy. Including clients from poorly connected regions also has a cost, because a perturbed update that arrives too late spends privacy budget without entering the aggregate. Selection and resource allocation therefore have to balance round completion, the remaining budget of each client, and the representation of different regions, all of which depend on client routes.

\subsubsection{Location Privacy of Participation and Scheduling}
Secure aggregation hides what a client sends, and DP bounds what the released outputs reveal. Neither hides when a client uploads or which base station, roadside unit, or edge server relays its update, and over many rounds this participation record traces the movements of the client. Anonymous credentials~\cite{ref485} and shuffling~\cite{ref496} hide the sender, but message timing and access points can still link its messages across rounds. The access network knows where a device connects in any case. The new exposure arises when this record reaches the FL server or is pooled across edge servers, which also removes the hidden participation that amplified bounds assume. A relaying node can batch uploads to hide their timing from the FL server, but each batch must still meet the round deadline.

Mobility-aware scheduling adds a second source of leakage. Its selection and clustering methods use client location, movement direction, trajectory similarity, or expected contact time, which clients or the network must report to the scheduler. In 5G systems, an FL application can request candidate devices by location and direction of movement~\cite{ref012}, so the returned list reveals where these devices are and where they are heading, even for devices that are never selected. Selection results also reflect the information behind them. For example, clusters formed by trajectory similarity show which clients follow similar routes. Reporting only coarse quantities, such as contact windows computed at the serving base station, limits this exposure at some cost in accuracy. Deciding whether a client can finish its upload in time needs only the answer of the base station, whereas ranking clients or dividing bandwidth among them needs finer information. The more precisely FL exploits client mobility, the more location information it collects and reveals.\looseness=-1

\textit{Lessons learned.} Mobility thus affects privacy protection in two ways. It weakens the assumptions of secure aggregation and DP, so their guarantees must be established for the participation that actually occurs. It also exposes when and where clients participate, which neither mechanism protects.
\vspace{-6pt}

\section{FL Applications across Mobile Settings}

\begin{figure}[!t]
\centering
\includegraphics[width=\columnwidth]{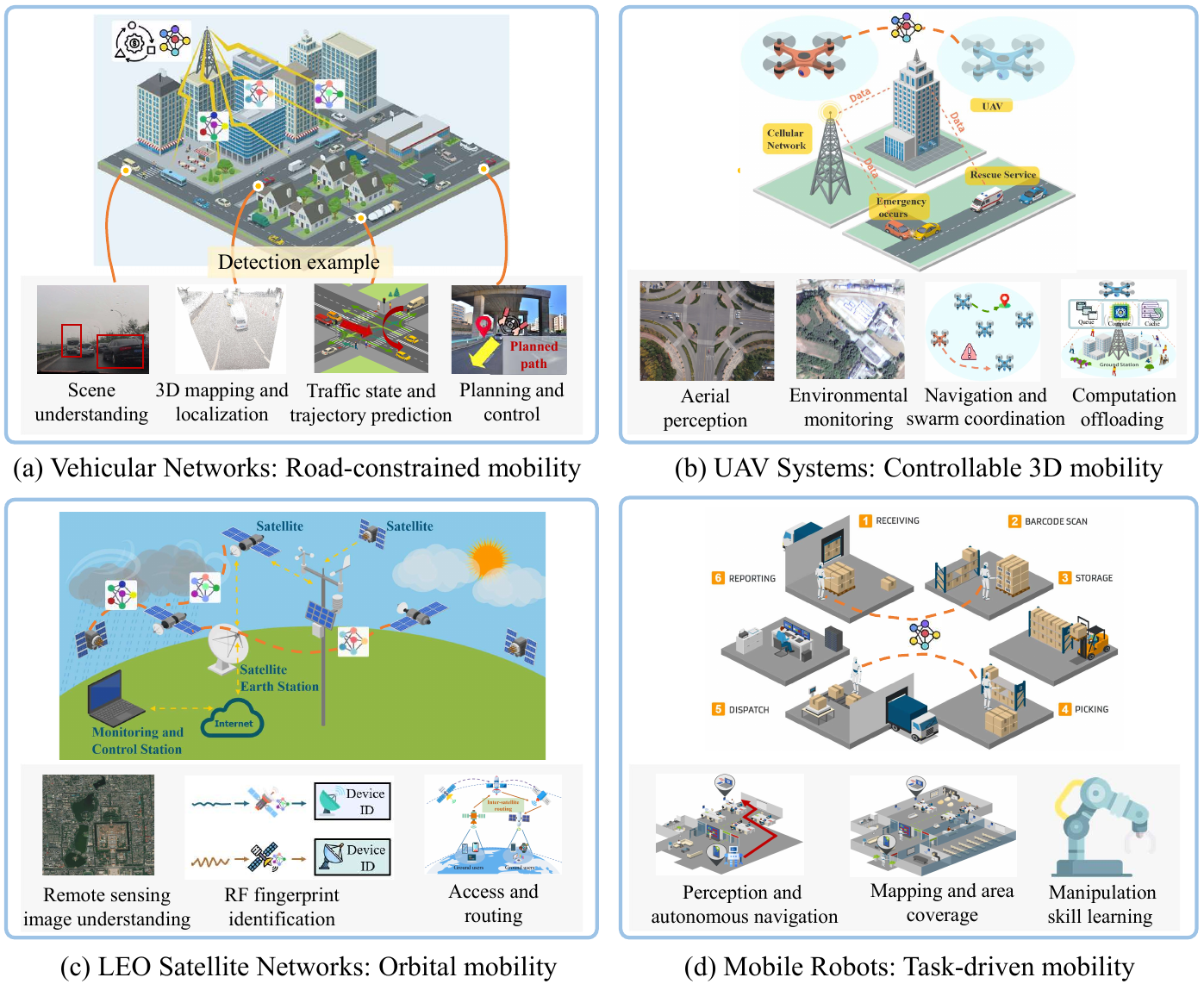}
\caption{Representative FL applications across four mobile settings with distinct mobility patterns.}
\label{fig:Representative_Application}
\end{figure}

This section reviews FL applications in vehicular networks, UAV systems, LEO satellite networks, and mobile robotics. These settings are chosen because their clients often train and exchange updates while moving, whereas smartphones typically participate in FL only when they are charging and connected to unmetered Wi-Fi~\cite{ref458}. Table~\ref{tab:mobile_settings} compares the four settings, and Fig.~\ref{fig:Representative_Application} summarizes representative applications in each setting.
\vspace{-6pt}

\subsection{Vehicular Networks and Intelligent Driving}
Vehicles observe changing road scenes as they travel, whereas roadside units observe traffic from fixed viewpoints. FL lets both learn from these complementary observations, although a vehicle may have only a short vehicle-to-everything (V2X) window to exchange updates with a roadside unit.
\subsubsection{Environmental Perception and Road Scene Understanding}
Perception models for segmentation, object detection, and bird's-eye-view (BEV) perception need to work across road layouts, weather, and traffic. Each vehicle observes only the conditions along its routes, so adverse weather and unusual traffic appear in few datasets. Studies address three obstacles. For differing conditions, federated image translation supports segmentation in fog by changing image appearance but not scene content~\cite{ref507}. For differing sensors, vehicles can compensate for missing LiDAR or radar inputs~\cite{ref508} or share a multi-camera BEV model while keeping layout-dependent parameters local~\cite{ref509}. For missing labels, training can avoid treating unannotated vehicles as background~\cite{ref508}, and roadside units can supervise scene-flow estimation, the prediction of 3D point motion, with successive camera and LiDAR frames instead of manual labels~\cite{ref510}. Mobility adds a further risk. Because few vehicles hold data from rare conditions, a few incomplete uploads over short V2X contacts can leave those conditions out of aggregation. Perception gains therefore need to be reported per driving condition and sensor configuration, together with the effective participation ratio.

\subsubsection{3D Environment Modeling and Localization}
3D models of roads and surrounding objects support localization, map updates, and driving simulation. FL combines partial vehicle views into shared models without sharing raw point clouds or images. Scene differences are handled by training separate models for groups of clients with similar feature distributions~\cite{ref512}. Limited observations are offset by shared models that densify low-resolution LiDAR scans for simultaneous localization and mapping (SLAM)~\cite{ref511} or initialize the reconstruction of new objects from a few views~\cite{ref513}. Large scenes can be reconstructed in parts, as compact 3D Gaussian models that edge and cloud nodes combine without receiving the original images~\cite{ref514}, and map maintenance relies on reliability-weighted aggregation and participation incentives~\cite{ref515}. Mobility determines where and when the shared map is refreshed. Updates arrive only from roads that participating vehicles travel and only when they connect, so the map stays current on busy routes but can become outdated elsewhere. Localization accuracy and reconstruction fidelity therefore need to be reported by region and observation age.

\subsubsection{Path Planning and Driving Control}
Planning and control models choose paths and generate steering, acceleration, and braking commands. When the states of nearby vehicles are incomplete, federated reinforcement learning can train planners on digital twins that combine observed states with estimates of missing ones~\cite{ref521}. Models trained on expert driving data from different scenarios can be aggregated to guide reinforcement learning~\cite{ref522}, and at roundabouts, rule-based guidance can be combined with federated reinforcement learning for vehicle--infrastructure cooperative control~\cite{ref523}. Planning and control act in real time, whereas federated updates arrive only when vehicles connect. Each vehicle therefore drives with the model it last received, and coordinating vehicles may run different policy versions. Collision rate, completion time, and path-tracking error should be evaluated under delayed updates, missing neighbor states, and mixed policy versions.
\vspace{-6pt}

\begin{table*}[!t]
\centering
\caption{Mobility, Contacts, FL Architectures, Constraints, and Open Issues across Mobile Settings}
\label{tab:mobile_settings}
\renewcommand{\arraystretch}{1.0}
\setlength{\tabcolsep}{2pt}
\scriptsize
\newcommand{\tb}{\par\noindent\hangindent=0.65em\hangafter=1\makebox[0.65em][l]{\textbullet}}
\begin{tabular}{|>{\centering\arraybackslash}m{0.07\textwidth}|
                >{\raggedright\arraybackslash}m{0.125\textwidth}|
                >{\raggedright\arraybackslash}m{0.125\textwidth}|
                >{\raggedright\arraybackslash}m{0.22\textwidth}|
                >{\raggedright\arraybackslash}m{0.16\textwidth}|
                >{\raggedright\arraybackslash}m{0.235\textwidth}|}
\hline
\multicolumn{1}{|>{\centering\arraybackslash}m{0.07\textwidth}|}{\textbf{Setting}} &
\multicolumn{1}{>{\centering\arraybackslash}m{0.125\textwidth}|}{\textbf{Mobility Pattern}} &
\multicolumn{1}{>{\centering\arraybackslash}m{0.125\textwidth}|}{\textbf{Contact Timescale}} &
\multicolumn{1}{>{\centering\arraybackslash}m{0.22\textwidth}|}{\textbf{Typical FL Architectures}} &
\multicolumn{1}{>{\centering\arraybackslash}m{0.16\textwidth}|}{\textbf{Main Constraints}} &
\multicolumn{1}{>{\centering\arraybackslash}m{0.235\textwidth}|}{\textbf{Key Open Issues}} \\
\hline
Vehicular networks &
\tb Road-bound routes set by travel demand
\tb Partly predictable but not controllable &
\tb Seconds to tens of seconds per RSU
\tb Frequent handovers &
\tb Vehicle--RSU--edge--cloud hierarchy~\mbox{\cite{ref510,ref514}}
\tb Clustered or partially shared models~\mbox{\cite{ref509,ref512}} &
\tb Brief contacts cut off uploads
\tb Rare conditions held by few vehicles &
\tb Rare conditions lost to incomplete uploads
\tb Map freshness on lightly traveled roads
\tb Mixed policy versions among vehicles \\
\hline
UAV systems &
\tb Free 3D flight
\tb Plannable within endurance &
\tb Planned windows
\tb Flights of tens of minutes &
\tb Over-the-air aggregation~\mbox{\cite{ref524}}
\tb Federated distillation~\mbox{\cite{ref529,ref530}}
\tb UAV--server split FL~\mbox{\cite{ref526}}
\tb Leaders and cluster heads~\mbox{\cite{ref531,ref533}} &
\tb Flight time and energy
\tb Air--ground bandwidth
\tb Viewpoint shift with altitude &
\tb Flight plans that budget sensing, training, and delivery
\tb Flights timed to satellite passes
\tb Swarm policies shaping training links \\
\hline
LEO satellite networks &
\tb Fixed orbits
\tb Fully predictable but not controllable &
\tb Minutes per periodic ground pass
\tb Inter-satellite links shift with orbit &
\tb Sub-models sized per satellite~\mbox{\cite{ref538}}
\tb Satellite--ground split FL~\mbox{\cite{ref539}}
\tb Intra- and inter-plane aggregation~\mbox{\cite{ref547}} &
\tb Short ground windows
\tb Compute and power limits
\tb Orbit-driven class imbalance and Doppler &
\tb Aggregation scheduled by ground tracks
\tb Orbital geometry in RF fingerprinting
\tb Region knowledge passed on at handover \\
\hline
Mobile robots &
\tb Site-bound
\tb Driven by learned policies &
\tb Mostly continuous within a site
\tb Local dead zones &
\tb Cloud or clustered~\mbox{\cite{ref548,ref551}}
\tb Peer-to-peer~\mbox{\cite{ref552}}
\tb Partial sharing of VLA models~\mbox{\cite{ref558}} &
\tb Policy-dependent data
\tb Unsafe live policy testing
\tb Site and embodiment differences &
\tb Checking averaged policies before deployment
\tb Recency-weighted spatial aggregation
\tb Navigation--manipulation coordination \\
\hline
\end{tabular}
\end{table*}

\subsection{UAV Systems}

Unlike vehicles, UAVs can choose where and at what altitude to fly, which determines both what they observe and when they can exchange updates. Flight endurance limits what a single flight can cover, and uploading imagery and video consumes scarce air--ground bandwidth.

\subsubsection{Aerial Perception and Video Understanding}
Aerial perception supports inspection, traffic monitoring, and disaster observation. Altitude and viewpoint change the scale and appearance of objects, so a model trained under one flight profile may perform poorly under another, and pooling updates from UAVs that fly different profiles lets the shared model cover more viewpoints. Limited bandwidth and onboard computing are handled by letting the wireless channel or a server take over part of the learning. With over-the-air aggregation, the channel sums the detector updates that UAVs transmit simultaneously~\cite{ref524}. With split FL for video event recognition, UAVs run only feature extraction, and a server performs temporal processing and classification~\cite{ref526}. Both designs need connectivity: over-the-air aggregation whenever updates are combined, and split FL at every training step. Because flight paths are planned, UAVs can be sent to viewpoints that the shared model handles poorly. Such viewpoints may lie beyond the range of ground stations, so collecting data there, training on it, and flying back to deliver the update all draw on the same flight time and energy.

\subsubsection{Environmental Monitoring and Disaster Assessment}
Environmental monitoring and disaster assessment need both wide coverage and local detail. Ground stations record continuously at fixed points, satellites cover large regions when they pass overhead, and UAVs add detail wherever they fly, so the role of a UAV depends on the platforms it works with. Alongside fixed stations, UAV swarms infer air quality from haze imagery, and a ground-based model refines these estimates with spatial and temporal patterns in station data~\cite{ref527}. Where satellite synthetic aperture radar (SAR) already covers a flooded region, UAV imagery provides the detail needed to delineate inundation boundaries~\cite{ref528}. Over limited links, federated distillation for flood assessment exchanges prediction scores and compressed intermediate features instead of model parameters~\cite{ref529,ref530}. Combining platforms thus turns differences in movement into complementary data, but only if observations of the same place correspond in time. A flood can spread between a satellite pass and a UAV flight, and without shared raw data the mismatch is hard to detect. Because satellite passes are predictable, UAV flights can be scheduled to follow them closely.

\subsubsection{Autonomous Navigation and Swarm Coordination}
Navigation and coordination policies decide how UAVs move, alone or as a swarm, and FL trains them, together with target-motion predictors for cooperative tracking, on experience gathered across missions. Swarm members contribute unequally, by role or by observation quality. In federated imitation learning, the demonstrations of a leader guide the coordinated actions of followers, who correct imitation errors with their own experience~\cite{ref531}. In air corridors, cluster heads adapt navigation models using flight data pooled from their members, and the cluster models are then aggregated~\cite{ref533}. In cooperative tracking, UAVs measure the same target with different accuracy, so target-motion predictors are trained on filtered measurements and aggregated with weights based on data reliability~\cite{ref534}. The swarm shapes FL most directly when it is itself the network, as in emergency communications, where federated reinforcement learning trains flight policies that balance the coverage that UAVs offer users against the connectivity among them~\cite{ref532}. Because the policy updates travel over these inter-UAV links, a policy that favors coverage also slows its own training.
\vspace{-6pt}

\subsection{LEO Satellite Networks and Onboard Intelligence}

Unlike vehicle routes, LEO orbits are known in advance, and unlike UAV flight paths, they cannot be changed for learning. Ground contacts last only minutes per pass, so satellites can neither downlink all their data nor rely on the ground for every decision. FL lets satellites, including those of competing operators, learn from one another's observations without moving raw data. Because coverage regions, ground contacts, and inter-satellite links all follow from the orbit, FL can plan around them instead of reacting to them.

\subsubsection{Earth Observation and Remote Sensing Image Understanding}
Remote sensing models classify scenes or label each pixel to map land cover. Each satellite images the regions along its own ground track, so agricultural scenes may dominate the data of one satellite and urban scenes those of another, and FL can learn classes that are sparse in any single satellite's data. On the observation side, reweighting the loss toward rare classes reduces bias toward common ones~\cite{ref540}, and shared representations derived from textual class descriptions guide feature learning when sensing modalities differ or are missing~\cite{ref541}. On the computing side, each satellite trains either a smaller version of the shared model that fits its resources~\cite{ref538} or, for foundation models, only the task head, while a ground server runs the backbone on features that satellites upload~\cite{ref539}. Orbits also make class differences predictable, because ground tracks and existing land-cover maps show which classes coming passes will contain, apart from cloud cover. The server can thus schedule rounds to include satellites that have just passed over regions rich in rare classes, balancing the shared model through the timing of participation and not only through loss weighting.

\subsubsection{Multi-Satellite Radio Frequency Fingerprint Identification}
Radio frequency (RF) fingerprint identification recognizes devices from the hardware imperfections imprinted on their signals, supporting physical-layer authentication. A satellite receives signals from each device only during passes, and satellites differ in which devices they observe and under what conditions. One strategy adapts the shared model to each satellite under onboard resource limits and changing connectivity~\cite{ref542}. Another learns receiver-invariant features, by aligning features across receivers~\cite{ref543} or by retaining transmitter traits while suppressing receiver traits~\cite{ref544}, but has been tested only with terrestrial receivers. On a satellite, much of the variation comes from the motion of the receiver. Doppler shift and elevation angle change continuously during a pass, yet they can be computed from orbital data once the approximate location of a device is known. Compensating for the Doppler shift and supplying both quantities to the model would leave FL mainly the hardware differences between receivers, which receiver-invariant methods address.

\subsubsection{Communication Service Optimization in Satellite Constellations}
Satellite constellations serve ground users through steerable beams and forward their traffic over inter-satellite links, and orbital motion keeps changing the serving beam, satellite, and links. A federated model can select beams from a predefined set to raise the average achievable rate~\cite{ref545}. Federated reinforcement learning on a digital twin of the network coordinates beam selection with transmit power and handover, improving energy efficiency under throughput requirements~\cite{ref546}. Routing agents that aggregate updates within and across orbital planes share forwarding experience among satellites~\cite{ref547}. Orbital motion also determines who can reuse what a satellite learns. Within an orbital plane, each satellite reaches the position of its predecessor minutes later and serves nearly the same region, so its knowledge of that region is most useful to the satellites that follow. Instead of averaging such knowledge into one constellation-wide model, handover could pass it to the next serving satellite along with the users.\looseness=-1
\vspace{-6pt}

\subsection{Mobile Robots and Embodied Intelligence}

Mobile robots usually operate within a single site, such as a warehouse, hospital, or home, with mostly continuous connectivity, so mobility affects what they observe more than when they can communicate. Robots at different sites encounter different layouts, objects, and tasks, and FL lets them pool this experience without sharing camera or LiDAR data that may record private spaces. Because learned policies decide much of their movement, a model trained through FL can change where robots go and thus what they observe next. The data of each robot then depend on the models that FL has produced, whereas FL usually assumes that client data do not depend on the model being trained.

\subsubsection{Environmental Perception and Autonomous Navigation}
Perception models estimate scene depth, traversable areas, and collision risk, and navigation policies turn these estimates into motion toward a goal. FL lets a robot learn from environments it has not visited, and the central question is whose experience to apply. For perception, robots with similar visual observations form groups that jointly predict traversability and collision risk~\cite{ref548}, and robots whose observations span several groups contribute to the depth estimation model of each~\cite{ref512}. Navigation policies trained through reinforcement learning can be averaged across all robots at regular intervals~\cite{ref550}, or candidate policies can be selected for a new environment by their estimated time to reach the goal and deployed by a cloud server without fine-tuning~\cite{ref551}. With periodic averaging, each robot resumes training with a policy that no robot has executed. A perception model can be checked on stored images, but a navigation policy cannot, because stored images show only what robots saw while following earlier policies, and driving with the new policy risks collisions. Estimating the performance of a policy before deployment, as time-to-goal estimates do, therefore matters more for navigation than for perception, and averaged policies may need testing in simulation first.

\subsubsection{Collaborative Mapping and Area Coverage}
Collaborative mapping combines the areas that robots observe along their routes into a shared map, and area coverage estimates how a quantity such as temperature varies across a site to decide where robots measure next. When poses in a common frame are known, neighboring robots can learn occupancy maps from LiDAR scans by exchanging model parameters and gradient estimates~\cite{ref552}. When poses must also be estimated, collaborative SLAM first aligns local maps and refines poses and then aggregates the model parts that reconstruct the map~\cite{ref553}. For coverage, Gaussian process models learn the field from compact summaries of local measurements and optimization updates exchanged among robots~\cite{ref554}, and each robot can train only on the samples relevant to its coverage decisions~\cite{ref555}. Both kinds of models describe places that can change. When a corridor is blocked or a heat source moves, only the robots that pass that place observe the change, and averaging all models lets the many that have not seen it outvote the few that have. Aggregation for spatial models thus needs to weight each contribution by whether, and how recently, the robot has observed the place it describes.

\subsubsection{Manipulation Skill Learning and Embodied Model Adaptation}
Manipulation policies map observations, and for some models language instructions, to actions such as grasping objects or opening drawers, and FL lets robots learn from demonstrations collected at other sites. Whole policies learned by imitation can be averaged, as in a federated manipulation benchmark~\cite{ref556}, or merged after their corresponding neurons are aligned so that behaviors learned at each site are retained~\cite{ref557}. Other designs share only part of a model. Some keep the robot-specific input and action components local and aggregate the core of a vision--language--action (VLA) model according to which modules each robot activates~\cite{ref558}. Others concentrate a limited communication budget on the slowest-converging components of a grasp-pose detector~\cite{ref559}. These methods have been evaluated in simulation or on fixed-base arms. On a mobile manipulator, a navigation policy decides where the robot stands before each grasp, and thus the viewpoint and reach. When FL updates that policy, the training data of the manipulation model shift even though the environment and tasks are unchanged, so updates to the two models need to be coordinated, for example by recording which navigation policy produced each manipulation sample.
\vspace{-6pt}

\subsection{Lessons Learned across Settings}
Across the four settings, FL moves from accepting mobility to shaping it. It accepts vehicle routes as they come, plans around satellite orbits known in advance, plans UAV flights together with learning, and changes robot movement through the policies it trains. One pattern nevertheless holds in all four. Knowledge about a place or condition is held by the clients that recently encountered it, such as vehicles that met a rare weather condition, satellites that just passed over rare land-cover classes, or robots that saw a corridor blocked. Aggregation therefore needs to account for where and when each client observed, not only for how much data it holds. Replaying recorded routes and orbits can evaluate such designs for vehicles and satellites when their paths do not depend on learning, but not for UAVs or robots, whose paths often do.
\vspace{-6pt}

\section{Future Directions and Open Issues}

As FL extends to larger models, more autonomous clients, and networks spanning multiple service domains, mobility raises six open questions. The first three concern what mobile clients learn, and the other three concern how this learning is coordinated across the network, protected and rewarded across service domains, and evaluated under realistic mobility.
\vspace{-6pt}

\subsection{Federated Environment Modeling for Spatial Intelligence}

Spatial intelligence, which lets vehicles and robots navigate and plan, depends on models of the layout of an environment and its changes. FL can combine the observations of moving clients into such a model without sharing raw measurements, as in multi-robot coverage and large-scale 3D scene reconstruction~\cite{ref555,ref562}. At the scale of a city or road network, however, the model exceeds what any client can store or train, and each client needs only the region it passes through.

An open problem is how to maintain such a model when each client holds only part of it. The model can be partitioned by region and kept at the edge servers covering each region, so that clients download the parts along their routes and update those they observe. Mobility complicates this arrangement. A client may observe one region and upload from another, so its update must reach the server that holds the observed region. Observations near a boundary affect parts held by different servers, which must agree on how their regions join, and parts covering lightly traveled regions may become outdated without any indication.
\vspace{-6pt}

\subsection{Collaborative Adaptation of Evolving Multimodal Foundation Models}

Multimodal foundation models give devices with different sensors and tasks a common starting point. Each device adapts small components, such as adapters and task heads, on a shared pretrained base, and devices with related tasks exchange these components instead of full models, supported by modular federated training and federated low-rank adaptation~\cite{ref563,ref564,ref565}. These components are small enough to be exchanged over brief contacts.

Such exchange assumes that devices run the same version of the base model, because a component is tied to the base it was trained on and normally needs retraining with the original data to move to a new version. Large, frequently updated base models reach moving devices only where connectivity allows, so a fleet runs several versions at once, and in FL the components and their data are spread across devices that may no longer be reachable. An open problem is how to keep collaboration possible as the base model evolves, for example by porting components to the new version on the devices or edge servers that hold them, or by scheduling updates so that devices likely to meet move to a new version together.
\vspace{-6pt}

\subsection{Continual Learning for Embodied Intelligence with Policy-Driven Mobility}

Embodied agents such as service robots are expected to keep learning during deployment, and FL lets a fleet pool the experience its members gather in different environments, as in robot motion planning and manipulation, including VLA models~\cite{ref551,ref557,ref558,ref559,ref566}. Unlike vehicles and satellites, whose routes and orbits are largely set outside learning, a robot moves according to its policy. An FL update of that policy therefore also changes where the robot goes, what it observes, and when it can communicate.\looseness=-1

The shared policy thus determines much of the data the fleet will collect. Because every robot adopts the same update, a policy that favors certain routes or grasps leads all robots to collect more data of that kind and less of everything else. Later rounds then see fewer of the other situations, and the policy may forget the skills they require. The update can also move robots into or out of coverage. The challenge is to update a shared policy while preserving the diversity of experience on which federated training depends. The fleet could keep some variation in the policies its members run, within safety limits, and judge each update also by how it changes the situations the fleet will encounter.
\vspace{-6pt}

\subsection{Task-Oriented Coordination of Sensing, Computation, Communication, and Learning}

6G is expected to integrate sensing and AI into the network~\cite{ref010}, so mobile clients will share radio, computing, and energy resources among sensing, local training, and update delivery within each contact. Task-oriented coordination allocates these resources to improve learning performance rather than communication metrics alone, and existing studies jointly optimize sensing, computation, and communication for a given set of devices~\cite{ref567,ref568,ref569}.

An open problem is how to coordinate these resources across moving clients and the network. Sensing opportunities and remaining contact time follow client routes, which the network can increasingly predict and already uses to recommend devices for FL~\cite{ref012}. The network could then assign sensing tasks to clients that will pass through areas where the model performs poorly and remain connected long enough to deliver the resulting updates. Such assignment requires interfaces through which FL applications report where additional data are needed and network analytics functions return predicted mobility and resource availability~\cite{ref011}.
\vspace{-10pt}

\subsection{Privacy, Trust, and Incentives across Service Domains}

Mobile clients increasingly train with servers of different edge providers, mobile operators, or satellite operators. Each server observes only part of the participation of a client and does not know the privacy budget it has spent elsewhere, how reliably it has participated, or what it has contributed. Cellular roaming addresses a similar situation, in which the home operator vouches for a subscriber and settles charges with the visited operator, but FL has no established counterpart. Existing mechanisms protect aggregation as participants change~\cite{ref493,ref476} and reward reliable participation~\cite{ref403}, typically within a single domain. Pooled reputation records would help, but for mobile clients they also trace which servers each client has visited.

The difficulty is to combine what different domains observe about a client without a central authority and without revealing where it has been. A server that sees a client only briefly cannot tell whether a missed exchange reflects lost coverage or unreliable behavior, and penalizing such misses would deter participation in poorly covered areas, whose data are already underrepresented. One direction is to let clients carry verifiable records issued by the domains they visit and disclose to each new domain only what it needs, such as the remaining privacy budget, verified contributions, or earned credit.
\vspace{-6pt}

\subsection{Public Benchmarks and Testbeds for Mobile FL}

Most mobile FL methods are evaluated on public datasets whose samples carry no information about client location or link conditions, with nonstandard rules for assigning data, choosing mobility traces, and accepting updates. Existing FL benchmarks and mobility simulators model when clients are available or how they move and communicate~\cite{ref570,ref023,ref571}, but not the data that clients collect as they move. A reported gain may therefore reflect the evaluation setup rather than the method itself.

What is missing is a public benchmark in which the movement of each client determines both when it can upload and what data it collects. Measured traces rarely include task data or link measurements recorded along the same routes, so a benchmark could feed the same traces into wireless and sensor simulators and fix the rules for assigning data and accepting updates. Approaches that change where clients go or what they sense, such as federated robot policies and network-assigned sensing tasks, also require movement and observations generated in response to learning rather than replayed from fixed traces. Measurements from testbeds and field deployments~\cite{ref548,ref572} can then calibrate contact durations, link quality, and effective participation ratios.
\vspace{-6pt}

\section{Conclusion}

This survey examines FL in mobile networks from the perspective of client mobility. It analyzes how mobility affects client participation, data distributions, and privacy, organizes existing methods into a mobility-centered taxonomy, and reviews applications in vehicular networks, UAV systems, LEO satellite networks, and mobile robotics. Four main findings emerge. First, for mobile clients, selection does not guarantee contribution, because what the global model learns in each round depends on the updates that reach aggregation. Second, missed uploads cost more than slower training. When the same clients repeatedly miss aggregation, the global model underrepresents their data, and too few participants can break the conditions on which secure aggregation and distributed DP rely. Third, although these effects are linked, many existing methods address participation, data heterogeneity, or privacy in isolation and assume stable participation or stationary local data. Fourth, mobility can also benefit FL by broadening the data that reach aggregation and by carrying models between nodes that cannot communicate directly. Its net effect therefore depends on the movement pattern and system design, and conclusions drawn under one mobility model need not hold under another. These findings call for designing participation management, adaptation to data heterogeneity, and privacy preservation jointly, based on actual rather than planned participation, and for evaluations that report the mobility model and the effective participation ratio. The broader challenge is to extend FL to spatial and embodied intelligence, in which moving clients learn continuously and collaborate across service domains.

% \section*{Acknowledgments}
% This should be a simple paragraph before the References to thank those individuals and institutions who have supported your work on this article.

\bibliography{mybibfile.bib}

@techreport{ref010,
  author      = {{ITU-R}},
  title       = {Framework and overall objectives of the future development of {IMT} for 2030 and beyond},
  institution = {International Telecommunication Union},
  type        = {Recommendation},
  number      = {ITU-R M.2160-0},
  month       = nov,
  year        = {2023},
  url         = {https://www.itu.int/rec/R-REC-M.2160-0-202311-I/en}
}

@techreport{ref011,
  author      = {{3GPP}},
  title       = {Architecture enhancements for {5G System (5GS)} to support network data analytics services},
  institution = {3rd Generation Partnership Project (3GPP)},
  type        = {Technical Specification (TS)},
  number      = {23.288},
  year        = {2026},
  url         = {https://www.3gpp.org/ftp/Specs/archive/23_series/23.288/}
}

@techreport{ref012,
  author      = {{3GPP}},
  title       = {Procedures for the {5G System (5GS)}},
  institution = {3rd Generation Partnership Project (3GPP)},
  type        = {Technical Specification (TS)},
  number      = {23.502},
  year        = {2026},
  url         = {https://www.3gpp.org/ftp/Specs/archive/23_series/23.502/}
}

@techreport{ref013,
  author      = {{O-RAN Working Group 2}},
  title       = {{AI/ML} workflow description and requirements},
  institution = {O-RAN Alliance},
  type        = {Technical Report},
  number      = {O-RAN.WG2.AIML-v01.03},
  year        = {2021}
}

@techreport{ref014,
  author      = {{3GPP}},
  title       = {Study on enhancement for Data Collection for {NR} and {EN-DC}},
  institution = {3rd Generation Partnership Project (3GPP)},
  type        = {Technical Report (TR)},
  number      = {37.817},
  year        = {2022},
  url         = {https://www.3gpp.org/ftp/Specs/archive/37_series/37.817/}
}

@techreport{ref0141,
  author      = {{3GPP}},
  title       = {Study on Artificial Intelligence ({AI})/Machine Learning ({ML}) for {NR} Air Interface},
  institution = {3rd Generation Partnership Project (3GPP)},
  type        = {Technical Report (TR)},
  number      = {38.843},
  year        = {2023},
  url         = {https://www.3gpp.org/ftp/Specs/archive/38_series/38.843/}
}

@techreport{ref015,
  author      = {{3GPP}},
  title       = {{NR}; {NR} and {NG-RAN} overall description; {Stage-2}},
  institution = {3rd Generation Partnership Project (3GPP)},
  type        = {Technical Specification (TS)},
  number      = {38.300},
  year        = {2026},
  url         = {https://www.3gpp.org/ftp/Specs/archive/38_series/38.300/}
}

@article{ref016,
  author  = {Lim, Wei Yang Bryan and Luong, Nguyen Cong and Hoang, Dinh Thai and others},
  title   = {Federated learning in mobile edge networks: A comprehensive survey},
  journal = {IEEE Commun. Surveys Tuts.},
  volume  = {22}, 
  number = {3}, 
  pages = {2031--2063}, 
  year = {2020},
  doi = {10.1109/COMST.2020.2986024}
}

@article{ref017,
  author  = {Nguyen, Dinh C. and Ding, Ming and Pathirana, Pubudu N. and others},
  title   = {Federated learning for {Internet of Things}: A comprehensive survey},
  journal = {IEEE Commun. Surveys Tuts.},
  volume  = {23},
  number = {3}, 
  pages = {1622--1658}, 
  year = {2021}
}

@article{ref018,
  author  = {Matthiesen, Bho and Razmi, Nasrin and Leyva-Mayorga, Israel and others},
  title   = {Federated learning in satellite constellations},
  journal = {IEEE Netw.},
  volume  = {38}, 
  number = {2},
  pages = {232--239},
  year = {2024},
  doi = {10.1109/MNET.132.2200504}
}

@article{ref019,
  author  = {Tabassum, Hina and Salehi, Mohammad and Hossain, Ekram},
  title   = {Fundamentals of mobility-aware performance characterization of cellular networks: A tutorial},
  journal = {IEEE Commun. Surveys Tuts.},
  volume  = {21},
  number  = {3},
  pages   = {2288--2308},
  year    = {2019},
  doi     = {10.1109/COMST.2019.2907195}
}

@article{ref020,
  author  = {Bettstetter, Christian and Resta, Giovanni and Santi, Paolo},
  title   = {The node distribution of the random waypoint mobility model for wireless ad hoc networks},
  journal={IEEE Trans. Mob. Comput.},
  volume  = {2},
  number  = {3},
  pages   = {257--269},
  year    = {2003},
  doi     = {10.1109/TMC.2003.1233531}
}

@article{ref021,
  author  = {Fan, Xiaokun and Chen, Yali and Liu, Min and others},
  title   = {{UAV}-enabled federated learning in dynamic environments: Efficiency and security trade-off},
  journal={IEEE Trans. Veh. Technol.},
  volume  = {73},
  number  = {5},
  pages   = {6993--7006},
  year    = {2024},
  doi     = {10.1109/TVT.2023.3347912}
}

@article{ref022,
  author  = {H{\"a}rri, J{\'e}r{\^o}me and Filali, Fethi and Bonnet, Christian},
  title   = {Mobility models for vehicular ad hoc networks: A survey and taxonomy},
  journal = {IEEE Commun. Surveys Tuts.},
  volume  = {11},
  number  = {4},
  pages   = {19--41},
  year    = {2009}
}

@inproceedings{ref023,
  author    = {Lopez, Pablo Alvarez and Behrisch, Michael and Bieker-Walz, Laura and others},
  title     = {Microscopic traffic simulation using {SUMO}},
  booktitle = {Proc. IEEE Int. Conf. Intell. Transp. Syst. (ITSC)},
  pages     = {2575--2582},
  year      = {2018},
  doi       = {10.1109/ITSC.2018.8569938}
}

@article{ref024,
  author  = {Chen, Tan and Yan, Jintao and Sun, Yuxuan and others},
  title   = {Mobility accelerates learning: Convergence analysis on hierarchical federated learning in vehicular networks},
  journal={IEEE Trans. Veh. Technol.},
  volume  = {74},
  number  = {1},
  pages   = {1657--1673},
  year    = {2025},
  doi     = {10.1109/TVT.2024.3466299}
}

@article{ref02401,
  author  = {Jahani, Reza and Reza, Md Farhamdur and Jin, Richeng and others},
  title   = {Mobility-Assisted Decentralized Federated Learning: Convergence Analysis and a Data-Driven Approach},
  journal = {IEEE Trans. Cogn. Commun. Netw.},
  volume  = {12},
  pages   = {11856--11871},
  year    = {2026},
 doi={10.1109/TCCN.2026.3720485}
}

@article{ref02402,
  author  = {Kittikamron, Karnkitti and Manop, Natthanon and Suppakitpaisarn, Vorapong and others},
  title   = {Mobility-Aware Multi-Model Fully Decentralized Federated Learning Framework for Vehicular Edge Computing},
  journal = {IEEE Access},
  volume  = {14},
  pages   = {156281--156300},
  year    = {2026},
  doi     = {10.1109/ACCESS.2026.3741414}
}

@ARTICLE{ref401,
  author={Sangdeh, Pedram Kheirkhah and Li, Chengzhang and Pirayesh, Hossein and others},
  journal={IEEE Trans. Wirel. Commun.}, 
  title={{CF4FL}: A Communication Framework for Federated Learning in Transportation Systems}, 
  year={2023},
  volume={22},
  number={6},
  pages={3821--3836},
  doi={10.1109/TWC.2022.3221770}
  }

@ARTICLE{ref402,
  author={Cheng, Yi and Liu, Miao and Zhao, Haitao and others},
  journal={IEEE Trans. Veh. Technol.},
  title={A {MAB} Based Mobility-Aware Client Scheduling Scheme for Heterogeneous Federated Learning Within {IoV}},
  year={2026},
  volume={75},
  number={3},
  pages={4940--4953},
  doi={10.1109/TVT.2025.3611911}
}

@ARTICLE{ref403,
  author={Zhao, Haitao and Sui, Mengqi and Liu, Miao and others},
  journal={IEEE Trans. Mob. Comput.},
  title={An Incentive Assignment Scheme of {UAV} Clients for Federated Intelligent Inspection Based on Communication-Sensing-Computing Integration},
  year={2026},
  volume={25},
  number={6},
  pages={9137--9151},
  doi={10.1109/TMC.2026.3651590}
}

@ARTICLE{ref404,
  author={Saputra, Yuris Mulya and Hoang, Dinh Thai and Nguyen, Diep N. and others},
  journal={IEEE Trans. Mob. Comput.},
  title={Dynamic Federated Learning-Based Economic Framework for {Internet-of-Vehicles}},
  year={2023},
  volume={22},
  number={4},
  pages={2100--2115},
  doi={10.1109/TMC.2021.3122436}
}

@ARTICLE{ref405,
  author={Zhou, Xiaokang and Liang, Wei and She, Jinhua and others},
  journal={IEEE Trans. Veh. Technol.},
  title={Two-Layer Federated Learning With Heterogeneous Model Aggregation for {6G} Supported {Internet of Vehicles}},
  year={2021},
  volume={70},
  number={6},
  pages={5308--5317},
  doi={10.1109/TVT.2021.3077893}
}

@ARTICLE{ref406,
  author={Ma, Yanan and Hu, Senkang and Fang, Zhengru and others},
  journal={IEEE Trans. Mob. Comput.},
  title={{Sense4FL}: Vehicular Crowdsensing Enhanced Federated Learning for Object Detection in Autonomous Driving},
  year={2026},
  volume={25},
  number={8},
  pages={13004--13018},
  doi={10.1109/TMC.2026.3674333}
}

@ARTICLE{ref407,
  author={Chang, Xing and Obaidat, Mohammad S. and Xu, Chenbin and others},
  journal={IEEE Syst. J.},
  title={Dynamic Federated Learning With Differential Privacy for Complex Vehicular Crowdsensing Systems Under Mobility Consideration},
  year={2025},
  volume={19},
  number={3},
  pages={860--871},
  doi={10.1109/JSYST.2025.3580636}
}

@ARTICLE{ref408,
  author={Qiang, Xianke and Chang, Zheng and Min, Geyong},
  journal={IEEE Trans. Mob. Comput.}, 
  title={{AIGC}-Assisted Federated Learning for Vehicular Edge Intelligence: Vehicle Selection, Resource Allocation and Model Augmentation}, 
  year={2025},
  volume={24},
  number={11},
  pages={11896--11909},
  doi={10.1109/TMC.2025.3581983}}

@ARTICLE{ref409,
  author={Wang, Xiaobo and Wu, Qiong and Fan, Pingyi and others},
  journal={IEEE Syst. J.},
  title={Vehicle Selection for {C-V2X} Mode 4-Based Federated Edge Learning Systems},
  year={2024},
  volume={18},
  number={4},
  pages={1927--1938},
  doi={10.1109/JSYST.2024.3459926}
}

@ARTICLE{ref410,
  author={Cai, Xuelian and Zhao, Pincan and Liu, Sha and others},
  journal={IEEE Trans. Intell. Transp. Syst.},
  title={Enhancing Federated Learning in Connected and Autonomous Vehicles Through Cost Optimization and Advanced Model Selection},
  year={2025},
  volume={26},
  number={4},
  pages={5276--5289},
  doi={10.1109/TITS.2025.3546088}
}

@article{ref411,
  author={Wen, Jie and Cui, Zhihua and Zhang, Huihua and others},
  title={A Many-objective Joint Device Selection and Aggregation Scheme for Federated Learning in {IoV}},
  year={2024},
  doi={10.1145/3701035},
  note={early access},
  journal={ACM Trans. Sen. Netw.}
}

@ARTICLE{ref412,
  author={Liu, Tingting and Zhou, Haibo and Li, Jun and others},
  journal={IEEE Trans. Veh. Technol.},
  title={Uplink and Downlink Decoupled {5G/B5G} Vehicular Networks: A Federated Learning Assisted Client Selection Method},
  year={2023},
  volume={72},
  number={2},
  pages={2280--2292},
  doi={10.1109/TVT.2022.3207916}
}

@ARTICLE{ref413,
  author={Pervej, Md Ferdous and Jin, Richeng and Dai, Huaiyu},
  journal={IEEE J. Sel. Areas Commun.}, 
  title={Resource Constrained Vehicular Edge Federated Learning With Highly Mobile Connected Vehicles}, 
  year={2023},
  volume={41},
  number={6},
  pages={1825--1844},
  doi={10.1109/JSAC.2023.3273700}}

@ARTICLE{ref414,
  author={Zhang, Shuang and Gu, Songwen and Zhao, Hua and others},
  journal={IEEE Internet Things J.},
  title={Heterogeneous Vehicular Selection for Adaptive Federated Learning: A Cost-Optimized Approach},
  year={2025},
  volume={12},
  number={21},
  pages={45810--45824},
  doi={10.1109/JIOT.2025.3601816}
}

@ARTICLE{ref415,
  author={Chang, Xing and Obaidat, Mohammad S. and Ma, Jingxiao and others},
  journal={IEEE Trans. Veh. Technol.},
  title={Grid-Assisted Federated Learning in Vehicular Crowdsensing: A Mobility-Aware and Probabilistic Vehicle Selection Approach},
  year={2025},
  volume={74},
  number={7},
  pages={11264--11280},
  doi={10.1109/TVT.2025.3543906}
}

@ARTICLE{ref416,
  author={Su, Xiangqing and Huo, Yan and Li, Ruinian and others},
  journal={IEEE Trans. Intell. Transp. Syst.},
  title={Enhancing Federated Learning in {IoV}: Robust Client Selection and Bandwidth Allocation With Reservoir Computing},
  year={2026},
  volume={27},
  number={5},
  pages={5503--5516},
  doi={10.1109/TITS.2026.3655758}
}

@ARTICLE{ref417,
  author={Ballotta, Luca and Fabbro, Nicolò Dal and Perin, Giovanni and others},
  journal={IEEE Trans. Veh. Technol.},
  title={{VREM-FL}: Mobility-Aware Computation-Scheduling Co-Design for Vehicular Federated Learning},
  year={2025},
  volume={74},
  number={2},
  pages={3311--3326},
  doi={10.1109/TVT.2024.3479780}
}

@ARTICLE{ref418,
  author={Ma, Guifu and Hu, Manjiang and Wang, Xiaowei and others},
  journal={IEEE Trans. Intell. Transp. Syst.},
  title={Joint Partial Offloading and Resource Allocation for Vehicular Federated Learning Tasks},
  year={2024},
  volume={25},
  number={8},
  pages={8444--8459},
  doi={10.1109/TITS.2024.3393529}
}

@ARTICLE{ref421,
  author={Chen, Dongyu and Deng, Tao and Huang, He and others},
  journal={IEEE Trans. Mob. Comput.},
  title={Mobility-Aware Multi-Task Decentralized Federated Learning for Vehicular Networks: Modeling, Analysis, and Optimization},
  year={2026},
  volume={25},
  number={2},
  pages={2594--2610},
  doi={10.1109/TMC.2025.3607496}
}

@ARTICLE{ref422,
  author={Cai, Jianghui and Chen, Bujia and Zhang, Mian and others},
  journal={IEEE Internet Things J.},
  title={A Fairness-Aware Resource Management Model With Many-Objective Optimization in Uncertain Resource-Constrained {Internet of Vehicles}},
  year={2025},
  volume={12},
  number={14},
  pages={26718--26729},
  doi={10.1109/JIOT.2025.3563614}
}

@ARTICLE{ref425,
  author={Su, Xiangqing and Huo, Yan and Chen, Zihan and others},
  journal={IEEE Trans. Netw. Sci. Eng.},
  title={Maximizing Accuracy-Per-Cost in Vehicular Federated Learning via Active Inference and Two-Stage Resource Optimization},
  year={2026},
  volume={13},
  number={},
  pages={11399-11415},
  doi={10.1109/TNSE.2026.3725097}
}

@article{ref42501,
  author  = {Xiang, Tianao and Bi, Yuanguo and Cai, Lin and others},
   title={Mobility Resilient Vehicular Federated Learning: Enhancing Training Efficiency in Dynamic Environments}, 
  journal = {IEEE Trans. Mob. Comput.},
  year={2026},
  volume={25},
  number={2},
  pages={1984-2000},
  doi     = {10.1109/TMC.2025.3607138}
}

@article{ref42502,
  author  = {Zhao, Zichao and Zhang, Haixia and Liu, Wenjie and others},
  title={Mobility-Aware Vehicle Selection and Bandwidth Allocation for Federated Learning in Vehicular Networks: An {HPPO} Approach},
  journal = {IEEE Trans. Cogn. Commun. Netw.},
  year={2026},
  volume={12},
  number={},
  pages={9176-9187},
  doi     = {10.1109/TCCN.2026.3705829}
}

@article{ref42503,
  author  = {Lee, Wonseok and Jeon, Young and Nguyen, Ba Cao and others},
  title   = {Reinforcement Learning-Based Client Selection and Trajectory Optimization for Multi-{UAV} Federated Learning},
  journal = {IEEE Trans. Mob. Comput.},
  year={2026},
  volume={25},
  number={12},
  pages={24354-24368},
  doi = {10.1109/TMC.2026.3735015}
}

@ARTICLE{ref426,
  author={Taïk, Afaf and Mlika, Zoubeir and Cherkaoui, Soumaya},
  journal={IEEE Trans. Intell. Transp. Syst.},
  title={Clustered Vehicular Federated Learning: Process and Optimization},
  year={2022},
  volume={23},
  number={12},
  pages={25371--25383},
  doi={10.1109/TITS.2022.3149860}
}

@ARTICLE{ref427,
  author={HaghighiFard, M. Saeid and Coleri, Sinem},
  journal={IEEE Trans. Veh. Technol.},
  title={Hierarchical Federated Learning in Multi-Hop Cluster-Based {VANETs}},
  year={2025},
  volume={74},
  number={10},
  pages={15371--15385},
  doi={10.1109/TVT.2025.3569179}
}

@ARTICLE{ref428,
  author={Feng, Chenyuan and Yang, Howard H. and Hu, Deshun and others},
  journal={IEEE Trans. Wirel. Commun.},
  title={Mobility-Aware Cluster Federated Learning in Hierarchical Wireless Networks},
  year={2022},
  volume={21},
  number={10},
  pages={8441--8458},
  doi={10.1109/TWC.2022.3166386}
}

@ARTICLE{ref429,
  author={Zhang, Xinmin and Wang, Jie},
  journal={IEEE Trans. Veh. Technol.},
  title={{FedMG}: Vehicular Edge Federated Learning for Mobile Scenarios With Geo-Dispersed Data},
  year={2025},
  volume={74},
  number={1},
  pages={1520--1533},
  doi={10.1109/TVT.2024.3455333}
}

@ARTICLE{ref430,
  author={Wang, Siyang and Zhao, Haitao and Wen, Wanli and others},
  journal={IEEE Trans. Intell. Transp. Syst.},
  title={Contract Theory Based Incentive Mechanism for Clustered Vehicular Federated Learning},
  year={2024},
  volume={25},
  number={7},
  pages={8134--8147},
  doi={10.1109/TITS.2024.3376792}
}

@ARTICLE{ref431,
  author={Wen, Lihang and Qi, Weijing and Lin, Yufeng and others},
  journal={IEEE Commun. Lett.},
  title={A Dynamic Clustering-Based Hierarchical Federated Learning Scheme in {Internet of Vehicles}},
  year={2024},
  volume={28},
  number={12},
  pages={2935--2939},
  doi={10.1109/LCOMM.2024.3481674}
}

@ARTICLE{ref43101,
  author={Razmi, Nasrin and Matthiesen, Bho and Dekorsy, Armin and others},
  journal={IEEE Trans. Commun.},
  title={On-Board Federated Learning for Satellite Clusters With Inter-Satellite Links},
  year={2024},
  volume={72},
  number={6},
   pages={3408-3424},
  doi={10.1109/TCOMM.2024.3356429}
}

@ARTICLE{ref432,
  author={Bian, Jieming and Xu, Jie},
  journal={IEEE Trans. Veh. Technol.},
  title={Accelerating Asynchronous Federated Learning Convergence via Opportunistic Mobile Relaying},
  year={2024},
  volume={73},
  number={7},
  pages={10668--10680},
  doi={10.1109/TVT.2024.3384061}
}

@ARTICLE{ref43201,
  author={Kim, Chang Kyung and Kim, Kyungsoo and Jeong, Junho and others},
  journal={IEEE Trans. Intell. Transp. Syst.},
  title={{V2V} Communication-Assisted Federated Learning in Vehicular Networks},
  year={2026},
  volume={27},
  number={5},
  pages={5700--5712},
  doi={10.1109/TITS.2026.3653215}
}

@ARTICLE{ref433,
  author={Xu, Wenchao and Wang, Haozhao and Lu, Zhaoyi and others},
  journal={IEEE Trans. Mob. Comput.},
  title={Mobile Collaborative Learning Over Opportunistic {Internet of Vehicles}},
  year={2024},
  volume={23},
  number={4},
  pages={3187--3199},
  doi={10.1109/TMC.2023.3273425}
}

@ARTICLE{ref434,
  author={Zhagypar, Ruslan and Kouzayha, Nour and ElSawy, Hesham and others},
  journal={IEEE Trans. Mach. Learn. Commun. Netw.},
  title={{UAV}-Assisted Unbiased Hierarchical Federated Learning: Performance and Convergence Analysis},
  year={2025},
  volume={3},
  number={},
  pages={420--447},
  doi={10.1109/TMLCN.2025.3546181}
}

@ARTICLE{ref435,
  author={Chen, Kui and Zhang, Jing and Xiao, Yong and others},
  journal={IEEE Trans. Mob. Comput.},
  title={Completion Time Minimization for {UAV}-Assisted Semi-Decentralized Hybrid Federated Learning},
  year={2026},
  volume={25},
  number={5},
  pages={6048--6067},
  doi={10.1109/TMC.2025.3634664}
}

@ARTICLE{ref43501,
  author={Jin, Zilong and Yang, Chun and Ye, Yinghui and others},
  journal={IEEE Trans. Veh. Technol.},
  title={Mobility-Aware Semi-Asynchronous Federated Learning for Vehicular Networks},
  year={2026},
  volume={75},
  number={2},
  pages={2001--2012},
  doi={10.1109/TVT.2025.3603978}
}

@ARTICLE{ref43502,
  author={Jiang, Yalan and Song, Bin and Qi, J. and others},
  journal={IEEE Trans. Mob. Comput.},
  title={{CSAFL}: Communication-Efficient and Staleness-Aware Asynchronous Federated Learning for {LEO} Satellite Networks},
  year={2026},
  volume={25},
  number={10},
  pages={15994--16006},
  doi={10.1109/TMC.2026.3683745}
}

@ARTICLE{ref43503,
  author={Singh, Amardip Kumar and Nguyen, Kim Khoa},
  journal={IEEE Trans. Mach. Learn. Commun. Netw.},
  title={User Handover Aware Hierarchical Federated Learning for Open {RAN}-Based Next-Generation Mobile Networks},
  year={2025},
  volume={3},
  number={},
  pages={848--863},
  doi={10.1109/TMLCN.2025.3587205}
}

@ARTICLE{ref43601,
  author={Zhang, Cui and Zhang, Wenjun and Wu, Qiong and others},
  journal={IEEE Internet Things J.},
  title={Distributed Deep Reinforcement Learning-Based Gradient Quantization for Federated Learning Enabled Vehicle Edge Computing},
  year={2025},
  volume={12},
  number={5},
  pages={4899--4913},
  doi={10.1109/JIOT.2024.3447036}
}

@ARTICLE{ref442,
  author={Yan, Jintao and Chen, Tan and Sun, Yuxuan and others},
  journal={IEEE Trans. Mob. Comput.},
  title={Mobility-Aware Asynchronous Federated Learning With Dynamic Sparsification}, 
  year={2026},
  volume={25},
  number={11},
  pages={19508-19522},
  doi={10.1109/TMC.2026.3709197}
}

@ARTICLE{ref44401,
  author={Li, Huaicheng and Zhao, Junhui and Quan, Haoyu and others},
  journal={IEEE Trans. Veh. Technol.},
  title={{Fed-DLoRA}: Efficient Wireless Federated Learning With Dynamic Low-Rank Adaptation},
  year={2026},
  volume={75},
  number={9},
  pages={20323--20334},
  doi={10.1109/TVT.2026.3688509}
}

@ARTICLE{ref44501,
  author={Chang, Xing and Obaidat, Mohammad S. and Ma, Jingxiao and others},
  journal={IEEE Trans. Sustain. Comput.},
  title={Efficient Federated Learning via Adaptive Model Pruning for {Internet of Vehicles} With a Constrained Latency},
  year={2025},
  volume={10},
  number={2},
  pages={300--316},
  doi={10.1109/TSUSC.2024.3441658}
}

@ARTICLE{ref447,
  author={Tu, Haoyu and Wu, Wen and Chen, Lin and others},
  journal={IEEE Trans. Mob. Comput.},
  title={{FL} in Motion: Accelerating {FL} via Mobility-Aware Vehicle Selection and Sparse Training},
  year={2026},
  volume={25},
  number={7},
  pages={9801--9815},
  doi={10.1109/TMC.2026.3654937}
}

@ARTICLE{ref44801,
  author={Liu, Shengli and Yu, Guanding and Yin, Rui and others},
  journal={IEEE Trans. Veh. Technol.},
  title={Communication and Computation Efficient Federated Learning for {Internet of Vehicles} With a Constrained Latency},
  year={2024},
  volume={73},
  number={1},
  pages={1038--1052},
  doi={10.1109/TVT.2023.3309088}
}

@inproceedings{ref451,
  author={Li, Tian and Sahu, Anit Kumar and Zaheer, Manzil and others},
  title={Federated optimization in heterogeneous networks},
  booktitle={Proc. Mach. Learn. Syst. (MLSys)},
  pages={429--450},
  year={2020}
}

@inproceedings{ref452,
  author={Acar, Durmus Alp Emre and Zhao, Yue and Matas Navarro, Ramon and others},
  title={Federated learning based on dynamic regularization},
  booktitle={Proc. Int. Conf. Learn. Represent. (ICLR)},
  pages={1--36},
  year={2021}
}

@ARTICLE{ref45201,
  author={Zeng, Tengchan and Semiari, Omid and Chen, Mingzhe and others},
  journal={IEEE Trans. Wirel. Commun.},
  title={Federated Learning on the Road Autonomous Controller Design for Connected and Autonomous Vehicles},
  year={2022},
  volume={21},
  number={12},
  pages={10407--10423},
  doi={10.1109/TWC.2022.3183996}
}

@inproceedings{ref453,
  author={Karimireddy, Sai Praneeth and Kale, Satyen and Mohri, Mehryar and others},
  title={{SCAFFOLD}: Stochastic controlled averaging for federated learning},
  booktitle={Proc. 37th Int. Conf. Mach. Learn. (ICML)},
  pages={5132--5143},
  year={2020}
}

@inproceedings{ref454,
  author={Sun, Yan and Shen, Li and Huang, Tiansheng and others},
  title={{FedSpeed}: Larger Local Interval, Less Communication Round, and Higher Generalization Accuracy},
  booktitle={Proc. Int. Conf. Learn. Represent. (ICLR)},
  pages={1--32},
  year={2023}
}

@inproceedings{ref455,
  author={Li, Qinbin and He, Bingsheng and Song, Dawn},
  title={Model-contrastive federated learning},
  booktitle={Proc. IEEE/CVF Conf. Comput. Vis. Pattern Recognit. (CVPR)},
  pages={10708--10717},
  year={2021}
}

@inproceedings{ref456,
  author={Chen, Hongyao and Xu, Tianyang and Wu, Xiaojun and others},
  title={Hybrid batch normalisation: Resolving the dilemma of batch normalisation in federated learning},
  booktitle={Proc. 42nd Int. Conf. Mach. Learn. (ICML)},
  pages={9500--9515},
  year={2025}
}

@inproceedings{ref458,
  title={Communication-efficient learning of deep networks from decentralized data},
  author={McMahan, H. Brendan and Moore, Eider and Ramage, Daniel and others},
  booktitle={Proc. Int. Conf. Artif. Intell. Statist. (AISTATS)},
  pages={1273--1282},
  year={2017}
}

@ARTICLE{ref459,
  author={Wu, Hongda and Wang, Ping},
  journal={IEEE Trans. Cogn. Commun. Netw.},
  title={Fast-Convergent Federated Learning With Adaptive Weighting},
  year={2021},
  volume={7},
  number={4},
  pages={1078--1088},
  doi={10.1109/TCCN.2021.3084406}
}

@ARTICLE{ref460,
  author={Chang, Xing and Obaidat, Mohammad S. and Xue, Xiaoping and others},
  journal={IEEE Trans. Veh. Technol.},
  title={{GPAFed}: Gradient Projection-Guided Adaptive Aggregation Strategy for Federated Learning Under non-{IID} Data},
  year={2026},
  volume={75},
  number={2},
  pages={3312--3317},
  doi={10.1109/TVT.2025.3597870}
}

@ARTICLE{ref461,
  author={Guo, Jingjing and Li, Jiaxing and Liu, Zhiquan and others},
  journal={IEEE Trans. Mob. Comput.},
  title={{LCEFL}: A Lightweight Contribution Evaluation Approach for Federated Learning},
  year={2025},
  volume={24},
  number={7},
  pages={6643--6657},
  doi={10.1109/TMC.2025.3545140}
}

@inproceedings{ref462,
  author={Ye, Rui and Xu, Mingkai and Wang, Jianyu and others},
  title={{FedDisco}: Federated learning with discrepancy-aware collaboration},
  booktitle={Proc. 40th Int. Conf. Mach. Learn. (ICML)},
  pages={39879--39902},
  year={2023}
}

@ARTICLE{ref46201,
  author={Kou, Wei-Bin and Lin, Qingfeng and Tang, Ming and others},
  journal={IEEE Trans. Intell. Transp. Syst.},
  title={Fast-Convergent and Communication-Alleviated Heterogeneous Hierarchical Federated Learning in Autonomous Driving},
  year={2025},
  volume={26},
  number={7},
  pages={10496--10511},
  doi={10.1109/TITS.2025.3543235}
}

@inproceedings{ref463,
  author={Li, Zexi and Lin, Tao and Shang, Xinyi and others},
  title={Revisiting weighted aggregation in federated learning with neural networks},
  booktitle={Proc. 40th Int. Conf. Mach. Learn. (ICML)},
  pages={19767--19788},
  year={2023}
}

@ARTICLE{ref464,
  author={Huang, Xiaoge and Li, Wenjing and Liang, Chengchao and others},
  journal={IEEE Trans. Veh. Technol.},
  title={Environment-Aware Personalized Heterogeneous Federated Distillation for Dual-Layer Blockchain-Enabled {Internet of Vehicles}},
  year={2025}, 
  volume={74}, 
  number={12}, 
  pages={19552--19567},
  doi={10.1109/TVT.2025.3586538}
}

@ARTICLE{ref465,
  author={Kou, Wei-Bin and Lin, Qingfeng and Tang, Ming and others},
  journal={IEEE Trans. Intell. Transp. Syst.},
  title={{pFedLVM}: A Large Vision Model ({LVM})-Driven and Latent Feature-Based Personalized Federated Learning Framework in Autonomous Driving},
  year={2025}, 
  volume={26}, 
  number={10}, 
  pages={15915--15931},
  doi={10.1109/TITS.2025.3581939}
}

@inproceedings{ref466,
  author={Tan, Yue and Long, Guodong and Liu, Lu and others},
  title={{FedProto}: Federated prototype learning across heterogeneous clients},
  booktitle={Proc. AAAI Conf. Artif. Intell. (AAAI)},
  volume={36},
  number={8},
  pages={8432--8440},
  year={2022},
  doi={10.1609/aaai.v36i8.20819}
}

@ARTICLE{ref467,
  author={Ghosh, Avishek and Chung, Jichan and Yin, Dong and others},
  journal={IEEE Trans. Inf. Theory},
  title={An Efficient Framework for Clustered Federated Learning},
  year={2022},
  volume={68},
  number={12},
  pages={8076--8091},
  doi={10.1109/TIT.2022.3192506}
}

@ARTICLE{ref468,
  author={Wu, Peng and Imbiriba, Tales and Closas, Pau},
  journal={IEEE Trans. Pattern Anal. Mach. Intell.},
  title={A {Bayesian} Framework for Clustered Federated Learning},
  year={2026},
  volume={48},
  number={3},
  pages={3471--3481},
  doi={10.1109/TPAMI.2025.3637562}
}

@inproceedings{ref469,
  title={{FIELDING}: Clustered Federated Learning with Data Drift},
  author={Li, Minghao and Avdiukhin, Dmitrii and Shahout, Rana and others},
  booktitle={Proc. Int. Conf. Artif. Intell. Statist. (AISTATS)},
  pages={1--24},
  year={2026}
}

@ARTICLE{ref470,
  author={Guo, Shiqian and Liu, Jianqing and Lorenzo, Beatriz},
  journal={IEEE Trans. Wirel. Commun.},
  title={Personalized Federated Learning by Energy-Efficient {UAV} Communications},
  year={2026},
  volume={25},
  number={},
  pages={22832--22846},
  doi={10.1109/TWC.2026.3729355}
}

@ARTICLE{ref471,
  author={Yu, Xinhui and Tashakori, Arvin and Zou, Liang and others},
  journal={IEEE Trans. Artif. Intell.},
  title={{pFedBL}: Federated {Bayesian} Learning With Personalized Prior},
  year={2026},
  volume={7},
  number={1},
  pages={455--470},
  doi={10.1109/TAI.2025.3576201}
}

@inproceedings{ref472,
  author={Pan, Yibo and Liu, Boyi and Zhou, Zimu and others},
  title={{HiMAC}: Hierarchical Federated Learning with Mobility-Aware Collaboration},
  booktitle={Proc. 35th ACM Int. Conf. Inf. Knowl. Manag. (CIKM)},
  pages={3850--3860},
  year={2026},
  doi={10.1145/3799682.3840653}
}

@ARTICLE{ref473,
  author={Chen, Yiming and Wu, Celimuge and Zhong, Lei and others},
  journal={IEEE Trans. Comput. Soc. Syst.},
  title={A Hierarchical Federated Continual Learning Framework for Dynamic and Heterogeneous {IoV}},
  year={2026},
  volume={},
  number={},
  pages={1--13},
  note={early access},
  doi={10.1109/TCSS.2025.3649065}
}

@ARTICLE{ref474,
  author={Wang, Qian and Li, Qun and Li, Xue and others},
  journal={IEEE Trans. Image Process.},
  title={Image Style Transfer-Empowered Federated Domain Generalization},
  year={2026},
  volume={35},
  number={},
  pages={8691--8705},
  doi={10.1109/TIP.2026.3720516}
}

@inproceedings{ref47401,
  author={Lian, Tao and G{\'o}mez, Jose L. and L{\'o}pez, Antonio M.},
  title={{FedS2R}: One-Shot Federated Domain Generalization for Synthetic-to-Real Semantic Segmentation in Autonomous Driving},
  booktitle={Proc. IEEE Intell. Veh. Symp. (IV)},
  year={2026},
  pages={1061--1068}
}

@ARTICLE{ref475,
  author={Ma, Mingchen and Obaidat, Mohammad S. and Ma, Jingxiao and others},
  journal={IEEE Trans. Veh. Technol.},
  title={{DRGM}: Dynamic Rotation Group Masking for Low-Interaction Secure Aggregation in {Internet-of-Vehicles} Federated Learning},
  year={2026},
  volume={75},
  number={9},
  pages={21459--21473},
  doi={10.1109/TVT.2026.3691206}
}

@inproceedings{ref476,
  author={Liu, Yizhong and Jia, Zixiao and Chen, Xiao and others},
  title={Aion: Robust and Efficient Multi-Round Single-Mask Secure Aggregation Against Malicious Participants},
  booktitle={Proc. 34th USENIX Security Symp. (USENIX Security)},
  year={2025},
  pages={3025--3044},
  month=aug
}

@ARTICLE{ref478,
  author={Zhang, Jiao and Li, Xiong and Vijayakumar, Pandi and others},
  journal={IEEE Trans. Consum. Electron.},
  title={Graph Sparsification-Based Secure Federated Learning for Consumer-Driven {Internet of Things}},
  year={2024},
  volume={70},
  number={3},
  pages={5188--5200}
}

@ARTICLE{ref479,
  author={Guo, Cheng and Li, Ling and Liu, Ximeng and others},
  journal={IEEE Trans. Dependable Secure Comput.},
  title={{SAMK}: Secure Aggregation for Federated Learning Under Multiple Keys With Low Communication Rounds},
  year={2025},
  volume={22},
  number={6},
  pages={7923--7937},
  doi={10.1109/TDSC.2025.3602908}
}

@ARTICLE{ref480,
  author={Wang, Xiaodi and Dong, Yunwei and Meng, Weizhi and others},
  journal={IEEE Trans. Netw. Service Manag.},
  title={Dropout-Tolerant Privacy-Preserving Aggregation for Federated Mobile Crowdsensing}, 
  year={2026},
  volume={23},
  pages={7766-7781},
  doi={10.1109/TNSM.2026.3732465}
}

@ARTICLE{ref481,
  author={Zhao, Yulin and Wan, Zhiguo and Guan, Zhangshuang and others},
  journal={IEEE Trans. Dependable Secure Comput.},
  title={{ClusterGuard}: Secure Clustered Aggregation for Federated Learning With Robustness},
  year={2026},
  volume={23},
  number={3},
  pages={7043--7058},
  doi={10.1109/TDSC.2026.3671267}
}

@ARTICLE{ref484,
  author={Wang, Wenming and Zhang, Shumin and Khan, Zahid and others},
  journal={IEEE Trans. Intell. Transp. Syst.},
  title={A Privacy-Preserving Authentication Scheme for Federated Learning in Drone-Assisted Vehicular Networks},
  year={2026},
  pages={1--15},
  note={early access},
  doi={10.1109/TITS.2025.3622669}
}

@inproceedings{ref485,
  author={Lu, Zhi and Cui, Yongquan and Lu, Songfeng},
  title={{WhiteCloak}: How to Hold Anonymous Malicious Clients Accountable in Secure Aggregation?},
  booktitle={Proc. Netw. Distrib. Syst. Secur. Symp. (NDSS)},
  year={2026},
  pages={1--18}
}

@ARTICLE{ref486,
  author={Wei, Kang and Li, Jun and Ding, Ming and others},
  journal={IEEE Trans. Inf. Forensic Secur.},
  title={Federated Learning With Differential Privacy: Algorithms and Performance Analysis},
  year={2020},
  volume={15},
  number={},
  pages={3454--3469},
  doi={10.1109/TIFS.2020.2988575}
}

@ARTICLE{ref487,
  author={Zhao, Yang and Zhao, Jun and Yang, Mengmeng and others},
  journal={IEEE Internet Things J.},
  title={Local Differential Privacy-Based Federated Learning for {Internet of Things}},
  year={2021},
  volume={8},
  number={11},
  pages={8836--8853},
  doi={10.1109/JIOT.2020.3037194}
}

@ARTICLE{ref488,
  author={Yue, Gaofeng and Yan, Li and Kang, Liuwang and others},
  journal={IEEE Trans. Mob. Comput.},
  title={{AdapLDP-FL}: An Adaptive Local Differential Privacy for Federated Learning},
  year={2025},
  volume={24},
  number={6},
  pages={5569--5583},
  doi={10.1109/TMC.2025.3533090}
}

@ARTICLE{ref489,
  author={Wang, Shuo and Gai, Keke and Yu, Jing and others},
  journal={IEEE Trans. Dependable Secure Comput.},
  title={{RAFLS}: {RDP}-Based Adaptive Federated Learning With Shuffle Model},
  year={2025},
  volume={22},
  number={2},
  pages={1181--1194},
  doi={10.1109/TDSC.2024.3429503}
}

@inproceedings{ref492,
  author={Reshef, Roie and Levy, Kfir Yehuda},
  title={Privacy-preserving federated convex optimization: Balancing partial-participation and efficiency via noise cancellation},
  year={2025},
  booktitle={Proc. 42nd Int. Conf. Mach. Learn. (ICML)},
  pages={51503--51530},
  location={Vancouver, Canada}
}

@inproceedings{ref493,
  author={Bienstock, Alexander and Kumar, Ujjwal and Polychroniadou, Antigoni},
  title={{DMM}: Distributed Matrix Mechanism for Differentially-Private Federated Learning Based on Constant-Overhead Linear Secret Resharing},
  year={2025},
  booktitle={Proc. 42nd Int. Conf. Mach. Learn. (ICML)},
  pages={4360--4383},
  location={Vancouver, Canada}
}

@inproceedings{ref494,
  author={Gu, Xiaolan and Li, Ming and Xiong, Li},
  title={{DP-BREM}: Differentially-Private and {Byzantine}-Robust Federated Learning with Client Momentum},
  booktitle={Proc. 34th USENIX Security Symp. (USENIX Security)},
  year={2025},
  pages={3065--3082},
  month=aug
}

@ARTICLE{ref496,
  author={Xu, Shuangqing and Hua, Zhongyun and Zheng, Yifeng},
  journal={IEEE Trans. Dependable Secure Comput.},
  title={Federated Learning in the Shuffle Model of Differential Privacy: A Communication-Efficient and Maliciously Secure Realization},
  year={2026},
  volume={23},
  number={3},
  pages={6311--6329},
  doi={10.1109/TDSC.2026.3663543}
}

@ARTICLE{ref497,
  author={Sun, Kangkang and Xu, Hansong and Hua, Kun and others},
  journal={IEEE Internet Things J.},
  title={Joint Top-{K} Sparsification and Shuffle Model for Communication-Privacy-Accuracy Tradeoffs in Federated-Learning-Based {IoV}},
  year={2024},
  volume={11},
  number={11},
  pages={19721--19735},
  doi={10.1109/JIOT.2024.3370991}
}

@ARTICLE{ref49905,
  author={Wu, Changti and Wang, Lulu and Zhang, Lei},
  journal={IEEE Trans. Dependable Secure Comput.},
  title={Verifiable Private Federated Learning Achieving Low-Communication With {CUR} Decomposition},
  year={2026},
  volume={23},
  number={3},
  pages={5106--5122},
  doi={10.1109/TDSC.2026.3653026}
}

@inproceedings{ref49906,
  author={Pu, Lang and Gu, Jingjing and Lin, Chao and others},
  title={Janus: Dual-Server Multi-Round Secure Aggregation with Verifiability for Federated Learning},
  year={2025},
  booktitle={Proc. 42nd Int. Conf. Mach. Learn. (ICML)},
  pages={49927--49945},
  location={Vancouver, Canada}
}

@InProceedings{ref49907,
  author={Bell-Clark, James and Gasc{\'o}n, Adri{\`a} and Li, Baiyu and others},
  title={Willow: Secure Aggregation with One-Shot Clients},
  year={2025},
  booktitle={Proc. Adv. Cryptol. (CRYPTO 2025)},
  pages={285--318}
}

@inproceedings{ref49908,
  author={Zhang, Yiwei and Behnia, Rouzbeh and Karim, Imtiaz and others},
  title={Standing Firm in {5G}: A Single-Round, Dropout-Resilient Secure Aggregation for Federated Learning},
  year={2025},
  booktitle={Proc. ACM Conf. Secur. Privacy Wirel. Mobile Netw. (WiSec)},
  pages={280--285},
  location={Arlington, VA, USA}
}

@inproceedings{ref49910,
  author={Xu, Shuangqing and Zheng, Yifeng and Hua, Zhongyun},
  title={Harnessing Sparsification in Federated Learning: A Secure, Efficient, and Differentially Private Realization},
  year={2025},
  doi={10.1145/3719027.3765044},
  booktitle={Proc. ACM SIGSAC Conf. Comput. Commun. Secur. (CCS)},
  pages={2354--2368},
  location={Taipei, Taiwan}
}

@inproceedings{ref499111,
  author={Franzese, Olive and Fang, Congyu and Garg, Radhika and others},
  title={Secure Noise Sampling for Differentially Private Collaborative Learning},
  year={2025},
  doi={10.1145/3719027.3744834},
  booktitle={Proc. ACM SIGSAC Conf. Comput. Commun. Secur. (CCS)},
  pages={4649--4663},
  location={Taipei, Taiwan}
}

@INPROCEEDINGS{ref500,
  author={Mironov, Ilya},
  booktitle={Proc. IEEE 30th Comput. Secur. Found. Symp. (CSF)},
  title={Rényi Differential Privacy},
  year={2017},
  volume={},
  number={},
  pages={263--275},
  doi={10.1109/CSF.2017.11}
}

@ARTICLE{ref501,
  author={Shi, Yifan and Wei, Kang and Shen, Li and others},
  journal={IEEE Trans. Pattern Anal. Mach. Intell.},
  title={Toward the Flatter Landscape and Better Generalization in Federated Learning Under Client-Level Differential Privacy},
  year={2025},
  volume={47},
  number={12},
  pages={11632--11643},
  doi={10.1109/TPAMI.2025.3597922}
}

@inproceedings{ref502, 
 author={Andrew, Galen and Thakkar, Om and McMahan, H. Brendan and others}, 
 title={Differentially Private Learning with Adaptive Clipping}, 
 year={2021}, 
 booktitle={Proc. Adv. Neural Inf. Process. Syst. (NeurIPS)}, 
 pages={17455--17466} 
 }

@inproceedings{ref503,
  author={Kianidehkordi, Shahrzad and Kulkarni, Nupur and Dziedzic, Adam and others},
  title={Differentially Private Federated Learning with Time-Adaptive Privacy Spending},
  year={2025},
  booktitle={Proc. Int. Conf. Learn. Represent. (ICLR)},
  pages={85421--85445}
}

@ARTICLE{ref504,
  author={Mao, Jiayu and Yin, Tongxin and Yener, Aylin and others},
  journal={IEEE Open J. Veh. Technol.},
  title={Providing Differential Privacy for Federated Learning Over Wireless: A Cross-Layer Framework},
  year={2026},
  volume={7},
  number={},
  pages={1049--1065},
  doi={10.1109/OJVT.2026.3672638}
}

@INPROCEEDINGS{ref505,
  author={Hong, Shu and Lin, Xiaojun and Duan, Lingjie},
  booktitle={Proc. IEEE Conf. Comput. Commun. (INFOCOM)},
  title={Lightweight Federated Learning with Differential Privacy and Straggler Resilience},
  year={2025},
  volume={},
  number={},
  pages={1--10},
  doi={10.1109/INFOCOM55648.2025.11044562}
}

@inproceedings{ref506,
  author={Dong, Andy and Chen, Wei-Ning and Ozgur, Ayfer},
  title={Leveraging Randomness in Model and Data Partitioning for Privacy Amplification},
  booktitle={Proc. Int. Conf. Mach. Learn. (ICML)},
  year={2025},
  pages={13938--13962}
}

@ARTICLE{ref507,
  author={Jin, Xiating and Bu, Jiajun and Yu, Zhi and others},
  journal={IEEE Trans. Multimedia},
  title={Federated Hallucination Translation and Source-Free Regularization Adaptation in Decentralized Domain Adaptation for Foggy Scene Understanding},
  year={2025},
  volume={27},
  number={},
  pages={1601--1616},
  doi={10.1109/TMM.2024.3521711}
}

@inproceedings{ref508,
  author={Zheng, Tianyue and Li, Ang and Chen, Zhe and others},
  title={{AutoFed}: Heterogeneity-Aware Federated Multimodal Learning for Robust Autonomous Driving},
  year={2023},
  doi={10.1145/3570361.3592517},
  booktitle={Proc. Int. Conf. Mobile Comput. Netw. (MobiCom)},
  numpages={15}
}

@ARTICLE{ref509,
  author={Song, Rui and Xu, Runsheng and Festag, Andreas and others},
  journal={IEEE Trans. Intell. Veh.},
  title={{FedBEVT}: Federated Learning Bird's Eye View Perception Transformer in Road Traffic Systems},
  year={2024},
  volume={9},
  number={1},
  pages={958--969},
  doi={10.1109/TIV.2023.3310674}
}

@ARTICLE{ref510,
  author={Fang, Shaoheng and Ye, Rui and Wang, Wenhao and others},
  journal={IEEE Trans. Intell. Transp. Syst.},
  title={{FedRSU}: Federated Learning for Scene Flow Estimation on Roadside Units},
  year={2024},
  volume={25},
  number={11},
  pages={18321--18337},
  doi={10.1109/TITS.2024.3442861}
}

@ARTICLE{ref511,
  author={Gkillas, Alexandros and Lalos, Aris S. and Markakis, Evangelos K. and others},
  journal={IEEE Trans. Intell. Veh.},
  title={A Federated Deep Unrolling Method for {Lidar} Super-Resolution: Benefits in {SLAM}},
  year={2024},
  volume={9},
  number={1},
  pages={199--215},
  doi={10.1109/TIV.2023.3331533}
}

@inproceedings{ref512,
  author={Lee, Ganghyeon and Lee, Inha and Lee, Junhee and others},
  title={{FeDepth}: Federated Learning for Depth Estimation Under Robot Heterogeneity},
  year={2026},
  doi={10.1007/978-3-032-37574-2_17},
  booktitle={Proc. Eur. Conf. Comput. Vis. (ECCV)},
  pages={306--323}
}

@INPROCEEDINGS{ref513,
  author={Yun, Junhyeog and Hong, Minui and Kim, Gunhee},
  booktitle={Proc. IEEE/CVF Int. Conf. Comput. Vis. (ICCV)},
  title={{FedMeNF}: Privacy-Preserving Federated Meta-Learning for Neural Fields},
  year={2025},
  volume={},
  number={},
  pages={2161--2171},
  doi={10.1109/ICCV51701.2025.00209}
}

@ARTICLE{ref514,
  author={Gao, Yuanyuan and Dai, Yalun and Li, Hao and others},
  journal={Int. J. Comput. Vis.},
  title={{CoSurfGS}: {3D} Surface {Gaussian} Splatting with Collaborative Distributed Learning for Large-Scale Scene Reconstruction},
  year={2026},
  volume={134},
  number={5},
  numpages={195},
  doi={10.1007/s11263-025-02627-9}
}

@ARTICLE{ref515,
  author={Szabó, Marcell and Toka, László},
  journal={IEEE Trans. Intell. Transp. Syst.},
  title={Blockchain-Assisted Reliable Federated Learning in {5G}-Powered Vehicular Systems},
  year={2026},
  volume={27},
  number={9},
  pages={10642--10652},
  doi={10.1109/TITS.2026.3707656}
}

@ARTICLE{ref517,
  author={Yuan, Xiaoming and Luo, Zhenyu and Zhang, Ning and others},
  journal={IEEE Trans. Intell. Transp. Syst.},
  title={Federated Transfer Learning for Privacy-Preserved Cross-City Traffic Flow Prediction},
  year={2025},
  volume={26},
  number={4},
  pages={4418--4431},
  doi={10.1109/TITS.2025.3545445}
}

@ARTICLE{ref521,
  author={Tang, Lun and Dai, Jun and Cheng, Zhangchao and others},
  journal={IEEE Trans. Intell. Transp. Syst.},
  title={A Digital Twins-Assisted Multi-Autonomous Vehicle Distributed Collaborative Path Planning Algorithm With Fidelity Guarantee},
  year={2024},
  volume={25},
  number={12},
  pages={19904--19916},
  doi={10.1109/TITS.2024.3454633}
}

@ARTICLE{ref522,
  author={Lu, Sikai and Cai, Yingfeng and Wang, Hai and others},
  journal={IEEE Trans. Intell. Transp. Syst.},
  title={Scenario-Driven Federated Reinforcement Learning Autonomous Driving System With High Generalizability},
  year={2026},
  volume={27},
  number={3},
  pages={3476--3492},
  doi={10.1109/TITS.2025.3639265}
}

@ARTICLE{ref523,
  author={Lu, Sikai and Wang, Hai and Chen, Long and others},
  journal={IEEE Trans. Intell. Transp. Syst.},
  title={A Multi-Agent Federated Reinforcement Learning-Based Cooperative Vehicle-Infrastructure Control Approach Framework for Roundabouts},
  year={2025},
  volume={26},
  number={9},
  pages={13688--13703},
  doi={10.1109/TITS.2025.3568214}
}

@ARTICLE{ref524,
  author={Li, Yanlu and Liu, Yiming},
  journal={IEEE Trans. Veh. Technol.},
  title={An Online Federated Learning Framework via Over-the-Air Computing for {UAV} Object Detection},
  year={2025},
  volume={74},
  number={1},
  pages={1770--1775},
  doi={10.1109/TVT.2024.3461650}
}

@ARTICLE{ref526,
  author={Ullah, Waseem and Outay, Fatma and Khan, Latif U. and others},
  journal={IEEE Trans. Geosci. Remote Sens.},
  title={Split Federated Learning for Real-Time Aerial Video Event Recognition in {UAV}-Based Geospatial Monitoring},
  year={2026},
  volume={64},
  number={},
  pages={1--11},
  doi={10.1109/TGRS.2025.3596389}
}

@ARTICLE{ref527,
  author={Liu, Yi and Nie, Jiangtian and Li, Xuandi and others},
  journal={IEEE Internet Things J.},
  title={Federated Learning in the Sky: Aerial-Ground Air Quality Sensing Framework With {UAV} Swarms},
  year={2021},
  volume={8},
  number={12},
  pages={9827--9837},
  doi={10.1109/JIOT.2020.3021006}
}

@ARTICLE{ref528,
  author={Sheng, Ziheng and Li, Chen and Qi, Xuelei and others},
  journal={IEEE Geosci. Remote Sens. Lett.},
  title={Beyond Boundaries: Synergizing {SAR}, {UAV}, and Federated Learning for Flood Mapping in {Australia}},
  year={2026},
  volume={23},
  number={},
  pages={1--5},
  doi={10.1109/LGRS.2025.3624200}
}

@inproceedings{ref529,
  author={Zhao, Yongkang and Feng, Hailin and Wang, Tingting and others},
  title={Communication-Efficient Federated Learning for Post-Flood Risk Assessment Using {UAV} Swarms},
  year={2026},
  doi={10.1145/3774904.3792983},
  booktitle={Proc. ACM Web Conf. (WWW)},
  pages={8984--8994},
  location={United Arab Emirates}
}

@ARTICLE{ref530,
  author={Cai, Jijing and Zhang, Hui and Wang, Wei William and others},
  journal={IEEE Trans. Mob. Comput.},
  title={{FedMLKD}: Communication-Efficient Federated Learning for {UAV} Swarm Flash Flood Segmentation},
  year={2026},
  volume={25},
  number={12},
  pages={23761-23778},
  doi={10.1109/TMC.2026.3732040}
}

@ARTICLE{ref531,
  author={Yang, Bo and Shi, Huaguang and Xia, Xiaofang},
  journal={IEEE Trans. Ind. Informat.},
  title={Federated Imitation Learning for {UAV} Swarm Coordination in Urban Traffic Monitoring},
  year={2023},
  volume={19},
  number={4},
  pages={6037--6046},
  doi={10.1109/TII.2022.3192675}
}

@ARTICLE{ref532,
  author={Siam, Shafkat Khan and Arafat, Muhammad Yeasir and Guha, Krishnendu and others},
  journal={IEEE Internet Things J.},
  title={Federated Deep Reinforcement Learning for Joint Coverage and Connectivity in Cooperative {UAV} Networks for Emergency Communications},
  year={2026},
  volume={13},
  number={18},
  pages={42118--42135},
  doi={10.1109/JIOT.2026.3710586}
}

@ARTICLE{ref533,
  author={Xuan, Meng Xiang and Yu, Liangkun and Sun, Xiang and others},
  journal={IEEE Open J. Veh. Technol.},
  title={Clustered Federated Reinforcement Learning for Autonomous {UAV} Control in Air Corridors},
  year={2025},
  volume={6},
  number={},
  pages={1582--1592},
  doi={10.1109/OJVT.2025.3573647}
}

@ARTICLE{ref534,
  author={Chen, Chengbin and Chen, Xiaopei and Wang, Jinyu and others},
  journal={IEEE Trans. Veh. Technol.},
  title={{FedMES}: Robust {FL} for {UAV} Swarm Tracking via Adaptive Model Enhancement},
  year={2026},
  volume={75},
  number={3},
  pages={3542--3555},
  doi={10.1109/TVT.2025.3606548}
}

@ARTICLE{ref538,
  author={Lin, Zheng and Chen, Zhe and Fang, Zihan and others},
  journal={IEEE Trans. Mob. Comput.},
  title={{FedSN}: A Federated Learning Framework Over Heterogeneous {LEO} Satellite Networks},
  year={2025},
  volume={24},
  number={3},
  pages={1293--1307},
  doi={10.1109/TMC.2024.3481275}
}

@ARTICLE{ref539,
  author={Zhu, Yan and Zhu, Jingyang and Wang, Ting and others},
  journal={IEEE Trans. Wirel. Commun.},
  title={Satellite Federated Fine-Tuning for Foundation Models in Space Computing Power Networks},
  year={2026},
  volume={25},
  number={},
  pages={6600--6616},
  doi={10.1109/TWC.2025.3625665}
}

@ARTICLE{ref540,
  author={Li, Xiaohe and Wu, Haohua and Li, Jiahao and others},
  journal={IEEE Trans. Geosci. Remote Sens.},
  title={{SAFE}: Self-Adjustment Federated Learning Framework for Remote Sensing Collaborative Perception},
  year={2025},
  volume={63},
  number={},
  pages={1--20},
  doi={10.1109/TGRS.2025.3623125}
}

@ARTICLE{ref541,
  author={Yang, Yueguang and Qu, Jiahui and Li, Yunsong and others},
  journal={IEEE Trans. Circuits Syst. Video Technol.},
  title={{TMA-Fed}: Text-Driven Modality-Aware Federated Learning for Multi-Satellite Remote Sensing},
  year={2026},
  volume={36},
  number={9},
  pages={13103--13117},
  doi={10.1109/TCSVT.2026.3689071}
}

@ARTICLE{ref542,
  author={Yang, Long and Zhao, Zhenhan and Lv, Lu and others},
  journal={IEEE Wirel. Commun.},
  title={Multi-Satellite Federated Learning for On-Orbit Radio Frequency Fingerprint Identification},
  year={2026},
  volume={33},
  number={3},
  pages={83--91},
  doi={10.1109/MWC.2026.3656149}
}

@ARTICLE{ref543,
  author={Wang, Yuteng and Cai, Zhenxin and Tang, Tiantian and others},
  journal={IEEE Trans. Inf. Forensic Secur.},
  title={Toward Robust Radio Frequency Fingerprint Identification: A Federated Learning Framework With Feature Alignment},
  year={2026},
  volume={21},
  number={},
  pages={2641--2651},
  doi={10.1109/TIFS.2026.3671107}
}

@ARTICLE{ref544,
  author={Gul, Faiza and Zhou, Xiangyun and Barnard, Amanda S. and others},
  journal={IEEE Trans. Mach. Learn. Commun. Netw.},
  title={Receiver-Agnostic Radio Frequency Fingerprint Identification via Federated Learning},
  year={2026},
  volume={4},
  number={},
  pages={473--490},
  doi={10.1109/TMLCN.2026.3661912}
}

@ARTICLE{ref545,
  author={Hou, Tianwei and Song, Zhengyu and Wang, Jun and others},
  journal={IEEE Internet Things J.},
  title={Federated Learning Aided {LEO} Satellite Communications: A Distributed Beamforming Approach},
  year={2025},
  volume={12},
  number={16},
  pages={33155--33166},
  doi={10.1109/JIOT.2025.3573222}
}

@ARTICLE{ref546,
  author={Li, Yu-Ting and Chen, Sz-Han and Feng, Kai-Ten and others},
  journal={IEEE Internet Things J.},
  title={{AI}-Enabled Digital Twin-Driven Handover and Resource Allocation in Multi-{LEO} Satellite Networks},
  year={2026},
  volume={13},
  number={16},
  pages={35905--35922},
  doi={10.1109/JIOT.2026.3698242}
}

@ARTICLE{ref547,
  author={Lozano-Cuadra, Federico and Soret, Beatriz and Leyva-Mayorga, Israel and others},
  journal={IEEE Trans. Commun.},
  title={Continual Deep Reinforcement Learning for Decentralized Satellite Routing},
  year={2025},
  volume={73},
  number={10},
  pages={8996--9012},
  doi={10.1109/TCOMM.2025.3562522}
}

@ARTICLE{ref548,
  author={Gummadi, Shreya and Gasparino, Mateus V. and Vasisht, Deepak and others},
  journal={IEEE Robot. Autom. Lett.},
  title={{Fed-EC}: Bandwidth-Efficient Clustering-Based Federated Learning for Autonomous Visual Robot Navigation},
  year={2024},
  volume={9},
  number={12},
  pages={11841--11848},
  doi={10.1109/LRA.2024.3498778}
}

@ARTICLE{ref550,
  author={Na, Seongin and Rouček, Tomáš and Ulrich, Jiří and others},
  journal={IEEE Trans. Cogn. Develop. Syst.},
  title={Federated Reinforcement Learning for Collective Navigation of Robotic Swarms},
  year={2023},
  volume={15},
  number={4},
  pages={2122--2131},
  doi={10.1109/TCDS.2023.3239815}
}

@article{ref551,
  author={Yuan, Zhenyuan and Xu, Siyuan and Zhu, Minghui},
  title={Federated reinforcement learning for robot motion planning with zero-shot generalization},
  journal={Automatica},
  volume={166},
  pages={111709},
  year={2024},
  issn={0005--1098},
  doi={10.1016/j.automatica.2024.111709}
}

@INPROCEEDINGS{ref552,
  author={Huang, Jiaxi and Huang, Yan and Zhao, Yixian and others},
  booktitle={Proc. IEEE/RSJ Int. Conf. Intell. Robots Syst. (IROS)},
  title={{CoCoL}: A Communication Efficient Decentralized Collaborative Learning Method for Multi-Robot Systems},
  year={2025},
  volume={},
  number={},
  pages={6219--6226},
  doi={10.1109/IROS60139.2025.11246767}
}

@inproceedings{ref553,
  author={Hu, Jiarui and Mao, Mao and Bao, Hujun and others},
  booktitle={Proc. Adv. Neural Inf. Process. Syst. (NeurIPS)},
  doi={10.52202/075280-1712},
  pages={39429--39442},
  title={{CP-SLAM}: Collaborative Neural Point-based {SLAM} System},
  volume={36},
  year={2023}
}

@inproceedings{ref554,
  author={Salunkhe, Sanket A. and Kontoudis, George P.},
  title={Federated {Gaussian} Process Learning via Pseudo-Representations for Large-Scale Multi-Robot Systems},
  year={2026},
  doi={10.65109/YQEA8075},
  booktitle={Proc. 25th Int. Conf. Auton. Agents Multiagent Syst. (AAMAS)},
  pages={2392--2400},
  location={Paphos, Cyprus}
}

@INPROCEEDINGS{ref555,
  author={Mantovani, Mattia and Pratissoli, Federico and Sabattini, Lorenzo},
  booktitle={Proc. IEEE Int. Conf. Robot. Autom. (ICRA)},
  title={Online Multi-Robot Federated Learning for Distributed Coverage Control of Unknown Spatial Processes},
  year={2025},
  volume={},
  number={},
  pages={13773--13779},
  doi={10.1109/ICRA55743.2025.11127504}
}

@INPROCEEDINGS{ref556,
  author={Betran, Santiago Bou and Longhini, Alberta and Vasco, Miguel and others},
  booktitle={Proc. IEEE/RSJ Int. Conf. Intell. Robots Syst. (IROS)},
  title={{FLAME}: A Federated Learning Benchmark for Robotic Manipulation},
  year={2025},
  volume={},
  number={},
  pages={2494--2500},
  doi={10.1109/IROS60139.2025.11245937}
}

@inproceedings{ref557,
  author={Wang, Lirui and Zhang, Kaiqing and Zhou, Allan and others},
  booktitle={Proc. Int. Conf. Learn. Represent. (ICLR)},
  pages={51737--51771},
  title={Robot Fleet Learning via Policy Merging},
  year={2024}
}

@INPROCEEDINGS{ref558,
  author={Miao, Cui and Chang, Tao and Wu, Meihan and others},
  booktitle={Proc. IEEE/CVF Int. Conf. Comput. Vis. (ICCV)},
  title={{FedVLA}: Federated Vision-Language-Action Learning with Dual Gating Mixture-of-Experts for Robotic Manipulation},
  year={2025},
  volume={},
  number={},
  pages={6904--6913},
  doi={10.1109/ICCV51701.2025.00649}
}

@ARTICLE{ref559,
  author={Kang, Woonsang and Lee, Joohyung and Kim, Seungjun and others},
  journal={IEEE Robot. Autom. Lett.},
  title={Communication-Efficient Module-Wise Federated Learning for Grasp Pose Detection in Cluttered Environments},
  year={2026},
  volume={11},
  number={2},
  pages={1234--1241},
  doi={10.1109/LRA.2025.3641101}
}

@INPROCEEDINGS{ref562,
  author={Wu, Guanlin and Hu, Chao and Chen, Pu and others},
  booktitle={Proc. IEEE Wirel. Commun. Netw. Conf. Workshops (WCNCW)},
  title={Resource-Aware Federated {3D} {Gaussian} Splatting for Large-Scale Scene Reconstruction},
  year={2026},
  volume={},
  number={},
  pages={1--6},
  doi={10.1109/WCNCW67598.2026.11555700}
}

@ARTICLE{ref563,
  author={Abdisarabshali, Payam and Nadimi, Fardis and Borazjani, Kasra and others},
  journal={IEEE Commun. Mag.},
  title={Hierarchical Federated Foundation Models over Wireless Networks for Multi-Modal Multi-Task Intelligence: Integration of Edge Learning with {D2D/P2P}-Enabled Fog Learning Architectures},
  year={2026},
  volume={64},
  number={4},
  pages={66--72},
  doi={10.1109/MCOM.001.2500502}
}

@inproceedings{ref564,
  author={Yang, Yiyuan and Long, Guodong and Lu, Qinghua and others},
  title={Federated low-rank adaptation for foundation models: A survey},
  pages={10779--10787},
  year={2025},
  doi={10.24963/ijcai.2025/1196},
  booktitle={Proc. 34th Int. Joint Conf. Artif. Intell. (IJCAI)}
}

@inproceedings{ref565,
  author={Singhal, Raghav and Ponkshe, Kaustubh and Vepakomma, Praneeth},
  title={{F}ed{E}x-{L}o{RA}: Exact Aggregation for Federated and Efficient Fine-Tuning of Large Language Models},
  year={2025},
  pages={1316--1336},
  doi={10.18653/v1/2025.acl-long.67},
  booktitle={Proc. 63rd Annu. Meet. Assoc. Comput. Linguist. (ACL)},
}

@article{ref566,
  title={An Empirical Study and Open Testbed for Federated Fine-Tuning of Vision-Language-Action Models},
  author={Duan, Zhekai and Xie, Kevin Ziyang and Tan, Xinyu and others},
  journal={arXiv},
  year={2026},
  note={arXiv:2609.22973},
  url={https://arxiv.org/abs/2609.22973}
}

@ARTICLE{ref567,
  author={Zhou, Yong and An, Qiaochu and Wang, Zhibin and others},
  journal={IEEE Trans. Wirel. Commun.},
  title={Integrated Sensing, Computation, and Communication Enabled Federated Edge Learning},
  year={2026},
  volume={25},
  number={},
  pages={7117--7131},
  doi={10.1109/TWC.2025.3628961}
}

@ARTICLE{ref568,
  author={Tang, Yao and Zhu, Guangxu and Xu, Wei and others},
  journal={IEEE Trans. Wirel. Commun.},
  title={Integrated Sensing, Computation, and Communication for {UAV}-Assisted Federated Edge Learning},
  year={2025},
  volume={24},
  number={4},
  pages={2647--2662},
  doi={10.1109/TWC.2024.3523381}
}

@ARTICLE{ref569,
  author={Cao, Xiaowen and Wen, Dingzhu and Bi, Suzhi and others},
  journal={IEEE Trans. Mob. Comput.},
  title={Joint Sensing, Communication, and Computation for Vertical Federated Edge Learning in Edge Perception Networks},
  year={2026},
  volume={25},
  number={8},
  pages={12956-12970},
  doi={10.1109/TMC.2026.3674960}
}

@inproceedings{ref570,
  author={Lai, Fan and Dai, Yinwei and Singapuram, Sanjay and others},
  title={{FedScale}: Benchmarking Model and System Performance of Federated Learning at Scale},
  year={2022},
  booktitle={Proc. 39th Int. Conf. Mach. Learn. (ICML)},
  pages={11814--11827}
}

@inproceedings{ref571,
  author={Lobato, Wellington and da Costa, Joahannes B. D. and de Souza, Allan M. and others},
  title={{FLEXE}: Investigating Federated Learning in Connected Autonomous Vehicle Simulations},
  year={2022},
  booktitle={Proc. IEEE 96th Veh. Technol. Conf. (VTC2022-Fall)},
  pages={1--5}
}

@ARTICLE{ref572,
  author={Villa, Davide and Tehrani-Moayyed, Miead and Robinson, Clifton Paul and others},
  journal={IEEE Trans. Mob. Comput.},
  title={{Colosseum} as a Digital Twin: Bridging Real-World Experimentation and Wireless Network Emulation},
  year={2024},
  volume={23},
  number={10},
  pages={9150--9166},
  doi={10.1109/TMC.2024.3359596}
}

@ARTICLE{ref201,
  author={Khan, Latif U. and Saad, Walid and Han, Zhu and others},
  journal={IEEE Commun. Surveys Tuts.},
  title={Federated Learning for {Internet of Things}: Recent Advances, Taxonomy, and Open Challenges},
  year={2021},
  volume={23},
  number={3},
  pages={1759--1799},
  doi={10.1109/COMST.2021.3090430}
}

@ARTICLE{ref202,
  author={Jia, Ninghui and Qu, Zhihao and Ye, Baoliu and others},
  journal={IEEE Commun. Surveys Tuts.},
  title={A Comprehensive Survey on Communication-Efficient Federated Learning in Mobile Edge Environments},
  year={2025},
  volume={27},
  number={6},
  pages={3710--3741},
  doi={10.1109/COMST.2025.3535957}
}

@article{ref203,
  author={Wu, Jiajun and Dong, Fan and Leung, Henry and others},
  title={Topology-aware Federated Learning in Edge Computing: A Comprehensive Survey},
  journal={ACM Comput. Surv.},
  year={2024},
  volume={56},
  number={10},
  numpages={41},
  doi={10.1145/3659205}
}

@ARTICLE{ref204,
  author={Lee, Joohyung and Solat, Faranaksadat and Kim, Tae Yeon and others},
  journal={IEEE Commun. Surveys Tuts.},
  title={Federated Learning-Empowered Mobile Network Management for {5G} and Beyond Networks: From Access to Core},
  year={2024},
  volume={26},
  number={3},
  pages={2176--2212},
  doi={10.1109/COMST.2024.3352910}
}

@article{ref205,
  author={Gecer, Melike and Garbinato, Benoit},
  title={Federated Learning for Mobility Applications},
  journal={ACM Comput. Surv.},
  year={2024},
  volume={56},
  number={5},
  numpages={28}
}

@ARTICLE{ref206,
  author={Chellapandi, Vishnu Pandi and Yuan, Liangqi and Brinton, Christopher G. and others},
  journal={IEEE Trans. Intell. Veh.},
  title={Federated Learning for Connected and Automated Vehicles: A Survey of Existing Approaches and Challenges},
  year={2024},
  volume={9},
  number={1},
  pages={119--137},
  doi={10.1109/TIV.2023.3332675}
}

@ARTICLE{ref207,
  author={Hou, Xiangwang and Wang, Jingjing and Du, Jun and others},
  journal={IEEE Commun. Surveys Tuts.},
  title={Distributed Machine Learning for Autonomous Agent Swarm: A Survey},
  year={2026},
  volume={28},
  number={},
  pages={1597--1636},
  doi={10.1109/COMST.2025.3594713}
}

@ARTICLE{ref208,
  author={Quan, Minh K. and Pathirana, Pubudu N. and Wijayasundara, Mayuri and others},
  journal={IEEE Commun. Surveys Tuts.},
  title={Federated Learning for Cyber Physical Systems: A Comprehensive Survey},
  year={2026},
  volume={28},
  number={},
  pages={3751--3790},
  doi={10.1109/COMST.2025.3570288}
}

@ARTICLE{ref209,
  author={Kapoor, Ayshika and Kumar, Dheeraj},
  journal={IEEE Commun. Surveys Tuts.},
  title={Federated Learning for Urban Sensing Systems: A Comprehensive Survey on Attacks, Defences, Incentive Mechanisms, and Applications},
  year={2025},
  volume={27},
  number={2},
  pages={1293--1325},
  doi={10.1109/COMST.2024.3434510}
}

@article{ref2010,
  author={Ye, Mang and Fang, Xiuwen and Du, Bo and others},
  title={Heterogeneous Federated Learning: State-of-the-art and Research Challenges},
  year={2023},
  volume={56},
  number={3},
  doi={10.1145/3625558},
  journal={ACM Comput. Surv.},
  numpages={44}
}

@ARTICLE{ref2011,
  author={Huang, Wenke and Ye, Mang and Shi, Zekun and others},
  journal={IEEE Trans. Pattern Anal. Mach. Intell.},
  title={Federated Learning for Generalization, Robustness, Fairness: A Survey and Benchmark},
  year={2024},
  volume={46},
  number={12},
  pages={9387--9406},
  doi={10.1109/TPAMI.2024.3418862}
}

@ARTICLE{ref2012,
  author={Li, Yichen and Wang, Haozhao and Xu, Wenchao and others},
  journal={IEEE Commun. Surveys Tuts.},
  title={Unleashing the Power of Continual Learning on Non-Centralized Devices: A Survey},
  year={2026},
  volume={28},
  number={},
  pages={1059--1098},
  doi={10.1109/COMST.2025.3568279}
}

@article{ref2013,
  author={Zhao, Joshua and Bagchi, Saurabh and Avestimehr, Salman and others},
  title={The Federation Strikes Back: A Survey of Federated Learning Privacy Attacks, Defenses, Applications, and Policy Landscape},
  year={2025},
  volume={57},
  number={9},
  doi={10.1145/3724113},
  journal={ACM Comput. Surv.},
  numpages={37}
}

@article{ref2014,
  author={Fu, Jie and Hong, Yuan and Ling, Xinpeng and others},
  title={Differentially Private Federated Learning: A Systematic Review},
  year={2026},
  volume={58},
  number={11},
  doi={10.1145/3801079},
  journal={ACM Comput. Surv.},
  numpages={38}
}

@ARTICLE{ref2015,
  author={Alwis, Chamitha de and Aouedi, Ons and Xu, Jiaming and others},
  journal={IEEE Commun. Surveys Tuts.},
  title={Federated Learning for {6G} Security: A Survey on Threats, Solutions, and Research Directions},
  year={2026},
  volume={28},
  number={},
  pages={4883--4914},
  doi={10.1109/COMST.2026.3663434}
}

@article{ref2016,
  author={Thakur, Dipanwita and Guzzo, Antonella and Fortino, Giancarlo and others},
  title={Green Federated Learning: A New Era of Green Aware {AI}},
  year={2025},
  volume={57},
  number={8},
  doi={10.1145/3718363},
  journal={ACM Comput. Surv.},
  numpages={36}
}

@ARTICLE{ref2017,
  author={Guo, Pengxin and Wang, Runxi and Zeng, Shuang and others},
  journal={IEEE Trans. Pattern Anal. Mach. Intell.},
  title={Exploring the Vulnerabilities of Federated Learning: A Deep Dive Into Gradient Inversion Attacks},
  year={2026},
  volume={48},
  number={4},
  pages={4810--4826},
  doi={10.1109/TPAMI.2025.3646639}
}

@article{ref2018,
  author={Qiao, Yu and Le, Huy and Raha, Avi and others},
  title={A Survey on Foundation Models for Personalized Federated Intelligence},
  year={2026},
  volume={59},
  number={1},
  articleno={19},
  numpages={36},
  doi={10.1145/3844947},
  journal={ACM Comput. Surv.}
}

@ARTICLE{ref2019,
  author={Ren, Chao and Yu, Han and Peng, Hongyi and others},
  journal={IEEE Commun. Surveys Tuts.},
  title={Advances and Open Challenges in Federated Foundation Models},
  year={2026},
  volume={28},
  number={},
  pages={2087--2126},
  doi={10.1109/COMST.2025.3552524}
}

@ARTICLE{ref2020,
  author={Wang, Zibo and Ji, Haichao and Zhu, Yifei and others},
  journal={IEEE Commun. Surveys Tuts.},
  title={A Survey on Federated Analytics: Taxonomy, Enabling Techniques, Applications and Open Issues},
  year={2026},
  volume={28},
  number={},
  pages={2457--2496},
  doi={10.1109/COMST.2025.3558755}
}

@ARTICLE{ref101,
  author={Zhou, Zhi and Chen, Xu and Li, En and others},
  journal={Proc. IEEE},
  title={Edge Intelligence: Paving the Last Mile of Artificial Intelligence With Edge Computing},
  year={2019},
  volume={107},
  number={8},
  pages={1738--1762},
  doi={10.1109/JPROC.2019.2918951}
}

@article{ref102,
  author={Kairouz, Peter and McMahan, H. Brendan and Avent, Brendan and others},
  title={Advances and Open Problems in Federated Learning},
  year={2021},
  volume={14},
  number={1–2},
  doi={10.1561/2200000083},
  journal={Found. Trends Mach. Learn.},
  pages={1--210},
  numpages={214}
}

@ARTICLE{ref103,
  author={Wang, Shiqiang and Tuor, Tiffany and Salonidis, Theodoros and others},
  journal={IEEE J. Sel. Areas Commun.},
  title={Adaptive Federated Learning in Resource Constrained Edge Computing Systems},
  year={2019},
  volume={37},
  number={6},
  pages={1205--1221},
  doi={10.1109/JSAC.2019.2904348}
}

@INPROCEEDINGS{ref104,
  author={Zhang, Songli and Zheng, Zhenzhe and Li, Qinya and others},
  booktitle={Proc. IEEE 44th Int. Conf. Distrib. Comput. Syst. (ICDCS)},
  title={Mobility-Aware Device Sampling for Statistical Heterogeneity in Hierarchical Federated Learning},
  year={2024},
  volume={},
  number={},
  pages={656--667},
  doi={10.1109/ICDCS60910.2024.00067}
}

@INPROCEEDINGS{ref105,
  title={Deep leakage from gradients},
  author={Zhu, Ligeng and Liu, Zhijian and Han, Song},
  year={2019},
  booktitle={Proc. Adv. Neural Inf. Process. Syst. (NeurIPS)},
  pages={14774--14784}
}

@INPROCEEDINGS{ref106,
  author={Melis, Luca and Song, Congzheng and De Cristofaro, Emiliano and others},
  booktitle={Proc. IEEE Symp. Secur. Privacy (SP)},
  title={Exploiting Unintended Feature Leakage in Collaborative Learning},
  year={2019},
  volume={},
  number={},
  pages={691--706},
  doi={10.1109/SP.2019.00029}
}

@inproceedings{ref107,
  author={Bonawitz, Keith and Ivanov, Vladimir and Kreuter, Ben and others},
  title={Practical Secure Aggregation for Privacy-Preserving Machine Learning},
  year={2017},
  doi={10.1145/3133956.3133982},
  booktitle={Proc. ACM SIGSAC Conf. Comput. Commun. Secur. (CCS)},
  pages={1175--1191}
}

@inproceedings{ref108,
  title={Learning Differentially Private Recurrent Language Models},
  author={McMahan, H. Brendan and Ramage, Daniel and Talwar, Kunal and others},
  booktitle={Proc. Int. Conf. Learn. Represent. (ICLR)},
  year={2018},
  pages={1--14}
}

@InProceedings{ref109,
  title={Subsampled {Rényi} Differential Privacy and Analytical Moments Accountant},
  author={Wang, Yu-Xiang and Balle, Borja and Kasiviswanathan, Shiva Prasad},
  booktitle={Proc. Int. Conf. Artif. Intell. Statist. (AISTATS)},
  pages={1226--1235},
  year={2019}
}

@ARTICLE{ref1010,
  author={Peng, Yan and Tang, Xiaogang and Zhou, Yiqing and others},
  journal={IEEE Trans. Wirel. Commun.},
  title={How to Tame Mobility in Federated Learning Over Mobile Networks?},
  year={2023},
  volume={22},
  number={12},
  pages={9640--9657},
  doi={10.1109/TWC.2023.3272920}
}

@misc{ref1011,
  author={{European Parliament} and {Council of the European Union}},
  title={{General Data Protection Regulation (GDPR)}},
  howpublished={Official Journal of the European Union, L 119, pp. 1--88},
  year={2016},
  month=may,
  url={https://eur-lex.europa.eu/eli/reg/2016/679/oj}
}

@ARTICLE{ref1012,
  author={Dwork, Cynthia and Roth, Aaron},
  journal={Found. Trends Theor. Comput. Sci.},
  title={The algorithmic foundations of differential privacy},
  volume={9},
  number={3-4},
  year={2014},
  pages={211--487},
  doi={10.1561/0400000042}
}

@ARTICLE{ref1013,
  author={Wang, Lingling and Lu, Zhongkai and Li, Meng and others},
  journal={IEEE Trans. Inf. Forensic Secur.},
  title={{DeSA}: Decentralized Secure Aggregation for Federated Learning in Zero-Trust {D2D} Networks},
  year={2026},
  volume={21},
  number={},
  pages={1987--2001},
  doi={10.1109/TIFS.2026.3658996}
}

@inproceedings{ref1014,
  author={Jiang, Zhifeng and Wang, Wei and Chen, Ruichuan},
  title={Dordis: Efficient Federated Learning with Dropout-Resilient Differential Privacy},
  year={2024},
  doi={10.1145/3627703.3629559},
  booktitle={Proc. 19th Eur. Conf. Comput. Syst. (EuroSys)},
  pages={472--488}
}

@ARTICLE{ref1015,
  author={Fu, Yucheng and Wang, Tianhao},
  journal={arXiv},
  title={Revisiting Continuous Noise Sampling for Multi-Party Differential Privacy},
  year={2026},
  note={arXiv:2608.27766},
  url={https://arxiv.org/abs/2608.27766}
}

@ARTICLE{ref1016,
  author={Zhou, Pengzhan and Zhai, Yijun and He, Yuepeng and others},
  journal={IEEE Trans. Mob. Comput.},
  title={{FedRAV}: Hierarchically Federated Region-Learning for Traffic Object Classification of Personalized Autonomous Vehicles With Guaranteed Efficiency}, 
  year={2025},
  volume={24},
  number={10},
  pages={9599-9618},
  doi={10.1109/TMC.2025.3564402}
  }

@IEEEtranBSTCTL{IEEEexample:BSTcontrol,
  CTLdash_repeated_names = "no"
}
\bibliographystyle{IEEEtran}

\newpage

% \section{Biography Section}
% If you have an EPS/PDF photo (graphicx package needed), extra braces are
%  needed around the contents of the optional argument to biography to prevent
%  the LaTeX parser from getting confused when it sees the complicated
%  $\backslash${\tt{includegraphics}} command within an optional argument. (You can create
%  your own custom macro containing the $\backslash${\tt{includegraphics}} command to make things
%  simpler here.)
 
% \vspace{11pt}

% \bf{If you include a photo:}\vspace{-33pt}
% \begin{IEEEbiography}[{\includegraphics[width=1in,height=1.25in,clip,keepaspectratio]{fig1}}]{Michael Shell}
% Use $\backslash${\tt{begin\{IEEEbiography\}}} and then for the 1st argument use $\backslash${\tt{includegraphics}} to declare and link the author photo.
% Use the author name as the 3rd argument followed by the biography text.
% \end{IEEEbiography}

% \vspace{11pt}

% \bf{If you will not include a photo:}\vspace{-33pt}
% \begin{IEEEbiographynophoto}{John Doe}
% Use $\backslash${\tt{begin\{IEEEbiographynophoto\}}} and the author name as the argument followed by the biography text.
% \end{IEEEbiographynophoto}

\vfill

\end{document}